\documentclass[11pt,a4paper]{amsart}
\usepackage{amsmath,amssymb,amsthm,enumerate,mathtools,stmaryrd}
\usepackage[a4paper,inner=2.5cm,outer=2.5cm,top=2.5cm,bottom=2.5cm]{geometry}
\usepackage[all]{xy}
\usepackage[dvipsnames]{xcolor}
\usepackage[hidelinks]{hyperref}
\usepackage[style=alphabetic,sorting=nyt,isbn=false,url=false,doi=true,maxalphanames=10,minalphanames=4,mincitenames=4,maxcitenames=10,minnames=4,maxnames=10,giveninits=true,maxbibnames=99]{biblatex}
\AtEveryBibitem{\clearlist{language}}
\DefineBibliographyStrings{english}{page = {},pages = {}}
\renewbibmacro{in:}{\ifentrytype{article}{}{\printtext{\bibstring{in}\intitlepunct}}}
\DeclareFieldFormat[article,incollection,misc]{title}{\rmfamily{#1}}
\DeclareFieldFormat{addendum}{Preprint version: \urlstyle{rm} \url{#1}} 
\newtheoremstyle{redtheorem} 
  {3pt}                     
  {3pt}                     
  {\color{red}}                        
  {}                        
  {\color{red}\it}    
  {.}                       
  { }                       
  {\thmname{#1}\thmnumber{ #2}\thmnote{ (#3)}} 
\theoremstyle{plain}
\newtheorem{theorem}{Theorem}[section]
\newtheorem{proposition}[theorem]{Proposition}
\newtheorem{corollary}[theorem]{Corollary}
\newtheorem{lemma}[theorem]{Lemma}

\theoremstyle{definition}
\newtheorem{definition}[theorem]{Definition}

\theoremstyle{remark}
\newtheorem{remark}[theorem]{Remark}
\newtheorem{convention}[theorem]{Convention}
\numberwithin{equation}{section}
\newcommand{\calD}{\mathcal{D}}
\newcommand{\calH}{\mathcal{H}}
\newcommand{\cS}{\mathcal{S}}
\newcommand{\cA}{\mathcal{A}}

\newcommand{\cP}{\mathcal{P}}

\newcommand{\cW}{\mathcal{W}}

\newcommand{\cT}{\mathcal{T}}
\newcommand{\cN}{\mathcal{N}}
\def\Z{\mathbb{Z}}	
\def\C{\mathbb{C}}	
\def\R{\mathbb{R}}	

\newcommand{\cC}{\mathcal{C}}
\def\cD{\mathcal{D}}
\def\cL{\mathcal{L}}

\def\cV{\mathcal{V}}

\def\cf{\mathfrak{f}}
\def\ch{\mathfrak{h}} 
\newcommand{\res}{\mathop{\rm res}}

\def\I{\mathsf{i}}
\def\Ind{\mathsf{Ind}}
\newcommand{\Log}{\mathop{\mathrm{Log}}}
\newcommand{\nn}{\mathsf{n}}
\newcommand{\mm}{\mathsf{m}}
\newcommand{\dd}{\mathsf{d}}

\newcommand{\uno}{\mathsf{1}\!\!\mathsf{1}}
\newcommand{\dell}{\partial}

\def\Im{\operatorname{Im}}
\def\pL{{}^p\! L}
\allowdisplaybreaks[2]

\title[Multi-KP integrability of total descendant potential]{Hirota equations and reduced multi-component KP integrability of total descendant potential}
\date{}
\author{G. Carlet}
\address{G.~C.: Université Bourgogne Europe, CNRS, IMB UMR 5584, F-21000 Dijon, France}
\email{Guido.Carlet@ube.fr}
\author{J. van de Leur}
\address{J.~v.d.L: Mathematical Institute, Utrecht University
, P.O. Box 80010, 3508 TA Utrecht, The Netherlands}
\email{J.W.vandeLeur@uu.nl}
\author[S.~Shadrin]{S.~Shadrin}
\address{S.~S.: Korteweg-de Vries Institute for Mathematics, University of Amsterdam, Postbus 94248, 1090GE Amsterdam, The Netherlands}
\email{S.Shadrin@uva.nl}	

\begin{document}
\begin{abstract}
We study the total descendant potentials of genus zero Hurwitz Dubrovin-Frobenius manifolds with arbitrary prescribed pole orders and the standard primary differential. We construct Hirota bilinear equations and identify the hierarchy obtained by fixing the logarithmic times with a reduction of the multi-component KP hierarchy. 
We derive Lax formulations in the form of multigraded Toda flows and of generalized constrained KP with logarithmic flows and Darboux transformations between lattice points.
\end{abstract}
\maketitle
\setcounter{tocdepth}{2}
\tableofcontents
\raggedbottom

\section{Introduction} 

\subsection{Dubrovin-Frobenius manifolds and integrability} 

The theory of Dubrovin-Frobenius manifolds~\cite{Dubrovin1996Geometry} provides one of the most fundamental interfaces between enumerative geometry and string theory, on one side, and the theory of integrable systems on the other side. Once one starts with a given Dubrovin-Frobenius manifold, there are multiple approaches how to derive a hierarchy of partial differential equations associated to it. One was initiated in~\cite{DubrovinZhang-oneloop} and extensively developed in~\cite{Dubrovin2005Normal} by Dubrovin and Zhang, and completed in~\cite{LiuWangZhang} by Liu, Wang, and Zhang. The other construction was developed in the framework of Givental theory~\cite{Givental2001GromovWitten} through a sequence of various examples considered by Givental, Milanov, Tseng \cite{Giv-An,GiventalMilanov,MilanovTsengP1}, and many others.

Both approaches reproduce, in a different way, a particular partition function, which is called the total descendant potential in the terminology  of  the Givental theory, and the tau function of the topological solution, in the terminology of the Dubrovin-Zhang theory, who also identified the two approaches in~\cite{Dubrovin2005Normal}. It is important to stress that while the key object of study is the same in both theories, after this identification, the constructed integrable systems are quite different, and as far as we know there is no general statement in the literature on their explicit connection. This paper follows the Givental approach.

\subsection{Hurwitz spaces of rational functions}

In this paper, we study a particular family of Hurwitz Dubrovin-Frobenius manifolds. In Dubrovin's notation~\cite{Dubrovin1996Geometry} we consider the  $(\nn_0+\cdots+\nn_\mm+2\mm)$-dimensional Hurwitz Dubrovin-Fro\-be\-nius manifolds $\calH_{0;\nn_0,\nn_1,\dots,\nn_\mm}$, 
$\mm\geq 1$, $\nn_i\geq 0$, $i=0,\dots,\mm$, where the underlying smooth manifold is an open domain (the complement to a suitably defined discriminant) in the Hurwitz space of rational functions parametrized as 
\begin{align} \label{eq:superpotential}
	 \lambda(p) = p^{\nn_0+1} + \sum_{k=2}^{\nn_0+1} a_{0,k} p^{\nn_0+1-k} + \sum_{j=1}^{\mm} \sum_{k=1}^{\nn_j+1} \frac{a_{j,\nn_0+k+1}}{(p-a_{j,1})^k},
\end{align}
with the choice of the primitive differential $dp$.

The goal of this paper is to prove an explicit statement on Hirota equations for the total descendant potential. Subsequently, by fixing the logarithmic flows, we show that the Hirota equations reproduce those of the reduced $\mm+1$-component KP hierarchy. Finally, we pass to the pseudodifferential and shift operators descriptions in order to derive multigraded Toda and generalized constrained KP Lax presentations. 

\subsection{Some context} 

There are several different contexts and partial results in the literature where this paper can be placed.

First of all, this paper might be seen as a natural continuation of the previous papers of the authors with Posthuma~\cite{Carlet2021Higher,Carlet2023Enumeration}. In comparison with these papers, we undertake a big step from the examples of Hurwitz Dubrovin-Frobenius manifolds of rational functions with one simple pole and one arbitrary pole, to arbitrary 
pole structure on a rational curve. And in the realm of Givental theory it indeed provides a very general new family of examples.

Second, there is a very strong link between the theory of Dubrovin-Frobenius manifolds and the theory of topological recursion~\cite{EynardOrantin}. They are connected in~\cite{DNOPS1,DNOPS2} through Dubrovin's superpotential~\cite{Dubrovin1996Geometry,Dubrovin1999Painleve}. On the side of topological recursion the multi-component KP integrability is discussed, as a conjecture, in~\cite{BorotEynard}, or, more recently, in~\cite{guo2023generalization}, and it is fully proved in the most general possible form in~\cite{ABDKS-multiKP}, see also~\cite{ABDKS-genus0}, in the framework of global KP integrability of systems of differentials developed in~\cite{ABDKS-globalKP}. We discuss this link below very briefly, but it deserves to be expanded in detail in a separate publication, in particular, in the view of possible applications of our results in enumerative geometry. Let us stress, however, that the reduced multi-KP integrability that we establish is a more refined statement and would require a bit of some extra work within existing approaches in the theory of topological recursion, cf.~a discussion in~\cite{guo2023generalization} and an example in~\cite{BCGS}.

The third emerging research direction that is very well aligned with our results is a series of papers on the limit behavior of the dispersionless limits of the integrable hierarchies associated to rational Hurwitz Dubrovin-Frobenius manifold, studied in~\cite{basalaev2025genuszerowhithamhierarchy}, see also~\cite{BDBN}. The main result in \emph{op.~cit.} states that in the limit with respect to the increasing order of poles one obtains a dispersionless multi-component KP hierarchy. Though the constructions considered in~\emph{op.~cit.} are quite different, in our approach one can reproduce the same statement, as this limit removes the constraints related to the orders of poles in the formulation of the constrained multi-component KP hierarchy that we obtain in Theorem~\ref{thm:multi-KP}.

Last but not least is the link between rational reductions of KP in the sense of~\cite{Cheng,Krichever} and multi-KP integrability established in~\cite{aratyn2000loopalgebra}. In the latter paper, they found a way to pass from a tau function and a collection of wave functions of the Lax operator
	\begin{align}\label{eq:Lax-1stTime}
		L = \dell^{\nn_0+1} + \sum_{i=2}^{\nn_0+1} a_{0,i} \dell^{\nn_0+1-i} + \sum_{k=1}^{\mm} (\dell - a_{k,1})^{-1}{a_{k,\nn_0+2}}.
	\end{align}
to a lattice of tau functions of the $\mm+1$-component KP hierarchy. This corresponds to the special case $\nn_1=\cdots=\nn_\mm=0$ within the family of Hurwitz Dubrovin-Frobenius manifolds that we consider. This correspondence may provide an alternative proof of our result in this special case. However, to our best knowledge, there is no general statement readily available in the literature on direct correspondence of Dubrovin's superpotentials and Lax operators. We postpone a thorough study of this approach to future publications. 

\subsection{Organization of the paper}

While the present paper treats a genuinely new case that demonstrates new effects and leads to a substantially better understanding of this type of integrable systems, many arguments literally repeat well-known constructions that already available in previous works where Givental theory is applied to integrability. 
To avoid repetitions and keep the paper to a reasonable length, we will mostly focus on the novel aspects emerging in the case at hand, while referring the reader to the literature for standard arguments and definitions. 
Some knowledge of Givental theory, for instance as presented in~\cite[Section 3]{Carlet2021Higher}, is assumed, as well as of the theory of Dubrovin-Frobenius manifolds, along the lines of~\cite{Dubrovin1996Geometry}.

In Section~\ref{sec: Dubrovin-Frobenius manifold} we discuss the general definition of the family of Hurwitz Dubrovin-Frobenius manifolds to be studied and describe the flat and deformed flat coordinates, the principal hierarchy, and the choice of calibration. 
In Section~\ref{sec: Period vectors} we describe the covering given by the superpotential, the cycles and the monodromy group action, and compute the period vectors and their asymptotics.
In Section~\ref{Givental} we briefly recall the Givental quantization formalism, including the formulas for the ancestor and descendant potentials and for the conjugation of the corresponding vertex operators. 
In Section~\ref{sec:Hirota} we formulate and prove Hirota bilinear equations for both the ancestor and the descendant potentials. In particular, setting the higher logarithmic times equal in the two factors of the bilinear identity yields the reduced multi-component KP hierarchy for the total descendant potential. 
Finally, in Section~\ref{sec:Lax} we further analyze the Hirota bilinear equations by expressing them in terms of pseudodifferential and shift operators and deriving the corresponding Lax equations.

\subsection{Acknowledgments} 

S.~S. was supported by the Netherlands Organization for Scientific Research, grant OCENW.M.21.233. G.~C. was supported by the EIPHI Graduate School, contract ``ANR-17-EURE-0002'', grant ``METTHHOD''. 

We thank A.~Alexandrov, B.~Bychkov, P.~Dunin-Barkowski, M.~Kazarian, T.~Milanov, and H.~Posthuma for useful discussions and their comments on the earlier versions of this paper. 

\subsection{AI usage} 

An early version of this paper was circulated within a small circle of collaborators and experts of the field in 2024--2025. After a hiatus, mainly due to the difficulty of properly reproducing the fermionic signs of multi-component KP hierarchy~\cite{KvdL2003}, we resumed the project in September 2026, using the new AI tools to construct Python code to perform multiple numerical and symbolic checks in examples with three, four, and five poles, which allowed to resolve such issues. 
These tools were also subsequently employed to  check the correctness of the formulas and to polish some parts of the paper. 
In all other aspects this paper is still human work, fully designed, thought through, and written up by the authors.

\section{Dubrovin-Frobenius manifold structure of genus zero Hurwitz spaces} \label{sec: Dubrovin-Frobenius manifold}

We recall in this section the construction of the family of genus zero Hurwitz Dubrovin-Frobenius manifolds with primary differential $dp$ and of the associated principal hierarchies, following general definitions in~\cite{Dubrovin1996Geometry}. Relevant special cases were treated in~\cite{Dubrovin1996Geometry, DNOPS1, Carlet2021Higher, Carlet2023Enumeration}, while the general case has been recently considered in~\cite{ma2024principalhierarchyfrobeniusmanifolds}.

\subsection{Dubrovin-Frobenius structures on Hurwitz spaces of rational functions}

Let us consider the general genus zero simple Hurwitz space $\calH_{0;\nn_0,\dots,\nn_\mm}$, where $\nn_0, \dots , \nn_\mm$ are non-negative integers. It consists of equivalence classes of meromorphic functions $\lambda$ on the Riemann sphere with $\mm +1$ labelled poles $\infty^0, \dots , \infty^\mm$ of orders $\nn_0+1, \dots , \nn_\mm+1$ having only simple ramification points away from the poles. Two functions $\lambda_1$ and $\lambda_2$ are equivalent if there is an automorphism $\phi$ of the Riemann sphere preserving the pole labelling and such that $\lambda_2 = \lambda_1 \circ \phi$. 

The general element in $\calH_{0;\nn_0,\dots,\nn_\mm}$ can be represented as 
\begin{equation} \label{eq:General-Superpotential}
	 \lambda(p) = p^{\nn_0+1} + \sum_{k=2}^{\nn_0+1} a_{0,k} p^{\nn_0+1-k} + \sum_{j=1}^{\mm} \sum_{k=1}^{\nn_j+1} \frac{a_{j,\nn_0+k+1}}{(p-a_{j,1})^k}
\end{equation}
for nonvanishing $a_{j, \nn_0 + \nn_j +2}$ and distinct $a_{j, 1}$ for $j=1, \dots , \mm$. We set $a_{0,1}:=\infty$, so that the poles of $\lambda(p)$ are at $a_{i,1}$ for $i=0, \dots , \mm$.

The affine group action $\lambda \mapsto a \lambda + b$ on the Hurwitz space induces the Euler vector field $E(\lambda) = \lambda - (\nn_0+1)^{-1} p \partial_p \lambda$ and the unit vector field 
\begin{equation}
	e(\lambda(p)) = \begin{cases}
	1 & \nn_0 > 0,\\ 1- \partial_p \lambda(p) & \nn_0 = 0.
\end{cases}
\end{equation}
Notice that we have chosen the indices in such a way that the weight of the variable $a_{i,k}$ is $\frac{k}{\nn_0+1}$, namely 
\begin{equation}
	(\nn_0+1) E = \sum_{k=2}^{\nn_0+1} k a_{0,k} \dell_{{ a_{0,k}}} + \sum_{j=1}^{\mm} a_{j,1} \dell_{{ a_{j,1}}} + \sum_{j=1}^{\mm} \sum_{k=1}^{\nn_j+1} (\nn_0+1+k) a_{j,\nn_0+1+k} \dell_{{ a_{j,\nn_0+1+k}}}.
\end{equation}
Explicitly, the unit vector field is $e = \frac{\partial }{\partial a_{0,\nn_0+1}}$ for $\nn_0 >0$ and $e= \sum_{j=1}^\mm \frac{\partial }{\partial a_{j,1}}$ for $\nn_0=0$.

For each $i=0, \dots , \mm$ we choose a function $k_i(p)$ such that $k_i^{\nn_i +1}(p) = \lambda(p)$ for $p$ in a neighbourhood of $a_{i,1}$, so that  $k_i^{-1}$ is a local coordinate centered at $a_{i,1}$.  In particular, $k_0(p)$ is always chosen such that $k_0(p) \sim p$ for $p\sim \infty$. Other choices of roots correspond to 
\begin{equation}
k_{i,\mu}(p) := e^{\frac{2 \pi \I}{\nn_i +1}\mu} k_i(p) 
\end{equation}
for $i=0, \dots , \mm$ and $\mu=0, \dots , \nn_i$. Notice that
\begin{align}
k_j(p) &= \hat{c}_j (p- a_{j,1})^{-1} + \dots, \qquad &&p \sim a_{j,1}, \quad j=1, \dots , \mm, \label{kj-asy} \\
k_0(p) &= p + \dots , \qquad &&p \sim a_{0,1} = \infty \label{k0-asy}
\end{align}
where $\hat{c}_j$ satisfies $(\hat{c}_j)^{\nn_j + 1} = a_{j, \nn_j+\nn_0+2}$.

Let $p_i(k)$ denote the inverse of $k_i(p)$ in a neighborhood of $k \sim \infty $ for $i=0, \dots, \mm$. It is easy to see that, for $k\sim\infty $
\begin{align} \label{pjkasym} 
p_j(k) &= a_{j,1}+ \sum_{l \geq1}  \frac1l \res_{a_{j,1}}{(k_j(p))^l} dp \cdot   k^{-l}, &j=1, \dots , \mm,\\
p_0(k) &=  k + \sum_{l \geq1}\frac1l \res_{\infty} {(k_0(p))^l} dp \cdot k^{-l}.
\end{align}
The first few terms in these expansions define the flat coordinates, namely
\begin{align}
	p_j(k)  & =  t^{j,\uno}+ \tfrac{1}{\nn_j+1} \big(  \tfrac {t^{j,1}}{k} + \cdots + \tfrac {t^{j,\nn_j}}{k^{\nn_j}} +\tfrac{t^{j,\ln}}{k^{\nn_j+1}} \big) + \dots ,& \ j=1,\dots,\mm,\\
	p_0(k) &= k - \tfrac{1}{\nn_0+1} \big(  \tfrac {t^{0,1}}{k} + \cdots + \tfrac {t^{0,\nn_0}}{k^{\nn_0}} \big) + \dots .
\end{align}
More explicitly, we have for $j=1,\dots,\mm$
\begin{align}
	t^{0,\alpha} &=   -\tfrac{\nn_0+1}{\alpha} \res_{\infty} (k_0(p))^\alpha dp,
	& \alpha = 1,\dots,\nn_0, \\
	t^{j,\alpha} & = \tfrac{\nn_j+1}{\alpha} \res_{a_{j,1}} (k_j(p))^\alpha dp,
	&
	\alpha = 1,\dots,\nn_j, \\
	t^{j,\ln} & = \res_{a_{j,1}} \lambda dp,  
	\\
	t^{j,\uno} & = a_{j,1}.  
\end{align}

The metric, associated with the choice of the primary differential $dp$, is given by
\begin{equation}
\eta( \partial', \partial'' )  = \sum_{|\lambda|<\infty} \res_{\lambda'(p)=0} \frac{\partial' \lambda(p) \partial'' \lambda(p)}{\lambda'(p)} dp.
\end{equation}
As usual this formula can be equivalently rewritten as minus the sum of residues at the poles of $\lambda$. The metric can be easily computed in flat coordinates by observing that 
\begin{equation}
\eta( \partial', \partial'' ) = - \sum_{i=0}^\mm (\nn_i +1) \res_\infty k^{\nn_i} \partial' p_i(k) \partial'' p_i(k) dk.
\end{equation}
In flat coordinates the metric is block diagonal with $\mm+1$ blocks of sizes $\nn_0,\nn_1,\dots,\nn_\mm$ and then $\mm$ blocks of size $2$; all blocks are antidiagonal with $1/(\nn_i+1)$ on the antidiagonal for the $i$th block (which is of size $\nn_i$) and with $1$ on the antidiagonal for the last $\mm$ blocks (that are of size $2$). Explicitly
\begin{equation} \label{eq: InnerProduct}
\eta( \partial_{ t^{i,\alpha}}, \partial_{{t}^{j,\beta}} ) =
\begin{cases}
(\nn_i + 1)^{-1} \delta_{i,j} \delta_{\alpha + \beta, \nn_i + 1}  & 1 \leq \alpha, \beta \leq \nn_i, \\
 \delta_{i,j} \left( \delta_{\alpha, \uno} \delta_{\beta, \ln} + \delta_{\beta, \uno} \delta_{\alpha, \ln} \right) & \alpha, \beta = \uno, \ln, \\
 0 & o.w.
\end{cases}
\end{equation}
for $(i,\alpha)$ and $(j, \beta)$ in the index set $\Ind$ defined by
\begin{equation}
\Ind = \{ (0, \alpha) \ | \ \alpha = 1, \dots , \nn_0 \} \cup \{ (j,\alpha) \ | \ j=1,\dots\mm, \ \alpha = 1,\dots,\nn_j, \uno, \ln \} .
\end{equation}

The unit vector field  in flat coordinates reads
\begin{equation}
e = \begin{cases}
	\frac{\partial }{\partial t^{0,\nn_0}}  & \nn_0 > 0,\\  \sum_{j=1}^{\mm} \frac{\partial }{\partial t^{j, \uno}}  & \nn_0 = 0,
\end{cases}
\end{equation}
while the Euler vector field is
\begin{align}
	E & = \sum_{i=0}^{\mm} \sum_{\alpha=1}^{\nn_i} \left(\tfrac{\alpha}{\nn_i+1} + \tfrac{1}{\nn_0+1}\right) t^{i,\alpha} \dell_{t^{i,\alpha}} 
+	\tfrac{1}{\nn_0+1} \sum_{j=1}^{\mm}  t^{j,\uno} \dell_{t^{j,\uno}} + 
	\tfrac{\nn_0+2}{\nn_0+1} \sum_{j=1}^{\mm}  t^{j,\ln} \dell_{t^{j,\ln}}.
\end{align}
We define the weights $\dd_{\hat{\alpha}}$ by $E =  \sum_{\hat{\alpha} \in \Ind} \dd_{\hat{\alpha}}t^{\hat{\alpha}} \partial_{t^{\hat\alpha}}$ and can check that
\begin{equation}
\eta^{\hat\alpha \hat\beta} \left(\dd_{\hat\alpha} + \dd_{\hat\beta} -\left(1+ \frac{2}{\nn_0+1} \right) \right) =0.
\end{equation}
This implies that 
\begin{equation}
\cV_{\hat\alpha}^{\hat\beta} := \left(\frac{2-\dd}{2} - \dd_{\hat\alpha} \right) \delta_{\hat\alpha}^{\hat\beta} 
\end{equation}
satisfies $\eta^{\hat\alpha \hat\beta}  \cV_{\hat\beta}^{\hat\gamma} \eta_{\hat\gamma \hat\sigma}   = - \cV^{\hat\alpha}_{\hat\sigma}$,
for conformal dimension or charge of the Dubrovin-Frobenius manifold  $\dd = \tfrac{\nn_0-1}{\nn_0+1}$.

Denote the degree of the superpotential $\lambda(p)$ and the dimension of the Hurwitz space $\calH_{0;\nn_0,\dots,\nn_\mm}$ (equal to  the number of critical points of the superpotential which are not poles) by
\begin{equation}
	\deg\coloneqq \textstyle\sum_{i=0}^\mm \nn_i + \mm+1, \qquad 	
	\dim\coloneqq \textstyle\sum_{i=0}^\mm \nn_i + 2\mm.
\end{equation}

Let $\tilde{p}_i$, $i=1, \dots, \dim$ be the critical points of $\lambda(p)$ and $u^i= \lambda(\tilde{p}_i)$ the critical values. It is well-known that the functions $u^i$ define local  coordinates on $\calH_{0;\nn_0,\dots,\nn_\mm}$.
The associative commutative product on the tangent spaces is defined by declaring that the critical values $u^i$ are canonical coordinates, namely that the associated canonical tangent vectors are idempotents. This completes the description of the Dubrovin-Frobenius manifold structure on the Hurwitz space $\calH_{0;\nn_0,\dots,\nn_\mm}$.

We prove the following result that will be used later. 
\begin{proposition}  \label{prop-G-form}
The rational function
\begin{align} \label{G-form}
	G_{\hat{\alpha}\hat{\beta}} \coloneqq \left(\dell_{t^{\hat{\alpha}}} \lambda \, \dell_{t^{\hat{\beta}}} \lambda - 
(\dell_{t^{\hat{\alpha}}}  \bullet \dell_{t^{\hat{\beta}}}  ) \lambda
	\right) \frac{1}{\dell_p\lambda} 	
\end{align}
has only poles at the poles of $\lambda(p)$; moreover
\begin{align} \label{dd-lambda-G}
	\partial_{t^{\hat{\alpha}}} \partial_{t^{\hat{\beta}}} \lambda (p)  = \partial_p G_{\hat{\alpha} \hat{\beta}}. 
\end{align}
\end{proposition}

\begin{proof}
Expressing $G_{\hat{\alpha}\hat{\beta}}$ in canonical coordinates and computing its expansion at $p \sim \tilde{p}_k$, we get
\begin{equation}
G_{ij} := \left( \partial_{u^i} \lambda \partial_{u^j} \lambda - 
C_{ij}^k \partial_{u^k} \lambda \right) \frac{1}{\partial_p \lambda} 
=\frac{\delta_{ij} \delta_{ik} - C_{ij}^k}{\lambda''(\tilde{p}_k)} (p-\tilde{p}_k)^{-1} 
+ \dots 
\end{equation}
where we used
\begin{equation}
\frac{\partial \lambda}{\partial u^i} = \delta_{ik} - \lambda''(\tilde{p}_k) (p-\tilde{p}_k) \frac{\partial \tilde{p}_k}{\partial u^i} + \dots  
\end{equation} 
Since the structure constants are equal to $C_{ij}^k = \delta_{ij} \delta_{ik}$, the poles are vanishing. 

The rational function
\begin{equation} \label{dd-lambda-G-1}
\partial_{t^{\hat{\alpha}}} \partial_{t^{\hat{\beta}}} \lambda (p) - \partial_p G_{\hat{\alpha} \hat{\beta}}
\end{equation}
has poles only at the poles of $\lambda(p)$. Near one of such poles $p\sim a_{i,1}$, $i=0, \dots ,\mm$, one can easily see that it is equal to
\begin{equation}
 - \left[ (\nn_i+1) k^{\nn_i} \frac{\partial_{t^{\hat\alpha}} \partial_{t^{\hat\beta}} p_i }{ \partial_k p_i} + C_{\hat{\alpha}\hat{\beta}}^{\hat{\gamma}} \frac{\partial_k \partial_{t^{\hat\gamma}}p_i}{\partial_k p_i} 
\right]_{k=k_i(p)}.
\end{equation}
For $k\sim\infty$, the function inside the square brackets behaves like $O(1)$ for $i=1, \dots , \mm$ and as $O(k^{-1})$ for $i=0$. It follows from~\eqref{kj-asy}-\eqref{k0-asy} that~\eqref{dd-lambda-G-1} has no poles, and must equal zero. 
\end{proof}

\subsection{Principal hierarchy} 

The principal hierarchy is a hierarchy of quasilinear evolutionary Hamiltonian PDEs associated with a Dubrovin--Frobenius manifold. In the case of a Hurwitz Dubrovin--Frobenius manifold, the Hamiltonian  densities can be expressed in terms of the superpotential~\cite[Proposition 6.3]{Dubrovin1996Geometry}. In this section we discuss such explicit expressions for the Hurwitz Dubrovin--Frobenius manifold $\calH_{0;\nn_0,\dots,\nn_\mm}$ under consideration.

Let us define, for $j= 1, \dots , \mm$ and $q \geq0$, 
\begin{align} \label{thetas}
\theta_{(0,\alpha),q} &= - c_{(0,\alpha),q} \res_\infty  k_0^{(q+1)(\nn_0+1)-\alpha} dp, \qquad \alpha = 1, \dots , \nn_0, \\
\theta_{(j,\alpha), q} &= c_{(j,\alpha),q} \res_{a_{j,1}} k_j^{(q+1)(\nn_j+1)-\alpha} dp,  \qquad \alpha=1, \dots , \nn_j, \\
\theta_{(j, \uno), q} &= \tfrac{1}{(q+1)!} \res_{a_{j,1}} \lambda^{q+1} dp.
\end{align}
The constants $c_{(i, \alpha), q}$ are defined for $i=0, \dots , \mm$, $\alpha=1, \dots , \nn_i$, $q \geq0$ as
\begin{equation} \label{eq: Definition c i alpha q}
c_{(i,\alpha), q} = \left[ (\nn_i +1) \left( 1-\frac{\alpha}{\nn_i + 1} \right)_{q+1} \right]^{-1}.
\end{equation}
For $n\geq0$, the Pochhammer symbol or rising factorial is defined by 
\begin{equation}
(a)_n = a (a+1) \cdots (a+n-1) 
\end{equation}
and $(a)_0=1$, so that we have $(1)_n = n!$.  

A further family of Hamiltonian densities are expected~\cite{Dubrovin1996Geometry} to be given by the following principal value integrals
\begin{equation}
\tilde\theta_{(j, \ln), q} = p.v.\int_{\infty}^{a_{j, 1}} \frac{\lambda^q}{q!} dp.
\end{equation}
Let us carefully discuss the definition of the principal value integral appearing in this expression and its reformulation in terms of a contour integral containing the logarithm. 

It is convenient to recall the definitions of asymptotic sequence, asymptotic expansion and of divergent part. Let $( f_l(\lambda) )_{l\in \Z}$ be an asymptotic sequence for $\lambda \sim a$ where $a \in \C \cup \{ \infty \}$, namely $f_l(\lambda)$ are functions defined in a domain $D \subset \C$ having $a$ as limit point, such that $f_{l+1} = o( f_l)$ when $\lambda \to a$. Let us assume that $f_0 = 1$. The function $f(\lambda)$ defined on $D$ has asymptotic expansion $f(\lambda) \sim \sum_{l\geq k} c_l f_l(\lambda)$ for constant coefficients $c_l \in \C$ if
\begin{equation} \label{asexp}
f(\lambda) - \sum_{l=k}^n c_l f_l(\lambda) = o(f_{n})
\end{equation}
as $\lambda\to a$, for every $n \geq k$.
We define the divergent part of $f$ w.r.t. the asymptotic sequence $( f_l )_{l\in\Z}$ as 
\begin{equation}
\mathrm{div}(f)(\lambda) = \sum_{l=k}^{-1} c_l f_l(\lambda)
\end{equation}
which corresponds to the divergent terms in~\eqref{asexp}. 

The principal value of the integral of a meromorphic function $f(p)$ with respect to $\lambda(p)$ is usually defined by subtracting the divergent part of the integral written in terms of the local coordinates defined by $\lambda$ near the poles. More in detail, let $\lambda(p)$ have a pole in $a$ of order $n+1$. We choose a root $k(p)$ near $a$ such that $k(p)^{n+1} = \lambda(p)$. Let $f(p)$ be meromorphic with a pole of order $m$ in $a$. The principal value is defined as
\begin{equation}
p.v. \int_{p_0}^{a} f(p) dp = \lim_{q \to a} \left[   
\int_{p_0}^{q} f(p) dp - g_+(k(q))
\right]
\end{equation}
where $g_+(k)$ is the divergent part of 
\begin{equation}
g(k) = \int_{p_0}^{p(k)} f(p) dp
\end{equation}
for $k \sim \infty$, namely a polynomial in $k$ (without constant term) plus $c \log k$ for some constant $c$. The asymptotic series implicitly used here is given by the powers of $k$ and by $\log k$.
For example, it is easy to see that
\begin{equation}
p.v. \int_{p_0}^\infty dp 
= \lim_{q \to \infty} \left[  \int_{p_0}^q dp - k_0(q) \right]
=-p_0 .
\end{equation}
Notice that a choice of a branch of the logarithm is implicit in the definition of the principal value integral. 

The following two results relate the principal value of the integral of a meromorphic function $f(p)$ with respect to $\lambda(p)$ to a contour integration involving the logarithm.

\begin{lemma} \label{lemma-int-2}
Let $\lambda(p)$ have a pole in $a$ of order $n+1$. We have
\begin{equation}
p.v. \int_{p_0}^a f(p) \ dp 
= \frac{1}{n+1} \frac{1}{2 \pi \I} \int_{\cC} f(p) ( \log \lambda(p)  + \pi \I (n+1)  )   dp
\end{equation}
where $\cC$ is a anti-clockwise path from $p_0$ around $a$. 
\end{lemma}
\begin{lemma} \label{lemma-int-1}
Let $\lambda(p)$ have a pole at $p\sim\infty$ of order $n+1$. We have 
\begin{equation}
p.v. \int_{p_0}^\infty f(p) \ dp 
= - \frac{1}{n+1} \frac{1}{2 \pi \I} \int_{\cC} f(p) ( \log \lambda(p)  - \pi \I (n+1)  )   dp 
\end{equation}
where $\cC$ is a path  moving from the point $p_0$ to an anti-clockwise large circle. 
\end{lemma}

\begin{proof}[Proof of Lemmata~\ref{lemma-int-2} and~\ref{lemma-int-1}]
By a change of variable $p = p(k)$ we rewrite
\begin{equation}
g(k) = \int_{k(p_0)}^k s(\kappa) d\kappa
\end{equation}
where 
\begin{equation}
s(k) = f(p(k)) p'(k) = \sum_{l} s_l k^l .
\end{equation}
We then have that 
\begin{equation}
g(k)_+ = \sum_{l\geq0} \frac{s_l}{l+1} k^{l+1} + s_{-1} \log k .
\end{equation}
Let $\cC(q)$ be a small anti-clockwise path from $q$ around $a$ to $q$. One can easily, using the following lemma, that 
\begin{equation}
\frac{1}{n+1} \frac{1}{2\pi \I} \int_{\cC(q)} f(p) (\log \lambda(p) + (n+1) \pi \I) dp =   -g(k(q))_+ + O(k(q)^{-1}).
\end{equation}
Finally observe that the integral along the path $\cC$ as in Lemma~\ref{lemma-int-2} is equal to
\begin{equation}
\int_{\cC} f(p) \log \lambda(p) dp = \int_{\cC(q)} f(p) \log \lambda(p) dp + 2\pi \I (n+1) \int_{p_0}^q f(p) dp.
\end{equation}
Substituting and taking the limit $q \to a$ we prove Lemma~\ref{lemma-int-2}.

The case of principal value integral for a pole at $\infty$ is done similarly. 
\end{proof} 

\begin{lemma}
For $s(k)$ holomorphic in a neighbourhood of $k=\infty$ with a pole at $k=\infty$. Let $C(k)$ be a simple path from $k$ to $k$ going around $\infty$ once in the positive direction (namely a large circle in the clockwise direction). Let $\log$ denote a branch of logarithm with a cut passing by $k$ and going to $\infty$. Then 
\begin{equation}
\frac{1}{2\pi \I }\int_{C(k)} s(\kappa) ( \log(\kappa) + \pi \I ) d\kappa = - S(k) 
\end{equation}
where, given the Laurent expansion $s(k) = \sum_{l} s_l k^l$ at $k=\infty$, we define the primitive 
\begin{equation}
S(k) = \sum_{l\not= -1} s_l \dfrac{k^{l+1}}{l+1} + s_{-1} \log(k).
\end{equation}
\end{lemma}
\begin{proof}
First perform the calculation for $s(k)$ without residue at infinity, which is a simple integration by parts. When allowing for a residue at $\infty$, we get an extra term 
\begin{equation}
\frac{ s_{-1}}{2 \pi \I} \int_{C(k)} \frac{\log \kappa}{\kappa} d \kappa = - s_{-1} (\log k - \pi \I). 
\end{equation}
\end{proof}
Notice that in the proof of the Lemma~\ref{lemma-int-1} above we have to take into account the different orientation of the path $C$ which induces an extra sign change in the formula, due to the multivaluedness of the integrand. 

We now want to fix an order for the poles, the cuts defining the logarithms, and the paths $\cC_{a_{j,1}}$ and $\cC_\infty$. We assume that $\Im( a_{j', 1}) < \Im (a_{j, 1})$ if $j' > j$, and that the cuts are along $a_{j,1} + \R_-$. If the arguments are measured w.r.t. the positive real semi-axis as usual 
\begin{equation} \label{eq:calibration-log-branches}
\arg (a_{j, 1} -a_{j', 1})  - \arg (a_{j', 1} -a_{j, 1}) =  \pi \qquad \text{for $j' > j$}.
\end{equation}
Let $p_0$ be a point which is not on the cuts and for $j=1, \dots , \mm$ let $\cC_{a_{j,1}}$ be an anti-clockwise simple path from $p_0$ going around $a_{j,1}$ and crossing only the cut $a_{j,1} + \R_-$. The concatenation of the paths $\cC_{a_{1,1}}, \dots , \cC_{a_{\mm,1}}$ in this particular order gives the path $\cC_\infty$ which is a large anti-clockwise path issuing from $p_0$. 

Applying Lemmata~\ref{lemma-int-2} and~\ref{lemma-int-1} we immediately obtain
\begin{align} \label{th-ti-int}
\tilde\theta_{(j, \ln), q} &=   \frac{1}{\nn_j+1} \frac{1}{2 \pi \I} \int_{\cC_{a_{j,1}}} \frac{\lambda^q}{q!}  ( \log \lambda(p)  + \pi \I (\nn_j+1)  )   dp  \\ \notag 
& \quad +  \frac{1}{\nn_0+1} \frac{1}{2 \pi \I} \int_{\cC_\infty} \frac{\lambda^q}{q!}  ( \log \lambda(p)  - \pi \I (\nn_0+1)  )   dp.
\end{align}
We can also express this in terms of residues:
\begin{proposition} \label{prop-th-ti}
We have: 
\begin{align} \label{th-ti-res}
\tilde\theta_{(j, \ln), q} &=  \res_{a_{j,1}}\frac{\lambda^q}{q!}\left[ \log ((p-a_{j,1})k_j ) \right] dp - \res_{\infty} \frac{\lambda^q}{q!} \left[ \log \left( \frac{k_0}{p- a_{j,1}}  \right)  \right] dp \\ \notag
& \quad + \sum_{s\not= j} \res_{a_{s,1}} \frac{\lambda^q}{q!} \log(p-a_{j,1}) dp  -\pi \I \left[ \sum_{j'=1}^{j-1} - \sum_{j'=j+1}^\mm\right] \res_{a_{j',1}} \frac{\lambda^q}{q!}dp.
\end{align}
\end{proposition}

In the next section it will be shown that the functions $\tilde\theta_{(j, \ln), q}$ do not provide a solution to the deformed flatness equations and need to be supplemented by some correction terms. We give here a possible choice of the correction terms. Let us define
\begin{align}
\hat\theta_{(j, \ln), q} &= p.v.\int_{\infty}^{a_{j, 1}} \frac{\lambda^q}{q!} dp - \left( \frac{\ch(q)}{\nn_j+1} - \pi \I \right) \theta_{(j, \uno), q-1} \\ 
&- \left( \frac{\ch(q)}{\nn_0+1} - \pi \I \right) \sum_{j'=1}^{j-1} \theta_{(j', \uno), q-1}  
- \left( \frac{\ch(q)}{\nn_0+1} + \pi \I \right) \sum_{j'=j}^{\mm} \theta_{(j', \uno), q-1}. \notag
\end{align}
The constants $\ch(q)$ denote the harmonic numbers $\ch(q) = \sum_{j=1}^q \frac{1}{j}$. We set $\theta_{(j,\uno),-1}=0$, $j=1,\dots,\mm$,
and $\ch(0)=0$.

The corresponding expression in terms of residues, given the above choice of cuts, is given by
\begin{align} 
\hat\theta_{(j, \ln), q} &=  \res_{a_{j,1}}\frac{\lambda^q}{q!}\left[ \log ((p-a_{j,1})k_j ) -\frac{\ch(q)}{\nn_j+1}\right] dp\\ \notag 
& \quad - \res_{\infty} \frac{\lambda^q}{q!} \left[ \log \left( \frac{k_0}{p- a_{j,1}}  \right)  -\frac{\ch(q)}{\nn_0+1}\right] dp \\ \notag
& \quad + \sum_{s\not= j} \res_{a_{s,1}} \frac{\lambda^q}{q!} \log(p-a_{j,1}) dp .
\end{align}

\begin{remark}
This formula together with the remaining definitions given in~\eqref{thetas} reproduce exactly the formulas for the Hamiltonian densities of the principal hierarchy given in~\cite{ma2024principalhierarchyfrobeniusmanifolds}. 
\end{remark}

\begin{remark} \label{theta-k-res}
We note here for later use that we can rewrite this expression in the $q=1$ case as a sum of residues at $k=\infty$
\begin{align}
\hat\theta_{(j,\ln), 1} =& - \res_{\infty} (\nn_j+1) k^{\nn_j}  f_j ( \log (k f_j) -  1) dk \\ \notag 
 & - \res_{\infty} (\nn_0+1) k^{\nn_0}  f_0 ( \log (k^{-1} f_0) -  1) dk \\ \notag 
 & - \sum_{s\not= j}  \res_{\infty} (\nn_s+1) k^{\nn_s}  f_s ( \log (f_s) -  1) dk 
\end{align}
where $f_i(k) := p_i(k) - a_{j,1}$. This type of expression can be generalised for $q \geq1$.
\end{remark}

Finally, even these Hamiltonian densities, despite providing a solution of the deformed flatness equations, do not satisfy the crucial property of being associated to a symplectic $S$ matrix. As it will be shown in the next section we need an extra correction. Taking such correction into account we obtain following final form of these Hamiltonian densities:
\begin{align} \label{theta-final}
\theta_{(j, \ln), q} &=  \res_{a_{j,1}}\frac{\lambda^q}{q!}\left[ \log ((p-a_{j,1})k_j ) -\frac{\ch(q)}{\nn_j+1}\right] dp- \res_{\infty} \frac{\lambda^q}{q!} \left[ \log \left( \frac{k_0}{p- a_{j,1}}  \right)  -\frac{\ch(q)}{\nn_0+1}\right] dp 
\\ \notag &  \quad 
+ \sum_{s\not= j} \res_{a_{s,1}} \frac{\lambda^q}{q!} \log(p-a_{j,1}) \, dp
+ \pi \I \sum_{s > j} \res_{a_{s,1}} \frac{\lambda^q}{q!} \, dp .
\end{align}

\begin{remark}
When $q=0$ only the residue at $\infty$ is nonzero, giving $a_{j,1}$ as expected. 
\end{remark}

\subsection{Calibration and \texorpdfstring{$S$}{S}-matrix} \label{sec: Calibration}

The functions $\theta_{\alpha, p}$ defined in the previous section provide a choice of calibration for the Hurwitz Dubrovin-Frobenius manifold $\calH_{0;\nn_0,\dots,\nn_\mm}$ as shown below. 

\begin{proposition}
The functions ${\theta}_{\hat{\alpha}, q}$ satisfy flatness equations
\begin{align} \label{flatness-1}
\partial_{\hat{\alpha}} \partial_{\hat{\beta}} {\theta}_{\hat{\mu}, q} &= C_{\hat{\alpha} \hat{\beta}}^{\hat{\gamma}} \partial_{\hat{\gamma}} {\theta}_{\hat{\mu}, q-1}, \\
\label{flatness-2}
(p+1) S_{p+1} + [S_{p+1} , \cV ] &= E \bullet S_p - S_p R_1
\end{align}
and the twisted orthogonality condition 
\begin{equation}
S^*(-z) S(z) = 1, 
\end{equation}
where
\begin{equation}
(R_1)_{\hat\alpha}^{\hat\beta}   =  
\sum_{j=1}^\mm \delta_{\hat\alpha}^{(j, \ln)} \left(  \frac{\delta_{(j, \uno)}^{\hat\beta}}{\nn_j+1} + \frac{\sum_{l=1}^\mm \delta_{(l,\uno)}^{\hat\beta}}{\nn_0+1}  \right). 
\end{equation}
The matrices $S_p$ denote the gradients of $\theta_{\hat\alpha,  p}$, namely
\begin{equation}
S_{p; \hat\alpha}^{\hat\beta} = \eta^{\hat\beta \hat\gamma} \partial_{\hat\gamma} \theta_{\hat\alpha, p } 
\end{equation}
and we we define
\begin{equation}
S(z)= \sum_{p \geq0} S_p z^{-p}.
\end{equation}
Moreover we have that $\theta_{\hat{\alpha}, 0} = \eta_{\hat\alpha, \hat\beta} {t}^{\hat{\beta}}$, namely that $S_0 = 1$. 
\end{proposition}

\begin{remark}
In general we have that $(R_1)_{\hat\alpha}^{\hat\beta} $ is non-zero only if $\dd_{\hat\alpha}- \dd_{\hat\beta}=1$ and in such case equals $(E \bullet )_{\hat\alpha}^{\hat\beta} $. In our case, notice that $\dd_{\hat\alpha}- \dd_{\hat\beta}=1$ if and only if $\hat\alpha = (j, \ln)$ and $\hat\beta = (j', \uno)$, and this is the only case when such difference is a positive integer. 
\end{remark}

\begin{proof}
Let us begin by considering equation~\eqref{flatness-1}. It follows from~\eqref{G-form} and~\eqref{dd-lambda-G} that for any $\sigma>0$ 
\begin{equation}
\partial_{\hat{\alpha}} \partial_{\hat{\beta}} k_i^\sigma = 
\frac{\sigma}{\nn_i+1} \left[
C_{\hat{\alpha} \hat{\beta}}^{\hat \gamma} \partial_{\hat{\gamma}} k_i^{\sigma - (\nn_i +1)} + 
 \partial_p\left(  G_{\hat{\alpha} \hat{\beta}} k_i^{\sigma - (\nn_i +1)} \right) 
 \right],
\end{equation}
where $i=0, \dots , \mm$ and $\hat{\alpha}, \hat{\beta}, \hat{\gamma} \in \Ind$. Hence~\eqref{flatness-1} is satisfied for $\hat{\mu} = (j, \uno)$, $j=1, \dots , \mm$ and  
for $\hat{\mu} = (i, \alpha)$, $i=0, \dots ,\mm$, $\alpha = 1, \dots , \nn_i$, $q >0$ when 
\begin{equation}
c_{(i, \alpha), q-1} = c_{(i,\alpha),q} \left( q+1 - \frac{\alpha}{\nn_i+1} \right).
\end{equation}

Let us now consider the case $\hat{\mu} = (j, \ln)$, $j=1, \dots , \mm$. It is convenient, for pedagogical reasons, to first consider the case of $ \tilde{\theta}_{(j,\ln),q}$. We can use the representation~\eqref{th-ti-int} provided by Lemmas~\ref{lemma-int-2}--\ref{lemma-int-1} to derive the principal values integral, obtaining for $q\geq 1$
\begin{equation}
\partial_{\hat{\alpha}} \partial_{\hat{\beta}} \tilde{\theta}_{(j,\ln),q} = C_{\hat{\alpha} \hat{\beta}}^{\hat \gamma} \partial_{\hat{\gamma}} \left[ \tilde{\theta}_{(j,\ln),q-1} + \frac{1}{\nn_j+1} \frac{1}{q} \theta_{(j,\uno), q-2} -   \frac{1}{\nn_0+1} \frac{1}{q} \theta_{(0,\uno), q-2}  \right],
\end{equation}
where we introduced the notation 
\begin{equation}
\theta_{(0,\uno),q} = \res_{\infty} \frac{\lambda^{q+1}}{(q+1)!} dp = - \sum_{j=1}^\mm \res_{a_{j,1}} \frac{\lambda^{q+1}}{(q+1)!} dp = - \sum_{j=1}^\mm \theta_{(j,\uno),q}.
\end{equation}
It follows that the functions $\tilde{\theta}_{(j,\ln),q}$ do not satisfy~\eqref{flatness-1}. As one can easily check, thanks to the correction terms including $\ch(q)$, ${\hat\theta}_{(j,\ln),q}$ satisfies~\eqref{flatness-1}. 

Let us now consider equation~\eqref{flatness-2}. By observing that 
\begin{equation}
E(k_i) = \frac{1}{\nn_i+1} k_i -\frac{1}{\nn_0+1} p \partial_p k_i,  
\end{equation}
one can check that for $\hat{\alpha} = (j, \uno)$, $j=1, \dots , \mm$ and  
for $\hat{\alpha} = (i, \alpha)$, $i=0, \dots ,\mm$, $\alpha = 1, \dots , \nn_i$, $q \geq0$
\begin{equation}
E(\theta_{\hat\alpha, q}) = \left( q + 2-\dd -\dd_{\hat\alpha} \right) \theta_{\hat\alpha, q} .
\end{equation}
In the case $\hat{\alpha} = (j, \ln)$, $j=1, \dots , \mm$, observing that 
\begin{equation}
E(\lambda^q (\log \lambda + c) ) = q \lambda^q ( \log \lambda + c 
) + \lambda^q - \frac{1}{\nn_0+1} p \partial_p ( \lambda^q ( \log \lambda + c ) )
\end{equation}
and representing the principal value integral as integration over paths as above, one obtains 
\begin{equation}
E({\hat\theta}_{(j,\ln),q})= \left(q + 2-\dd -\dd_{(j,\ln)} \right) {\hat\theta}_{(j,\ln),q} + \frac{1}{\nn_j+1} \theta_{(j,\uno), q-1} -   \frac{1}{\nn_0+1} \theta_{(0,\uno), q-1}.
\end{equation}
Let us now denote by $\tilde{S}_p$ and $\tilde{S}(z)$ the matrices defined as above but using ${\hat\theta}_{(j,\ln),q}$ instead of ${\theta}_{(j,\ln),q}$. 
The previous equation implies that
\begin{equation} \label{ESSS}
E(\tilde{S}_{q; \hat\alpha}^{\hat\beta} )
=\left( q - \dd_{\hat\alpha} + \dd_{\hat{\beta}} \right) \tilde{S}_{q; \hat\alpha}^{\hat\beta} + \sum_{j=1}^{\mm} \delta_{\hat{\alpha}}^{(j,\ln)} \left(  \frac{1}{\nn_j+1}  \tilde{S}_{q-1; (j, \uno)}^{\hat\beta}  +   \frac{1}{\nn_0+1} \sum_{l=1}^{\mm}  \tilde{S}_{q-1; (l, \uno)}^{\hat\beta} \right)
\end{equation}
which is equivalent to~\eqref{flatness-2} once we observe that~\eqref{flatness-1} implies
\begin{equation}
E \bullet  \tilde{S}_p = E (\tilde{S}_{p+1}). 
\end{equation}

By the definition of flat coordinates and flat metric one can finally check that the $S_0 = \tilde{S}_0 =1$. 

So far we have proved that $Y = \tilde{S}(z) z^{-\cV} z^{- R_1}$ is a fundamental solution of the system 
\begin{equation} \label{eq: Deformed Flat Connection}
z \partial_{\hat\alpha} Y =  \partial_{\hat\alpha} \bullet  Y,  \qquad -z \partial_z Y = \left(\cV + \frac{ E \bullet}{z} \right) Y, 
\end{equation}
namely that the functions $\theta_{\hat\alpha, p}$ are the coefficients of the expansions of the analytic part of a Levelt system of deformed flat coordinates, see~\cite{Dubrovin2005Normal} and~\cite{Dubrovin1999Painleve}.

Note however that $\tilde{S}$ is not symplectic, or, in other words, that the twisted orthogonality condition does not hold, $\tilde{S}^*(-z) \tilde{S}(z) \not = 1$.
Indeed, let $A(z) := \tilde{S}^*(-z) \tilde{S}(z)$. It follows from~\eqref{flatness-2} that
\begin{equation} \label{eq: Equation for S(z)}
-z^2 \partial_z \tilde{S}(z) + z[\tilde{S}(z) , \cV] =  E \bullet \tilde{S}(z) -  \tilde{S}(z) R_1
\end{equation}
and therefore that
\begin{equation} \label{zAVReq}
-z \partial_z A(z) = [ \cV + \frac1z R_1, A(z)].
\end{equation}
Expanding $A(z) = \sum_{k \geq0} A_k z^{-k}$, we easily see that $A(z) = 1$ if and only if $(A_{1})_{(j, \ln)}^{(j', \uno)} =0$. This is equivalent to the fact that $\tilde{S}_{1; (j', \ln)}^{(j, \uno)}$ is symmetric in $j$, $j'$. To compute this, observe that we can write the function $\hat\theta_{(j,\ln), 1}$ as 
in Remark~\ref{theta-k-res}. It follows that, for any coordinate $t$, we have
\begin{align}
\partial_t \hat\theta_{(j,\ln), 1} =& - \res_{\infty} (\nn_j+1) k^{\nn_j}   \log (k f_j) \partial_t f_j   dk  - \res_{\infty} (\nn_0+1) k^{\nn_0}   \log (k^{-1} f_0) \partial_t f_0 dk \\ \notag 
 & - \sum_{s\not= j}  \res_{\infty} (\nn_s+1) k^{\nn_s}  \log (f_s) \partial_t f_s dk. 
\end{align}
Taking into account the behaviour of $p_i(k)$ at $k\sim\infty$ computed at the beginning of this section, see Equation~\eqref{pjkasym}, we see that 
\begin{equation} \label{SSS1ex}
\tilde{S}_{1; (j, \ln)}^{(j', \uno)} = \frac{\partial \hat\theta_{(j,\ln), 1}}{\partial t^{j',\ln}} = \begin{cases}
\log ( a_{j',1} - a_{j,1} ) &j' \not= j, \\ 
\log \frac{t^{j,1}}{\nn_j +1}  & j' = j, \ \nn_j \not=0, \\
\log t^{j, \ln} & j' = j, \ \nn_j =0.
\end{cases}
\end{equation}

Since below we use the Givental formula for the total descendant potential, we need a symplectic calibration $S(z)$. One can easily check that any other solution $S(z)$ of Equation~\eqref{eq: Equation for S(z)} is obtained by right multiplication of $\tilde{S}(z)$ by $C(z) = 1 + C_1 z^{-1} + \dots $ where $C(z)$ satisfies~\eqref{zAVReq}. All the coefficients are determined once we choose the only non-zero component of $C_1$, namely $(C_1)^{(j, \uno)}_{(j', \ln)}$. For $S(z)$ to satisfy the twisted orthogonality condition we have to choose the skew-symmetric part of $(C_1)^{(j, \uno)}_{(j', \ln)}$ in $j, j'$ as    
\begin{equation}
- \frac12 \left( \tilde{S}_{1; (j', \ln)}^{(j, \uno)} - \tilde{S}_{1; (j, \ln)}^{(j', \uno)}   \right) , 
\end{equation}
while the symmetric part in $j, j'$ is arbitrary, but for the computations with the descendant potential in Section~\ref{sec:Hirota} we choose it to be $\tfrac{\pi\I}{2}$ for $j\not= j'$ and $0$ for $j=j'$. Thus,
\begin{align}
		(C_1)^{(j, \uno)}_{(j', \ln)} = 
		\begin{cases}
			- \frac12 \left( \tilde{S}_{1; (j', \ln)}^{(j, \uno)} - \tilde{S}_{1; (j, \ln)}^{(j', \uno)} \right) +\tfrac{\pi\I}{2} & j\not= j';
			\\
			0 & j=j',
		\end{cases}
\end{align}
and accordingly we have 
\begin{align}
S^{(j',\uno)}_{1;(j,\ln)}=\log\big( a_{\min(j,j'),1}-a_{\max(j,j'),1}\big), \qquad \text{for } j\neq j'.
\end{align}

Recall the choice of order of poles and of cuts given just before Proposition~\ref{prop-th-ti}. 
It follows that $(C_1)^{(j,\uno)}_{(j',\ln)}=\pi\I$ if $j'<j$ and $0$ otherwise. 
The remaining $C_k$ are uniquely determined via 
\begin{equation}
(k+ \dd_{\hat{\alpha}} - \dd_{\hat{\beta}} ) (C_k)^{\hat{\alpha}}_{\hat{\beta}} = [R_1, C_{k-1}]^{\hat{\alpha}}_{\hat{\beta}} .
\end{equation}
We can easily see that $C_2$ vanishes, and therefore all remaining $C_k$ vanish too. Thus, the resulting matrix $S(z)$ that is used in the rest of the paper for the definition of the total descendant potential is given by
\begin{align} \label{eq:final-calibration}
    S(z)\coloneqq \tilde{S}(z) (1 + C_1 z^{-1}).
\end{align}
A family of $\theta_{\hat{\alpha}}$ which satisfy the twisted orthogonality condition is therefore given by those defined in~\eqref{thetas} together with
\begin{align}
\theta_{(j, \ln), q} & = \hat\theta_{(j, \ln), q} + \pi \I \sum_{j'>j} \theta_{(j', \uno),q-1}
\end{align} 
which coincides with the definition given in~\eqref{theta-final}.
\end{proof}

\section{Period vectors} \label{sec: Period vectors}

\subsection{One-point cycle and vanishing cycle period vectors}

Given a one-point cycle $p(\lambda, t)$ defined on some domain in the $\lambda$-plane, we define the corresponding one-point cycle period vector $I_p^{(0)}$ as 
\begin{equation}
(I_p^{(0)}(\lambda, t))^{\hat{\alpha}} = -\frac12 \eta^{\hat{\alpha} \hat{\beta}} \frac{\partial p(\lambda, t)}{\partial t^{\hat{\beta}}}. 
\end{equation}
For $l\geq0$ we define
\begin{equation}
I_p^{(l+1)}(\lambda, t) = \partial_\lambda I_p^{(l)}(\lambda, t).
\end{equation}
Let $u$ be the critical value associated to the simple critical point $\tilde{p}$ and let $\gamma$ be a path from $u$ to $\lambda$ in the $\lambda$-plane such that it has a lift to the $p$ plane that goes from $\tilde{p}$ to $p(\lambda, t)$. 
Let us define the one-point cycle period vector  $I_p^{(l)}$ for $l<0$ with respect to $u$ as
\begin{equation} \label{intela}
I_p^{(l)}(\lambda, t)  = \int_u^\lambda I_p^{(l+1)}(\rho, t)  d \rho.
\end{equation}
We will eventually provide a choice of cuts in the $\lambda$-plane so that the period vectors are single valued as functions over the cut $\lambda$-plane. In such case the path of integration is required to avoid the cuts and therefore the integral does not depend on the choice of path in the cut $\lambda$-plane. 

Notice that, considered as functions on the $p$-plane, the periods $I_p^{(l)}(\lambda(p,t), t)$ are single-valued functions for $l \geq0$ but they are in general multi-valued for $l<0$ since the integral can give nontrivial contributions at the poles of the superpotential. 

\begin{lemma}
The one-point period vectors satisfy the equations
\begin{equation} \label{Ip-eqs}
(\lambda \partial_\lambda + E + \cV +  \frac{1}{2} +l ) I_p^{(l)} = 0, \qquad \partial_{\hat{\alpha}} \bullet \partial_\lambda I_p^{(l)} + \partial_{\hat{\alpha}} I_p^{(l)} = J_{\hat{\alpha}}^{(l)},
\end{equation}
where
\begin{equation}
J_{\hat{\alpha}}^{(l)} = \begin{cases}
0 & l \geq 0, \\ \frac{(\lambda - u)^{-l-1}}{(-l-1)!} (\partial_{\hat{\alpha}} \bullet  - \partial_{\hat{\alpha}} u ) \tilde{I} & l<0, 
\end{cases}
\end{equation}
and $\tilde{I}^{\hat{\alpha}} = -\frac12 \eta^{\hat{\alpha} \hat{\beta}}  \frac{\partial \tilde{p}}{\partial t^{\hat{\beta}}}$.
\end{lemma}

\begin{proof}
From the standard identities for the derivatives of the inverse $p(\lambda, t)$ in terms of the derivatives of $\lambda(p, t)$, see Remark~\ref{lambda-ids}, and from Proposition~\ref{prop-G-form} it follows that
\begin{equation} \label{pppmpppp}
\partial_{\hat{\alpha}} \partial_{\hat{\beta}} p(\lambda, t) = - \partial_{\hat{\alpha}} \bullet \partial_{\hat{\beta}}  \partial_\lambda p (\lambda, t)
\end{equation}
which essentially proves the second equation in~\eqref{Ip-eqs} in the case $l=0$. Moreover it is easy to see from the definition of the Euler vector field that
\begin{equation}
\lambda \partial_\lambda p(\lambda, t) = \frac{1}{\nn_0 +1} p(\lambda, t) - E(p(\lambda, t)).
\end{equation}
Taking the gradient of the previous equation we get 
\begin{equation}
(\lambda \partial_\lambda + E + \cV +  \frac{1}{2} ) I_p^{(0)} = 0 
\end{equation}
which implies the first equation in~\eqref{Ip-eqs} for $l=0$. 
Both equations in~\eqref{Ip-eqs} for $l>0$ follow from the $l=0$ case simply by deriving $l$ times w.r.t. $\lambda$.  

For negative $l$ we need to use the definition~\eqref{intela}. Observe that for $\lambda \sim u$ we have 
\begin{equation} \label{asyppp}
p(\lambda, t) \sim \tilde{p} + \sqrt{\frac{2}{\lambda''(\tilde{p})}} (\lambda - u)^{1/2}  - \frac{\lambda'''(\tilde{p})}{3 (\lambda''(\tilde{p}))^2}  (\lambda - u) + \dots 
\end{equation}
therefore
\begin{equation} \label{asy-I0}
(I_p^{(0)})^{\hat{\alpha}} \sim \eta^{\hat{\alpha} \hat{\beta}} \frac{\partial u}{\partial t^{\hat{\beta}}} \frac14  \sqrt{\frac{2}{\lambda''(\tilde{p})}} (\lambda - u)^{-1/2} + \dots 
\end{equation}
therefore for $l<0$ the integral defining $I_p^{(l)}$ is well-defined and $I_p^{(l)}(u, t) =0$. 

If $l \leq -2$ one proceeds by recursion. Indeed, assuming the equations above hold for $l+1$, we have 
\begin{align}
\partial_{\hat{\alpha}} I_p^{(l)} &= \partial_{\hat{\alpha}} \int_u^\lambda I_p^{(l+1)}  d \rho=\int_u^\lambda  \partial_{\hat{\alpha}}  I_p^{(l+1)}  d \rho \\ 
&= - \int_u^\lambda \partial_{\hat{\alpha}} \bullet \partial_\rho I_p^{(l+1)} d \rho + \int_u^\lambda J_{\hat{\alpha}}^{(l+1)} d\rho = - \partial_{\hat{\alpha}} \bullet \partial_\lambda  I_p^{(l)} + J_{\hat{\alpha}}^{(l)}
\end{align}
which holds because $I_p^{(l+1)}(u) = 0$ for $l\leq-2$. Similarly, one proves the first equation in~\eqref{Ip-eqs} in the case $l \leq -2$.

Notice that in the remaining case $l=-1$ we cannot move the derivative under the sign of integration, as in the previous computation, since we would obtain a divergent integral. Instead, defining $K_{\hat\alpha \hat\beta}$ by
\begin{equation}
\left( \partial_{\hat\alpha} \bullet \partial_\lambda I^{(-1)}_p + \partial_{\hat\alpha} I^{(-1)}_p \right)^{\hat{\gamma}} = -\frac12 \eta^{\hat\gamma \hat\beta } K_{\hat\alpha \hat\beta} ,
\end{equation}
we observe that it is equal to 
\begin{equation}
K_{\hat\alpha \hat\beta} = \partial_{\hat{\alpha}} \int_u^\lambda \partial_{\hat\beta} p(\rho, t) d \rho + C_{\hat\alpha \hat\beta}^{\hat\gamma} \partial_{\hat\gamma} p(\lambda, t) 
\end{equation}
and that it has vanishing $\lambda$-derivative, as it simply follows from~\eqref{pppmpppp}. 
It can be evaluated by substitution of the asymptotic expansion~\eqref{asyppp}, obtaining
\begin{equation}
K_{\hat\alpha \hat\beta} =C_{\hat\alpha \hat\beta}^{\hat\gamma} \partial_{\hat\gamma} \tilde{p} - \partial_{\hat\alpha} u \ \partial_{\hat\beta} \tilde{p} .
\end{equation}
This completes the proof of the second equation in~\eqref{Ip-eqs}. Notice that we have used the identity 
\begin{equation}
\frac{\partial u}{\partial t^{\hat{\alpha}}}  \frac{\partial u}{\partial t^{\hat{\beta}}} = C_{\hat\alpha \hat\beta}^{\hat\gamma}  \frac{\partial u}{\partial t^{\hat{\gamma}}} 
\end{equation}
which follows from Proposition~\ref{prop-G-form}.

It remains to prove that the first equation in~\eqref{Ip-eqs} holds for $l=-1$. As in the previous case, by taking the $\lambda$-derivative of the vector
\begin{equation}
(\lambda \partial_\lambda + E + \cV -  \frac{1}{2} ) I_p^{(-1)} , 
\end{equation}
it is easy to see that it is constant in $\lambda$; by substituting the asymptotic expansion~\eqref{asyppp} one finds that it is vanishing. 
\end{proof} 

\begin{remark} \label{lambda-ids}
Let us denote by $p(\lambda, t)$ the inverse of the function $\lambda(p,t)$ depending on parameters $t$ and by the symbols $\partial'$ and $\partial''$ arbitrary derivatives with respect to these parameters. We recall the following standard identities that are used in the proof of the previous lemma:
\begin{align}
\partial_\lambda p &=\left[ \frac{1}{\lambda'}  \right]_{p=p(\lambda, t)}, \qquad 
\partial^2_\lambda p = \left[ - \frac{\lambda''}{(\lambda')^3}  \right]_{p=p(\lambda, t)}, \qquad 
\partial' p = \left[ - \frac{\partial' \lambda}{\lambda'} \right]_{p=p(\lambda, t)}, \\
\partial_\lambda \partial' p &= \left[ - \frac{1}{\lambda'}  \left( \frac{\partial' \lambda}{\lambda'} \right)' \right]_{p=p(\lambda, t)} =  \left[ - \frac{\partial' \lambda'}{(\lambda')^2} + \frac{\partial' \lambda \lambda''}{(\lambda')^3} \right]_{p=p(\lambda, t)}, \\
\partial' \partial'' p & = \left[ - \frac{\partial' \partial'' \lambda}{\lambda'} + \frac{\partial' \lambda' \partial'' \lambda + \partial' \lambda \partial'' \lambda'}{(\lambda')^2} - \frac{\partial' \lambda \partial'' \lambda \lambda''}{(\lambda')^3}    \right]_{p=p(\lambda, t)}, \\
&= \left[ \frac{1}{\lambda'} \left(   \left( \frac{\partial' \lambda \partial'' \lambda}{\lambda'}  \right)' - \partial' \partial'' \lambda \right) \right]_{p=p(\lambda, t)}.
\end{align}
\end{remark}

Let $p(\lambda, t)$ and $p'(\lambda, t)$ be one-point cycles such that the path $\gamma$ from the critical value $u$ to $\lambda$ in the cut $\lambda$-plane lifts to two paths from the associated critical point $\tilde{p}$ to $p(\lambda, t)$ and $p'(\lambda, t)$ respectively. The period vectors associated with the vanishing cycle $e= p - p'$ are 
\begin{equation} \label{def-v-c}
I^{(l)}_e(t,\lambda) = I_p^{(l)}(\lambda, t) - I_{p'}^{(l)}(\lambda, t)
\end{equation}
where for $l<0$ the period vectors $I_p^{(l)}$ are defined with respect to $u$.
By lifting the path of integration to a path in the $p$-plane consisting of the reversed lift from
$p'(\lambda,t)$ to $\tilde p$ followed by the lift from
$\tilde p$ to $p(\lambda,t)$, slightly deformed as to avoid the critical point $\tilde p$, we have that 
\begin{equation}
I^{(l)}_e(t,\lambda) = \int_{p'(\lambda,t)}^{p(\lambda,t)} I_p^{(l+1)}(\lambda(p,t),t)\,d\lambda(p,t).
\end{equation}
Notice that the integrand is analytically continued along the path of integration. 

The vanishing cycle period vectors satisfy the equations
\begin{equation} \label{Iv-eqs}
(\lambda \partial_\lambda + E + \cV +  \frac{1}{2} +l ) I_v^{(l)} = 0, \qquad \partial_{\hat{\alpha}} \bullet \partial_\lambda I_v^{(l)} + \partial_{\hat{\alpha}} I_v^{(l)} =0 
\end{equation}
where in particular the term $J_{\hat{\alpha}}^{(l)}$ in~\eqref{Ip-eqs} cancels out. These equations, together with the asymptotic behavior near the critical values, guarantee that these periods coincide with the ones canonically associated to the Dubrovin-Frobenius manifold, see~\cite{Dubrovin1999Painleve}.

\subsection{Choice of cuts and monodromy of one-point cycles} \label{sec:OnePointCycles} 

For generic values of its coefficients the superpotential~\eqref{eq:General-Superpotential} defines a degree $\deg$ rational function on the $p$-plane with poles at $a_{0,1}=\infty$ and at distinct $a_{1,1}, \dots ,a_{\mm,1}$,  and simple critical points at $\tilde{p}_1, \dots, \tilde{p}_{\dim}$ which are mapped to distinct critical values $u_1, \dots, u_{\dim}$ in the $\lambda$-plane.

We claim that for any generic choice of coefficients of the superpotential it is possible to arrange a system of non-intersecting cuts $L_i\ni u^i$, $i=1,\dots,\dim$ in the $\lambda$-plane, with the cut $L_i$ going from $u_i$ to $\infty$, such that in a neighbourhood of such point in the space of generic coefficients the following properties hold:
\begin{enumerate}
\item The non-trivial lifts $\pL_i \ni \tilde{p}_i$ to the $p$-plane of the cuts $L_i$ subdivide it into discs $D_{i,a}$ for $i=0, \dots , \mm$ and $a= 0, \dots , \nn_i$ in such a way that 
\begin{itemize}
	\item $D_{0,a}$ and $D_{0,a+1}$ have common boundary $\pL_{\nn_0+1-a}$,  $a=0,\dots,\nn_0-1$;
	\item $D_{0,\nn_0}$ and $D_{1,\nn_1}$ have common boundary $\pL_{1}$; 
	\item $D_{j,a}$ and $D_{j,a-1}$ have common boundary $\pL_{j+1+\sum_{k=0}^j \nn_k -a} $,  $j=1,\dots,\mm$, $a=1,\dots,\nn_j$;
	\item $D_{j,0}$ and $D_{j+1,\nn_{j+1}}$ have common boundary $\pL_{j+1+\sum_{k=0}^j \nn_k} $, $j=1,\dots,\mm-1$;
	\item $D_{j,0}$ and $D_{0,0}$ have common boundary $\pL_{\deg+j-1}$, $j=1,\dots,\mm$. 
\end{itemize}
\item The cuts $L_i$ approach $\lambda = \infty$ along the same asymptotic direction. When referring to the $\lambda \to \infty$ limit we assume it is taken in a sector that does not include the asymptotic direction of the cuts $L_i$. Denoting by $p_{i,a}(\lambda)$ the one-point cycle in $D_{i,a}$ for $\lambda$ in the cut $\lambda$-plane we have that $p_{i,a}(\lambda) \to a_{i,1}$ when $\lambda \to \infty$ in the above sense. 
\item A large circle $\vec C$ in the $\lambda$-plane oriented in the counterclockwise direction meets the cuts in the following cyclic order: $(L_1,L_2,\dots,L_{\dim})$. Notice that the large sector mentioned in the previous point is asymptotically determined by arguments larger than the argument of $L_{\dim}$ and smaller than that of $L_1$.
\item Given a point $\lambda_0$ in the $\lambda$-plane, distinct from $u^1, \dots , u^{\dim}$, let $\pi_1(\C \setminus \{ u^1, \dots , u^{\dim}\}; \lambda_0 )$ be the fundamental group of punctured $\lambda$-plane with base point $\lambda_0$. The class $\gamma_2 \circ \gamma_1$ is represented by the path $\gamma_1$ followed by the path $\gamma_2$. The covering $p=p(\lambda)$ induces a monodromy representation of $\pi_1(\C \setminus \{ u^1, \dots , u^{\dim}\}; \lambda_0 )$ on the preimage of $\lambda_0$. We have that the monodromy of the covering $p=p(\lambda)$ along $\vec C$ acting on the preimages of a point $\lambda_0\in \vec C$ between $L_{\dim}\cap \vec C$ and $L_{1}\cap \vec C$ is the product of $\mm+1$ cycles 
$(p_{i,0}(\lambda_0),\dots,p_{i,\nn_i}(\lambda_0))$, $i=0,\dots,\mm$.
\end{enumerate}

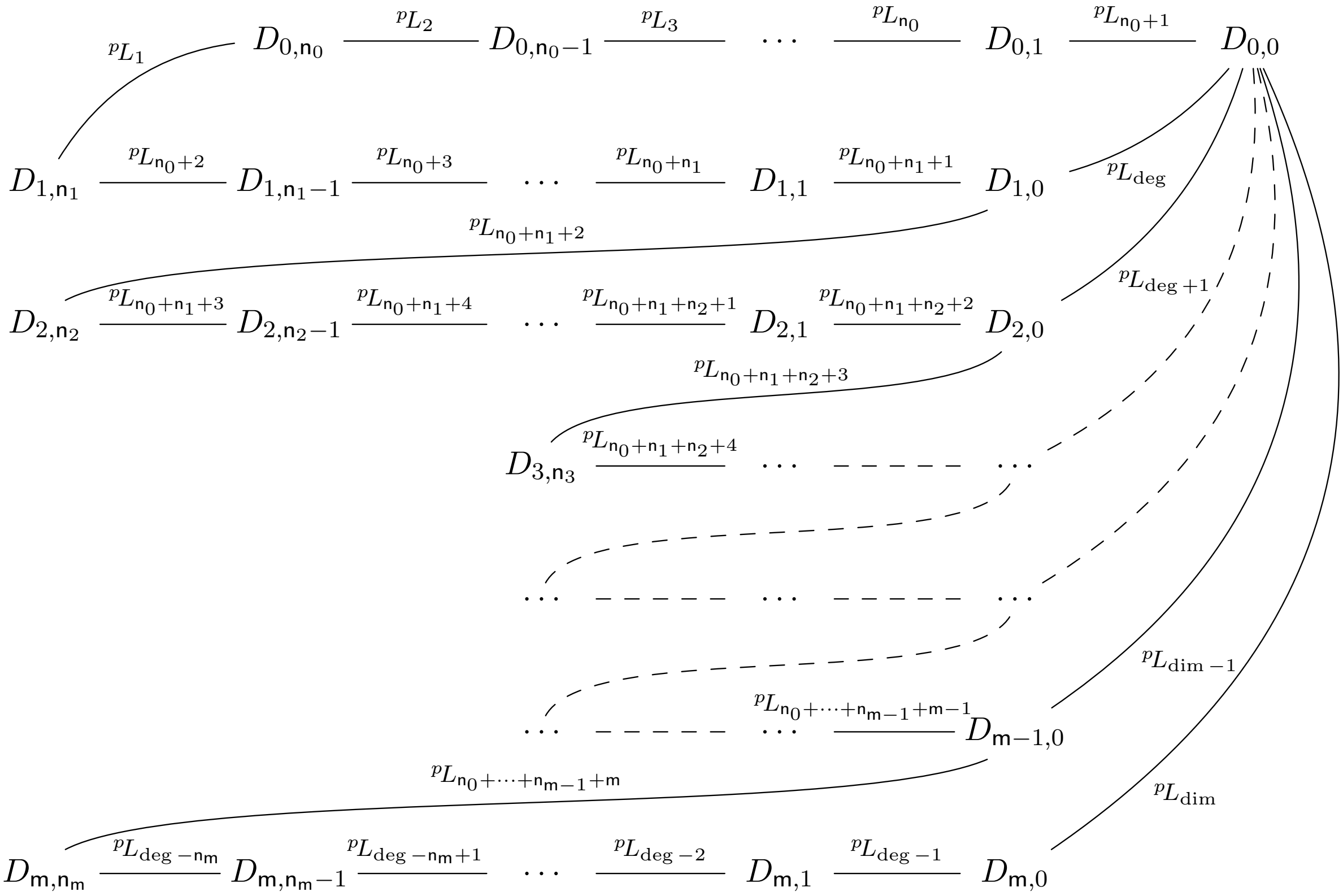
\begin{figure}[t] 
\centering  
\begin{align} \notag 
	\xymatrix@W=30pt@R=30pt@C=40pt{
		& D_{0,\nn_0} \ar@{-} @/_15pt/ [dl]_{{\pL_{1}} }  \ar@{-}[r]^{\pL_{2}} & D_{0,\nn_0-1}  \ar@{-}[r]^{\pL_{3}} & \cdots  \ar@{-}[r]^{\pL_{\nn_0}} & D_{0,1} \ar@{-}[r]^{\pL_{\nn_0+1}}& D_{0,0} \ar@{-} @/^10pt/  [dl]^>>>>{{\pL_{\deg}} } \ar@{-}@/^15pt/  [ddl]^>>>>>{{\pL_{\deg+1}} } \ar@{--}@/^30pt/[dddl]  \ar@{--}@/^40pt/[ddddl] \ar@{-}@/^50pt/  [dddddl]^>>>>>{{\pL_{\dim-1}} } 
		 \ar@{-}@/^65pt/  [ddddddl]^>>>>>>>>>>{{\pL_{\dim}} }
		\\
		D_{1,\nn_1} \ar@{-}[r]^{\pL_{\nn_0+2}} & D_{1,\nn_1-1}  \ar@{-}[r]^{\pL_{\nn_0+3}} & \cdots  \ar@{-}[r]^{\pL_{\nn_0+\nn_1}} & D_{1,1} \ar@{-}[r]^{\pL_{\nn_0+\nn_1+1}}& D_{1,0} 
		\ar@{-} @(d,u) [dllll] _{\pL_{\nn_0+\nn_1+2}} & 
		\\
		D_{2,\nn_2} \ar@{-}  [r]^{\pL_{\nn_0+\nn_1+3}} & D_{2,\nn_2-1}  \ar@{-}[r]^{\pL_{\nn_0+\nn_1+4}} & \cdots  \ar@{-}[r]^{\pL_{\nn_0+\nn_1+\nn_2+1}} & D_{2,1} \ar@{-}[r]^{\pL_{\nn_0+\nn_1+\nn_2+2}}& D_{2,0} \ar@{-} @(d,u) [dll] _{\pL_{\nn_0+\nn_1+\nn_2+3}}&
		\\
		& & D_{3,\nn_3} \ar@{-}  [r]^{\pL_{\nn_0+\nn_1+\nn_2+4}} & \cdots \ar@{--}  [r] 
		& \cdots  \ar@{--} @(d,u) [dll]& 
		\\
		& & \cdots \ar@{--}  [r] & \cdots \ar@{--}  [r] &  \cdots  \ar@{--} @(d,u) [dll] & 
		\\
		& & \cdots \ar@{--}  [r] & \cdots  \ar@{-}  [r]^<<<<{\pL_{\nn_0+\cdots +\nn_{\mm-1}+\mm-1}
		} & D_{\mm-1,0} \ar@{-} @(d,u) [dllll] _{\pL_{\nn_0+\cdots +\nn_{\mm-1}+\mm}}  & 
		\\
		D_{\mm,\nn_\mm} \ar@{-}  [r]^{\pL_{\deg-\nn_\mm}} & D_{\mm,\nn_\mm-1}  \ar@{-}[r]^{\pL_{\deg-\nn_\mm+1}} & \cdots  \ar@{-}[r]^{\pL_{\deg-2}} & D_{\mm,1} \ar@{-}[r]^{\pL_{\deg-1}}& D_{\mm,0} &
	}
\end{align}
\caption{Structure of the decomposition of the $p$-plane in discs $D_{j,a}$. The links between discs denote a common boundary. }  
\label{fig:large-diagram1}  
\end{figure}

This configuration can be summarized in the graph in Diagram~\ref{fig:large-diagram1}, where the vertices correspond to the discs $D_{i,a}$ and a link connects two vertices if the corresponding disks have a shared component of the boundary. 
Notice that the graph is constituted by a 
large cycle with vertices $D_{0,0},\dots,D_{0,\nn_0}$, $D_{1,\nn_1},\dots,D_{1,0}$, $D_{2,\nn_2},\dots,D_{2,0}$, $\ldots$, $D_{\mm,\nn_\mm},\dots,D_{\mm,0}$ arranged in this particular cyclic order and by $\mm$ extra links connecting $D_{0,0}$ with $D_{j,0}$, $j=1,\dots,\mm$.

To show the above claim it is sufficient to check that in the generic case a topological configuration for such system of cuts always exists and to observe that the associated ramified covering can be realized as a holomorphic map between Riemann surfaces of genus zero. 

\subsection{Monodromy of vanishing cycles} \label{subsec:monodromy-choice-orbit}

Let $e_1, \dots, e_{\dim}$ be the vanishing cycles associated with the critical values $u^1, \dots, u^{\dim}$,  which in turn correspond to the common boundaries $\pL_1, \dots , \pL_{\dim}$ and form a basis of the space of the vanishing cycles $V\cong \C^{\dim}$. Their expression in terms of the one-point cycles is dictated by Diagram~\ref{fig:large-diagram1}
up to a choice of signs, and we choose
\begin{align} \label{vani-cy}
	e_1 & = p_{1,\nn_1}-p_{0,\nn_0}; \\ \notag 
	e_i & = p_{0,\nn_0+2-i}-p_{0,\nn_0+1-i},& &  i=2,\dots,\nn_0+1; \\ \notag 
	e_{j+b+\sum_{k=0}^{j-1} \nn_k } & = p_{j,\nn_j-b}-p_{j,\nn_j-b+1}, & &  j=1,\dots,\mm,\ b= 1,\dots,\nn_j; \\ \notag 
	e_{j+1+\sum_{k=0}^j \nn_k} & = p_{j+1,\nn_{j+1}}-p_{j,0}, & & j=1,\dots,\mm-1; \\ \notag 
	e_{\deg+j-1} & = p_{0,0}-p_{j,0}, & & j=1,\dots,\mm. 
\end{align}

An element $\gamma$ of the fundamental group $\pi_1(\C \setminus \{ u^1, \dots , u^{\dim}\}; \lambda_0 )$ acts by associating with the period vector $I_v^{(l)}$, for $v\in V$ and $l\in\Z$, its analytic continuation $\gamma I_v^{(l)}$ along a path representative of $\gamma$. The monodromy of the period vector $I^{(0)}_{e} =  I^{(0)}_{p'} -  I^{(0)}_{p''}$ for a vanishing cycle $e=p'-p''$, is determined by the monodromy of the one-point cycle period vectors, which coincides with the monodromy of the one-point cycles. We have that $\gamma I^{(l)}_{v} =  I^{(l)}_{\gamma v}$ is independent of $l$ and defines a representation of the fundamental group on $V$. 

In particular,  denoting with $\gamma_i$ the standard path around $u^i$, we have 
\begin{equation}
	\gamma_i e_j = e_j - 2 G_{ij} e_i,
\end{equation}
and the intersection matrix $G$ is given in the basis $e_1, \dots, e_{\dim}$ by 
\begin{itemize}
	\item $G_{11}=\cdots=G_{{\dim}\, {\dim}}=1$; 
	\item for $i\not=j$, $G_{ij}=1/2$ (resp., $-1/2$) if the expressions for $e_i$ and $e_j$ in terms of the one-point cycles share exactly one one-point cycle with the same (resp. opposite) signs;	
	\item for $i\not=j$, $G_{ij} =0$ if the expressions for $e_i$ and $e_j$ in terms of the one-point cycles do not share any one-point cycle. 
    \item In the exceptional case $\nn_0=\nn_1=0$ we have $G_{1,\deg}=G_{\deg,1}=-1$ since the expressions for $e_1$ and $e_{\deg}$ share two one-point cycles with opposite signs.
\end{itemize}
The intersection matrix $G_{ij}$ defines a pairing $<\, , \, >$  on $V$ via $<e_i,e_j>=G_{ij}$.

\subsection{Choice of orbit}

Our goal is to choose a reasonably small orbit of the action of the monodromy group, namely of the fundamental group $\pi_1(\C \setminus \{ u^1, \dots , u^{\dim}\}; \lambda_0 )$. To this end, let 
\begin{align}
	w_1 & = \sum_{a=1}^{\nn_0+\nn_1+1} e_a + e_{\deg}; \\ \notag
	w_j & = \sum_{a=\nn_0+\cdots+\nn_{j-1}+j}^{\nn_0+\cdots+\nn_{j}+j} e_a + e_{\deg+j-1}- e_{\deg+j-2}, & & j=2,\dots,\mm.
\end{align}
and consider the vectors $v_{i,a}\in \langle e_1,\dots,e_{\deg-1} \rangle$, $i=0,\dots,\mm$, $a=0,\dots,\nn_i$, given by 
\begin{align}
	v_{i,a} \coloneqq {\deg}\cdot p_{i,a} -\sum_{j=0}^{\mm} \sum_{b=0}^{\nn_j} p_{j,b},
\end{align}
where in this formula we assumed the identification of the space $\langle e_1,\dots,e_{\deg-1} \rangle$ with the subspace of $\langle \{p_{j,b}\} \rangle$ that consists of vectors with the sum of coordinates in the basis $\{p_{j,b}\}$ equal to zero.

\begin{figure}[t]  
\centering  %
\begin{align} \notag
	\xymatrix@W=15pt@R=10pt@C=25pt{
		& v_{0,\nn_0} \ar@{-} @/_15pt/ [ddl]_{{\gamma_{1}} }  \ar@{-}[r]^{\gamma_{2}} & v_{0,\nn_0-1}  \ar@{-}[r]^{\gamma_{3}} & \cdots  \ar@{-}[r]^{\gamma_{\nn_0}} & v_{0,1} \ar@{-}[r]^{\gamma_{\nn_0+1}}& v_{0,0} &
		\\
		& & & & & &
		\\
		v_{1,\nn_1} \ar@{-}[r]^{\gamma_{\nn_0+2}} & v_{1,\nn_1-1}  \ar@{-}[r]^{\gamma_{\nn_0+3}} & \cdots  \ar@{-}[r]^{\gamma_{\nn_0+\nn_1}} & v_{1,1} \ar@{-}[r]^{\gamma_{\nn_0+\nn_1+1}}& v_{1,0} 
		\ar@{-} @(d,u) [ddllll] _{\gamma_{\nn_0+\nn_1+2}} & &
				\\
		& & & & &  & v_{0,0}+\deg \cdot w_1 \ar@{-}@(u,dr)[ull]_{\gamma_{\deg}} 
		\\
		v_{2,\nn_2} \ar@{-}  [r]^{\gamma_{\nn_0+\nn_1+3}} & v_{2,\nn_2-1}  \ar@{-}[r]^{\gamma_{\nn_0+\nn_1+4}} & \cdots  \ar@{-}[r]^{\gamma_{\nn_0+\nn_1+\nn_2+1}} & v_{2,1} \ar@{-}[r]^{\gamma_{\nn_0+\nn_1+\nn_2+2}}& v_{2,0} \ar@{-} @(d,u) [ddll] _{\gamma_{\nn_0+\nn_1+\nn_2+3}}& &
				\\
		& & & & & & v_{0,0}+\deg \cdot (w_1+w_2) \ar@{-}@(u,dr)[ull]_{\gamma_{\deg+1}}
		\\
		& & v_{3,\nn_3} \ar@{-}  [r]^{\gamma_{\nn_0+\nn_1+\nn_2+4}} & \cdots \ar@{--}  [r] 
		& \cdots  \ar@{--} @(d,u) [ddll]& &
				\\
		& & & & & & v_{0,0}+\deg \cdot (w_1+\cdots ) \ar@{--}@(u,dr)[ull]
		\\
		& & \cdots \ar@{--}  [r] & \cdots \ar@{--}  [r] &  \cdots  \ar@{--} @(d,u) [ddll] & &
				\\
		& & & & & & v_{0,0}+\deg \cdot (w_1+\cdots ) \ar@{--}@(u,dr)[ull] 
		\\
		& & \cdots \ar@{--}  [r] & \cdots  \ar@{-}  [r]^<<<<{\gamma_{\nn_0+\cdots +\nn_{\mm-1}+\mm-1}
		} & v_{\mm-1,0} \ar@{-} @(d,u) [ddllll] _{\gamma_{\nn_0+\cdots +\nn_{\mm-1}+\mm}}  &  &
				\\
		& & & & & & v_{0,0} + \deg\cdot\sum_{i=1}^{\mm-1} w_i \ar@{-}@(u,dr) [ull]_{\gamma_{\dim-1}} 
		\\
		v_{\mm,\nn_\mm} \ar@{-}  [r]^{\gamma_{\deg-\nn_\mm}} & v_{\mm,\nn_\mm-1}  \ar@{-}[r]^{\gamma_{\deg-\nn_\mm+1}} & \cdots  \ar@{-}[r]^{\gamma_{\deg-2}} & v_{\mm,1} \ar@{-}[r]^{\gamma_{\deg-1}}& v_{\mm,0} & &
						\\
		& & & & &&  v_{0,0} + \deg\cdot\sum_{i=1}^{\mm} w_i \ar@{-}@(u,dr)[ull]_{\gamma_{\dim}} 
	}
\end{align}
\caption{Non-trivial actions of the generators $\gamma_i$ of $\pi_1(\C \setminus \{ u^1, \dots , u^{\dim}\}; \lambda_0 )$ on the elements $v_{i,a}$.}  %
\label{diagram-2}
\end{figure}  

While we have that $\gamma_i w_j =w_j$ for all $i=1,\dots,\dim$ and $j=1,\dots,\mm$, the action of the fundamental group $\pi_1$ on the vectors $v_{i,a}$ is given by the graph in Diagram~\ref{diagram-2}. 
The graph and all its shifts by arbitrary vectors in $\Z\langle \deg\cdot w_1,\dots,\deg\cdot w_\mm\rangle$ fully describe the action of such group on the orbit given by
\begin{align}
	\left\{ v_{i,a} + \deg\cdot \sum_{j=1}^\mm A_j w_j \ \Big| \ i=0,\dots,\mm,\ a=0,\dots,\nn_i,\  A_1, \dots, A_\mm\in\Z \right\} \subset V.
\end{align}
We will actually use a rescaled version of this orbit, denoted by
\begin{align}
\overline{O} = \left\{
	\frac 2\deg v_{i,a} + 2\sum_{j=1}^\mm A_j w_j \ \Big| \ i=0,\dots,\mm,\ a=0,\dots,\nn_i,\  A_1, \dots, A_\mm\in\Z \right\}
\end{align}
This peculiar choice of rescaling will become clear later, in the proof of Lemma~\ref{lem:coefficients}, cf.~Equation~\eqref{eq:proofLemmacoeff-cW}.

\subsection{Covariant coefficients} \label{subsec:covariant-coefficients}

Our goal is to assign to the vectors of the orbit $\overline{O}$ certain coefficients that are covariant with respect to the action of the monodromy group. 

Given $u,v \in V$ we define the function
\begin{equation}
	\cW_{u,v} (t,\lambda)  = (I_u^{(0)}(t,\lambda) , I_v^{(0)}(t,\lambda) ).
\end{equation}

The fundamental group of the punctured plane acts on the integral of $\cW_{v,v}$ as follows 
\begin{lemma}[{\cite[Lemma~11]{Carlet2023Enumeration}}] \label{lem:MonodromyPhaseGeneralStatement}
	For $v\in V$, $i=1,\dots,\dim$, we have 
	\begin{equation}
		\gamma_i \left( \int_{\lambda_0}^{\lambda} \cW_{v,v}d\rho \right) = 
		\int_{\lambda_0}^\lambda \cW_{\gamma_i v, \gamma_i v}  d\rho 
		+ 4 <v,e_i> \int_{\lambda_0}^{u^i} \cW_{\pi_i v,e_i} d\rho+\pi \I<v,e_i>^2 ,
	\end{equation}
	where $\pi_i v
	\coloneqq (v+\gamma_iv)/2$ is the projection onto the hyperplane invariant under $\gamma_i$.
\end{lemma}

We define the coefficients $c_{i,a,\vec A}$ as
\begin{align}
	c_{i,a,\vec A}(\lambda) & := d_{i,a,\vec A}\exp \left[-\int_{\lambda_0}^\lambda \cW_{\frac 2\deg v_{i,a},\frac 2\deg v_{i,a}}d\rho \right]
\end{align}
where the integral from $\lambda_0$ to $\lambda$ is taken in the cut $\lambda$-plane, with 
\begin{equation} \label{eq:d-coeff-correction}
	d_{i,a,\vec A} \coloneqq \exp \left[-\int_{p_{0,0}(\lambda_0)}^{p_{i,a}(\lambda_0)} \left(\tilde I , \tilde I \right) d\lambda(p)\right],
\end{equation}
where
\begin{equation}
\tilde I(p) \coloneqq 2 I^{(0)}(p) -\frac 2\deg \sum_{j=0}^{\mm} \sum_{b=0}^{\nn_j} I^{(0)}_{p_{j,b}}(\lambda(p))
\end{equation}
is a single valued vector on the $p$-plane. In particular $I^{(0)}(p)$ is the unique single-valued lift of the period vectors on the $p$-plane that on the domain $D_{j,a}$ coincides with $I^{(0)}_{p_{j,a}}(\lambda(p))$ for any choice of the indices. 
The oriented contour connecting $p_{0,0}$ and $p_{i,a}$ avoids all poles and critical points. Its signed intersection number with $\pL_{\deg-1+j}$ is equal $A_j$, with the convention that the crossing is positive once it is in the direction of $D_{0,0}$, for $j=1,\dots,\mm$. Note that with this description the contour is not homotopically unique, but the ambiguity doesn't affect the value of the integral. 

\begin{lemma} \label{lem:coefficients} 
We have:
	\begin{itemize}
		\item[(1)] The function $\frac 2\deg v_{i,a} + 2\sum_{j=1}^\mm A_j w_j \mapsto c_{i,a,\vec A}$ is covariant on the orbit $\overline{O}$ under the action of the monodromy group.
		\item[(2)] We have $c_{i,a,\vec A} = c_{i,a,\vec 0} \exp(-\frac 2\deg 2\pi\I\sum_{k=1}^\mm A_k (\nn_{k}+1))$.
	\end{itemize}
\end{lemma}

\begin{proof} 
	The covariance follows directly from the definition. A straightforward computation implies that 
	\begin{align} \label{eq:proofLemmacoeff-cW}
		\left(\tilde I, \tilde I \right) d\lambda & = d_p \log\big(\partial_p\lambda
        \big) + \frac2\deg \sum_{k=1}^\mm (\nn_k+1) \frac{dp}{p-t^{k,\uno}}.
	\end{align}
	The second statement of the Lemma is obtained by substituting this formula into~\eqref{eq:d-coeff-correction}.
\end{proof}

\subsection{Generating series of period vectors} \label{sec:VertexOperators}

For $v \in V$, define the following formal generating series of tangent vectors:
\begin{equation}
	\cf_v(t,\lambda,z) = \sum_{l\in\Z}  I^{(l)}_v(t,\lambda) (-z)^l .
\end{equation}
In particular, for $w_j$, $j=1,\dots,\mm$, we have
\begin{align}
		\cf_{w_j}(t,\lambda,z) & = \sum_{l\leq -1}  I^{(l)}_{w_j}(t,\lambda) (-z)^l, \\   \big(I^{(l)}_{w_j}\big)_{\hat{\alpha}}(t,\rho) & = -\pi\I \partial_{t^{\hat{\alpha}}} \res_{p= t^{j,\uno}} \frac{(\rho-\lambda(p,t))^{-l}dp}{(-l)!}. \label{Ilwj}
\end{align}

The equations for the vanishing periods vectors directly imply the following equations.
\begin{corollary} 
For $v\in V$, the vector $\cf_v$ satisfies
\begin{equation}
-z \frac{\partial \cf_v}{\partial \lambda} = \cf_v, \quad   \frac{\partial }{\partial t^{\hat\alpha}} \bullet \cf_v  =   z \frac{\partial \cf_v}{\partial t^{\hat\alpha}} , \quad     \left( z \frac{\partial }{\partial z} + \lambda \frac{\partial }{\partial \lambda} + E \right) \cf_v = \left( - \cV - \frac12 \right) \cf_v.   
\end{equation}
\end{corollary}

\begin{remark}
To a  one-point cycle we associate
\begin{equation}
	\cf_p(t,\lambda,z) = \sum_{l\in\Z}  I^{(l)}_p(t,\lambda) (-z)^l ;
\end{equation}
in such case the second equation in the previous Corollary must be changed to 
\begin{equation}
 \frac{\partial }{\partial t^{\hat\alpha}} \bullet \cf_p  =   z \frac{\partial \cf_p}{\partial t^{\hat\alpha}} + e^{-\frac{\lambda-u}{z}} (\partial_{\hat{\alpha}} \bullet  - \partial_{\hat{\alpha}} u ) \tilde{I}.
\end{equation}
\end{remark}

\subsection{Asymptotics of one-point cycles at \texorpdfstring{$\lambda \sim \infty$}{lambda-sim-infty}}

We can express the asymptotics~\eqref{pjkasym} of the one-point cycles $p_i$ in terms of the functions~\eqref{thetas} as follows. 
\begin{lemma} \label{p-asym}
For $k \sim \infty$ we have 
\begin{align} 
p_0(k) &= k - \tfrac{1}{\nn_0 +1}  \sum_{q \geq0} \sum_{\alpha=1}^{\nn_0} \tfrac{1}{c_{(0,\alpha), q-1}} \theta_{(0,\alpha),q} k^{\alpha- (q+1)(\nn_0+1)} \\
&\qquad - \tfrac{1}{\nn_0 +1}  \sum_{q\geq0} \sum_{j=1}^\mm q! \theta_{(j,\uno),q} \ k^{- (q+1)(\nn_0+1)}, \notag \\
p_j(k) & = t^{j,\uno} + \tfrac{1}{\nn_j +1}  \sum_{q \geq0} \sum_{\alpha=1}^{\nn_j} \tfrac{1}{c_{(j,\alpha), q-1}} \theta_{(j,\alpha),q} k^{\alpha- (q+1)(\nn_j+1)} \\
&\quad \qquad +\tfrac{1}{\nn_j +1}  \sum_{q\geq0}  q! \theta_{(j,\uno),q} \ k^{- (q+1)(\nn_j+1)} \notag
\end{align}
for $j = 1, \dots , \mm$. Here $c_{(i,\alpha),q}$ for $q\geq 0$ are defined in Equation~\eqref{eq: Definition c i alpha q},
and $c_{(i,\alpha),-1}\coloneqq \frac1{\nn_i+1}$, $i=0,\dots,\mm$.
\end{lemma}

\begin{proof}
By substitution. Notice that the second line in the first equation is equal to
\begin{equation}
\tfrac{1}{\nn_0+1}  \sum_{q\geq0} \tfrac{1}{q+1} \res_\infty \lambda^{q+1}  \ dp \ k^{- (q+1)(\nn_0+1)}, 
\end{equation}
and that we use the identity
\begin{equation}
-\res_\infty \lambda^{q+1} dp  =(q+1)! \sum_{j=1}^\mm \theta_{(j,\uno),q} 
\end{equation}
which follows from the fact that the residues sum to zero.
\end{proof}

\subsection{Asymptotics of period vectors at \texorpdfstring{$\lambda \sim \infty$}{lambda-sim-infty}} \label{asy-p-inf}

Let us define the formal asymptotic one-point cycle period vectors $I^{(l)f}_{p_{i,\mu}, \infty}(\lambda)$ by the following formulas for the $l=0$ case
\begin{align} \label{ip0}
	(I^{(0)f}_{p_{0,\mu},\infty})^{(0,\alpha)} & = \frac 12 \lambda^{\frac{\alpha-1-\nn_0}{\nn_0+1}}, & \alpha = 1,\dots, \nn_0,
	\\ \notag 
	(I^{(0)f}_{p_{0,\mu},\infty})^{(i,\alpha)} & = 0, &  i=1,\dots,\mm,\ \alpha = 1,\dots,\nn_i,
	\\ \notag 
	(I^{(0)f}_{p_{0,\mu},\infty})^{(i,\uno)} & = \frac 1{2(\nn_0+1)} \lambda^{-1}, &  i=1,\dots,\mm,
	\\ \notag 
	(I^{(0)f}_{p_{0,\mu},\infty})^{(i,\ln)} & = 0, & i=1,\dots,\mm,
\end{align}
for $\mu = 0,\dots,\nn_0$ and 
\begin{align} \label{ipj}
	(I^{(0)f}_{p_{j,\mu},\infty})^{(0,\alpha)} & = 0, & \alpha = 1,\dots, \nn_0,
	\\ \notag 
	(I^{(0)f}_{p_{j,\mu},\infty})^{(i,\alpha)} & = - \delta^i_j\cdot \frac 12 \lambda^{\frac{\alpha-1-\nn_i}{\nn_i+1}}, &  i=1,\dots,\mm,\ \alpha = 1,\dots,\nn_i,
	\\ \notag 
	(I^{(0)f}_{p_{j,\mu},\infty})^{(i,\uno)} & =  -\delta^i_j \frac 1{2(\nn_j+1)} \lambda^{-1}, & i=1,\dots,\mm,
	\\ \notag 
	(I^{(0)f}_{p_{j,\mu},\infty})^{(i,\ln)} & = -\delta^i_j \frac 12, & i=1,\dots,\mm,
\end{align}
for $j=1,\dots,\mm$, $\mu = 0,\dots,\nn_j$. In all cases the index $\mu$ affects only the choice of the branch of the roots, which in turn is determined by the corresponding branch of the logarithm. 
We assume that $\Log \lambda$ denotes the principal (namely real on $\R_+$) branch of the logarithm on the $\lambda$ plane cut along the half ray $e^{\I \phi} \R_+$ where $\phi \not \in 2 \pi \Z$ is the argument assumed for large $\lambda$ by the cuts $L_i$ discussed in Section~\ref{sec:OnePointCycles}. The $\mu$-th branch of the logarithm is given by $\log \lambda = \Log \lambda + 2\pi \I \mu$ and the corresponding branch of the root by $\lambda^\sigma = e^{\sigma \log\lambda}$. 

The formal asymptotic one-point cycle period vectors for $l\in \Z$ are defined by
\begin{equation}
I^{(l)f}_{p_{i,\mu},\infty}  = \partial_\lambda^l I^{(0)f}_{p_{i,\mu},\infty}
\end{equation}
where we use the following definition of formal integral
\begin{equation}
\partial_\lambda^{-m} \lambda^{\beta} = (\beta +1 )_m^{-1} \lambda^{\beta + m}, \qquad  
\partial_\lambda^{-m-1} \lambda^{-1} = \frac{1}{m!} \lambda^m ( \Log \lambda - \ch(m) ) 
\end{equation}
for $m\geq0$ and 
$(\beta+1)_m\ne0$ in the first formula, so that the relation $I^{(l+1)f}_{p_{i,\mu},\infty}  = \partial_\lambda I^{(l)f}_{p_{i,\mu},\infty}$ holds for $l\in\Z$. 
Notice, however, that for $l\in\Z$ we have
\begin{equation} \label{int-form-I}
\partial_\lambda^{-1} I^{(l)f}_{p_{i,\mu},\infty}(\lambda) = I^{(l-1)f}_{p_{i,\mu},\infty}(\lambda) - \delta_{l,1} I^{(0)f}_{p_{i,\mu},\infty} (\infty).
\end{equation}

It follows that the non-vanishing components of the formal asymptotic one-point cycle period vectors are given by
\begin{align} \label{eq:I-p-infty-first}
(I^{(l)f}_{p_{0,\mu},\infty})^{(0,\alpha)} &= \begin{cases}
\frac12 \left( \frac{\alpha}{\nn_0+1} - l \right)_l  \lambda^{\frac{\alpha}{\nn_0+1} -l-1}, & l \geq 0, \\
\frac12 \left( \frac{\alpha}{\nn_0+1}  \right)_{-l}^{-1}  \lambda^{\frac{\alpha}{\nn_0+1} -l-1}, & l < 0,
\end{cases}, \quad \alpha = 1,\dots, \nn_0, \\
(I^{(l)f}_{p_{0,\mu},\infty})^{(i,\uno)} &= \begin{cases}
\frac{(-1)^l l!}{2(\nn_0+1)} \lambda^{-l-1}, & l \geq 0, \\
\frac{\lambda^{-l-1}}{2(\nn_0 +1) (-l-1)!} \left( \Log\lambda - \ch(-l-1) \right), & l < 0 ,
\end{cases}, \quad i=1,\dots,\mm,
\end{align}
for $\mu = 0,\dots,\nn_0$ and 
\begin{align}
(I^{(l)f}_{p_{j,\mu},\infty})^{(i,\alpha)} &= \begin{cases}
-\delta_j^i\frac12 \left( \frac{\alpha}{\nn_j+1} - l \right)_l  \lambda^{\frac{\alpha}{\nn_j+1} -l-1}, & l \geq 0, \\
-\delta_j^i\frac12 \left( \frac{\alpha}{\nn_j+1}  \right)_{-l}^{-1}  \lambda^{\frac{\alpha}{\nn_j+1} -l-1}, & l < 0 ,
\end{cases}, \quad  \alpha = 1,\dots,\nn_i,  \\
(I^{(l)f}_{p_{j,\mu},\infty})^{(i,\uno)} &= \begin{cases}
-\delta_j^i \frac{(-1)^l l!}{2(\nn_j+1)} \lambda^{-l-1}, & l \geq 0, \\
-\delta_j^i\frac{\lambda^{-l-1}}{2(\nn_j +1) (-l-1)!} \left( \Log \lambda  - \ch(-l-1) \right), & l < 0 ,
\end{cases} \\ \label{eq:I-p-infty-last}
(I^{(l)f}_{p_{j,\mu},\infty})^{(i,\ln)} &= \begin{cases}
0, & l > 0, \\
-\frac12 \delta_j^i \frac{\lambda^{-l}}{(-l)!} , & l \leq 0 .
\end{cases}
\end{align}
for $i, j=1,\dots,\mm$, $\mu = 0,\dots,\nn_j$. Notice that in these formulas, while the branch of the roots depends on the parameter $\mu$, the logarithm is always given by its principal branch. 

It is convenient to note that the sum of these formal asymptotic period vectors over all one-point cycles has only the following non-vanishing components
\begin{equation} \label{average-I}
\sum_{j=0}^{\mm} \sum_{\mu=0}^{\nn_j} (I^{(l)f}_{p_{j,\mu},\infty})^{(i,\ln)} = 
-\frac{\nn_i +1}{2} \frac{\lambda^{-l}}{(-l)!}
\end{equation}
for $i=1,\dots,\mm$ and $l\leq 0$.

For a vanishing cycle $e = p- p'$, see~\eqref{vani-cy}, the corresponding formal asymptotic period vectors are given by $I^{(l)f}_{e,\infty} = I^{(l)f}_{p,\infty} - I^{(l)f}_{p',\infty}$ and $I^{(l)f}_{v,\infty}$ for $v \in V$ is defined by linearity.
Let us consider the following elements in the loop space
\begin{equation} \label{fvinf}
	\cf^f_{v, \infty}(\lambda,z) = \sum_{l\in\Z}  I^{(l)f}_{v, \infty} (\lambda) (-z)^l, \qquad 	\cf^p_{v, \infty}(\lambda,z) = \sum_{l\leq-1} I^{(l)p}_{v, \infty}(\lambda) (-z)^l,
\end{equation}
where $I^{(l)p}_{v, \infty}$ is a polynomial in $\lambda$ of degree at most $-l-1$ determined, for a vanishing cycle $e \in V$ at $\lambda = u$, by
\begin{equation} \label{formula-fp}
\cf^p_{e, \infty}(\lambda,z) = e^{- \lambda / z} \bigg[ (S^{-1}(z) - 1 ) I_{e, \infty}^{(0)f} (\infty) + S^{-1}(z) \sum_{l\leq 0} (-z)^{l-1} p.v. \int_u^\infty I_e^{(l)}(\rho) d\rho \bigg].
\end{equation}
We extend $\cf^p_{e,\infty}$ to $V$ by linearity and set
$I^{(l)p}_{v,\infty}=0$ for $l\geq0$.

\begin{remark} Let us specify the branches of the logarithms along the lifted
paths used to define the vectors $v_{i,\mu}$ in
$\langle e_1,\dots,e_{\deg-1}\rangle$ arising in the
negative periods defined by~\eqref{intela}, which enter
\eqref{formula-fp}.  
We require compatibility with the branches
used in the final calibration in~\eqref{eq:final-calibration}, 
with the ordering as in~\eqref{eq:calibration-log-branches}, and with the following
normalization:
\begin{align} 
\label{eq:period-log-branches-zero}
\log\bigl(p_{0,\mu}(\lambda)-t^{k,\uno}\bigr) &=\frac{\Log\lambda+2\pi\I\mu}{\nn_0+1}+o(1), 
\\ \label{eq:period-log-branches-finite} 
\log\bigl(p_{i,\mu}(\lambda)-t^{k,\uno}\bigr) &= \begin{cases} \log\hat c_i-\dfrac{\Log\lambda+2\pi\I\mu}{\nn_i+1}+o(1), &k=i,\\ \log(t^{i,\uno}-t^{k,\uno})+o(1),&k\ne i, \end{cases} \end{align} 
as $\lambda\to\infty$ in a fixed sector avoiding the cuts,
for $k=1,\dots,\mm$, with $\mu=0,\dots,\nn_0$ in the first
equation and $i=1,\dots,\mm$, $\mu=0,\dots,\nn_i$ in the second.
The constant logarithms use the
branches fixed in the calibration, see Section~\ref{sec: Calibration}.
\end{remark}

Notice that we have $I^{(l+1)p}_{v,\infty} = \partial_\lambda I^{(l)p}_{v,\infty}$ for $l\in\Z$. We let 
\begin{align} \label{eq: formula cf-infty}
\cf_{v, \infty}(\lambda,z) = \sum_{l\in\Z}  I^{(l)}_{v, \infty} (\lambda) (-z)^l  = \cf^{f}_{v, \infty}(\lambda,z) + \cf^{p}_{v, \infty}(\lambda,z).
\end{align}
 Notice also that for $w_j$, $j=1,\dots,\mm$, we have $\cf_{w_j,\infty}=\cf^p_{w_j,\infty}$ and
\begin{align} \label{eq: cf w-j-infty}
    \big(\cf^p_{w_j,\infty}(\lambda,z)\big)^{(i,\mu)} = -\delta^{i,\mu}_{j,\uno} \pi\I\frac{e^{-\frac \lambda z}}{z}, \qquad j=1,\dots,\mm.
\end{align}

\begin{lemma}
For $v\in V$ and $\lambda \sim \infty$, we have
\begin{equation}
\cf_v(t, \lambda, z) \sim S(t, z) \cf_{v, \infty} (\lambda, z) .
\end{equation}
\end{lemma}

\begin{proof}
We need to prove that for $l\in\Z$ and $v\in V$ one has the asymptotic expansion as $\lambda \sim \infty$
\begin{equation} \label{Iasy}
I^{(l)}_v (t, \lambda)  \sim \sum_{s \geq0} (-1)^s S_s(t) I_{v, \infty}^{(l+s)} (\lambda).
\end{equation}
It follows from Lemma~\ref{p-asym} that the previous formula holds for $l=0$ and one point cycles $p_{i,\mu}$, $i=0, \dots , \mm$, $\mu=0, \dots , \nn_i$. Extending it by linearity to $v\in V$ and differentiating with respect to $\lambda$, we see that it holds also for $l\geq0$. 

Let us assume that the previous formula holds for a fixed $l\leq0$ and prove it for $l-1$. By definition
\begin{equation}
I^{(l-1)}_e (t, \lambda) = \int_u^\lambda I^{(l)}_e (t, \rho) d\rho, 
\end{equation}
therefore
\begin{equation} \label{rec-st-1}
I^{(l-1)}_e (t, \lambda) \sim \sum_{s \geq0} (-1)^s S_s(t) \partial_\lambda^{-1} I_{e, \infty}^{(l+s)} (\lambda) + p.v. \int_u^\infty I_{e}^{(l)}(t, \rho) d\rho.
\end{equation}
By formal integration of the polynomial period vectors we have
\begin{equation}
\partial_\lambda^{-1} I_{e, \infty}^{(l)p} (\lambda) = I_{e, \infty}^{(l-1)p} (\lambda) - I_{e, \infty}^{(l-1)p} (0). 
\end{equation}
Together with~\eqref{int-form-I} this gives
\begin{equation}
\partial_\lambda^{-1} I_{e, \infty}^{(l)} (\lambda) = I_{e, \infty}^{(l-1)} (\lambda) - \delta_{l,1} I^{(0)f}_{e,\infty} (\infty) -  I_{e, \infty}^{(l-1)p} (0).
\end{equation}
By substitution in~\eqref{rec-st-1}, we get the desired result when the identity
\begin{equation}
-\sum_{s=0}^{-l} (-1)^s S_s I_{e, \infty}^{(l+s-1)p} (0) +(-1)^l S_{1-l} I_{e, \infty}^{(0)f} (\infty) + p.v. \int_u^\infty I_{e}^{(l)} (\rho) d\rho = 0
\end{equation}
is satisfied. This identity allows to determine the unknown term $I_{e, \infty}^{(l-1)p} (0)$. Multiplying by $(-z)^{l-1}$ and summing over $l\leq 0$ we obtain the equivalent identity
\begin{equation}
S(z) \cf^p_{e, \infty}(0,z) = (1-S(z)) I_{e, \infty}^{(0)f} (\infty) + \sum_{l\leq 0} (-z)^{l-1} p.v. \int_u^\infty I_e^{(l)}(\rho) d\rho .
\end{equation}
We recover $\cf^p_{e, \infty}(0,z)$ by left multiplication by $S^{-1}(z)$. Finally observe that requiring $I^{(l+1)p}_{e,\infty} = \partial_\lambda I^{(l)p}_{e,\infty}$ is the same as 
$\partial_\lambda \cf^p_{e, \infty}(\lambda,z) = (-z)^{-1} \cf^p_{e, \infty}(\lambda,z)$. This implies that $\cf^p_{e, \infty}(\lambda,z)$ is given by~\eqref{formula-fp}.
\end{proof}

\begin{remark} Note that the polynomial part of $\cf_{v, \infty}(\lambda,z)$, $v\in V$, is determined by its coefficient of $z^{-1}$. 
Indeed, combining the asymptotic expansion~\eqref{Iasy},
the flatness and homogeneity equations~\eqref{Iv-eqs}
for the periods,
\eqref{flatness-1}, \eqref{flatness-2}, and \eqref{ESSS}
for the calibration, and the explicit formulas
\eqref{eq:I-p-infty-first}--\eqref{eq:I-p-infty-last}
for the formal periods, we have:
\begin{equation}
\left(z\partial_z+\lambda\partial_\lambda+\cV+\frac12+
\frac{R_1}{z}\right)\cf^p_{v,\infty}=0.
\end{equation}
Here the common inhomogeneous term of the one-point formal periods
cancels by linearity on $V$. Using \eqref{formula-fp} and comparing
coefficients at $\lambda=0$, we obtain
\begin{equation}
\left(\cV+\frac12-r\right)I_{v,\infty}^{(-r)p}(0)
=R_1I_{v,\infty}^{(1-r)p}(0),\qquad r\geq1,
\end{equation}
where $I_{v,\infty}^{(0)p}=0$.
Since
\[
\ker\left(\cV-\frac12\right)
=\left\langle\partial_{t^{j,\uno}}\right\rangle_{j=1}^{\mm},
\qquad R_1\partial_{t^{j,\uno}}=0,
\]
and $\cV+\frac12-r$ is invertible for $r\geq2$, it follows that
\begin{equation}\label{eq:poly-part-minus-one}
\cf^p_{v,\infty}(\lambda,z)
=-\frac{e^{-\lambda/z}}z I_{v,\infty}^{(-1)p}(0),
\qquad
I_{v,\infty}^{(-1)p}(0)
\in\left\langle\partial_{t^{j,\uno}}\right\rangle_{j=1}^{\mm}.
\end{equation}
\end{remark}

\begin{remark} Let us give more details on the asymptotic expansions used in this section.
Consider the set of functions on $\C \setminus e^{\I \phi} \R_+$ appearing in the components of the formal asymptotic one-point cycle period vectors:
\begin{equation}
\cA = \left\{ \lambda^{\frac{\alpha}{\nn_i + 1}+l}, \alpha = 1, \dots , \nn_i,\ i=0, \dots , \mm,  \ l \in \Z \right\} \cup \left\{ \lambda^l , \ l \in\Z \right\} \cup \left\{ \lambda^l ( \Log \lambda - \ch(l) ), \ l \in \Z_{\geq 0} \right\}
\end{equation}
with the strict total order given by
\begin{equation}
\lambda^{\sigma} << \lambda^{\sigma'} \quad \text{for} \quad \sigma < \sigma' 
\end{equation}
and
\begin{equation}
\lambda^l << \lambda^l (\Log \lambda -\ch(l) ) << \lambda^\sigma, \quad \text{for} \quad 0 \leq l < \sigma. 
\end{equation}
The ordered sequence of functions in $\cA$ forms an asymptotic sequence~\cite{Erdelyi1956Asymptotic}, namely for $f, g \in \cA$ with $f<<g$ we have that $f = o(g)$ for $\lambda \to \infty$. Let us denote by $(f_l)_{l\in \Z}$ the ordered sequence of functions in $\cA$, namely $f_{l+1} << f_l$, with $f_0 =1$. We say that the function $f(\lambda)$ defined on $D = \left\{ \lambda \in \C \setminus e^{\I \phi} \R_+ \ | \ |\lambda| > r \right\}$ for some $r\geq0$ has asymptotic expansion $f(\lambda) \sim \sum_{l\geq k} c_l f_l(\lambda)$ for constant coefficients $c_l \in \C$ if
\begin{equation}
f(\lambda) - \sum_{l = k}^n c_l f_l(\lambda) = o(f_{n}) 
\end{equation}
as $\lambda \to \infty$, for all $n\geq k$. 
\end{remark}

Finally, before we proceed further, let us compute the polynomial part for the vectors $\frac 2\deg v_{i,\mu}\in V$. To this end, for the efficient use in the subsequent derivation of the Hirota equations, it is convenient to alter Equations~\eqref{eq:I-p-infty-first}--\eqref{eq:I-p-infty-last} by actually using the $\mu$-th branch of the logarithm instead of the main branch when it appears. To this end, we introduce for this correction the notation $I^{(l)fl}_{p_{i,\mu},\infty}$, $i=0,\dots,\mm$, $\mu=0,\dots,\nn_i$ and $I^{(l)fl}_{v,\infty}$ and $\cf^{fl}_{v,\infty}$ for $v\in V$. 

\begin{convention}
    The periods with superscript $fl$ are extended to $V$ by the same
linearity convention as those with superscript $f$, and
$\cf^{fl}_{v,\infty}
=\sum_{l\in\Z}I^{(l)fl}_{v,\infty}(-z)^l$.
In particular,
\begin{equation}\label{eq:fl-minus-f}
\cf^{fl}_{v,\infty}-\cf^f_{v,\infty}
=-\frac{e^{-\lambda/z}}z
\left(I^{(-1)fl}_{v,\infty}-I^{(-1)f}_{v,\infty}\right),
\end{equation}
where the vector in parentheses is independent of $\lambda$ and
belongs to $\left\langle\partial_{t^{j,\uno}}\right\rangle_{j=1}^{\mm}$.
The superscript $fl$ in this notation refers to the abbreviation of \emph{``formal with $\log$ instead of $\Log$''}.
\end{convention}

Note that in this case the average period vector~\eqref{average-I} gets an extra non-zero component. Namely, we have 
\begin{equation} \label{average-I2}
\sum_{j=0}^{\mm} \sum_{\mu=0}^{\nn_j} (I^{(l)fl}_{p_{j,\mu},\infty})^{(i,\uno)} = - \frac{\pi\I}{2} \frac{\lambda^{-l-1}}{(-l-1)!} (\nn_i-\nn_0)
\end{equation}
for $i=1,\dots,\mm$ and $l< 0$.

\begin{lemma} \label{lem: f infinity in terms of f infinity formal} We have:
\begin{align} \label{eq: f infinity formal polynomial}
    \cf_{\frac 2\deg v_{i,\mu},\infty}
    = \cf^{fl}_{\frac 2\deg v_{i,\mu},\infty} - \sum_{k=1}^{i-1} \cf_{w_{k},\infty} + \cf_{u,\infty},
\end{align}
where 
\begin{align}
    u = \frac 1\deg \sum_{j=1}^\mm \Big( \sum_{k=j+1}^\mm (\nn_k+1) \Big) w_j.
\end{align}
\end{lemma}

\begin{proof}
By \eqref{eq:poly-part-minus-one} and \eqref{eq:fl-minus-f},
it is enough to compare the $(k,\uno)$
components, $k=1,\dots,\mm$, of the $(-1)$-periods on both sides of Equation~\eqref{eq: f infinity formal polynomial}. The definition~\eqref{intela} for $l=-1$, the identity
$\partial_{t^{k,\ln}}\lambda(p,t)=(p-t^{k,\uno})^{-1}$,
and the formulas~\eqref{ip0}--\eqref{ipj}
for the formal zeroth periods give, by linearity,
\begin{align}
\left(I_{\frac2\deg(v_{i,\mu}-v_{0,0})}^{(-1)}
\right)^{(k,\uno)}
&=\int_{p_{0,0}(\lambda)}^{p_{i,\mu}(\lambda)}
\frac{dp}{p-t^{k,\uno}}
=\log(p-t^{k,\uno})\Big|_{p_{0,0}(\lambda)}^{p_{i,\mu}(\lambda)},\\
I_{\frac2\deg(v_{i,\mu}-v_{0,0}),\infty}^{(0)f}(\infty)
&=-\partial_{t^{i,\ln}},\qquad i>0.
\end{align}
Taking constant terms at $\lambda\sim\infty$ in \eqref{Iasy}
for $l=-1$, and using
\eqref{eq:period-log-branches-zero}--\eqref{eq:period-log-branches-finite}
and the chosen calibration, we obtain, for $j=1,\dots,\mm$,
\begin{align}
\left(
I_{\frac2\deg(v_{j,\mu}-v_{0,0}),\infty}^{(-1)}
-I_{\frac2\deg(v_{j,\mu}-v_{0,0}),\infty}^{(-1)fl}
\right)^{(k,\uno)}
& =
\begin{cases}
\log\hat c_j-S_{1;(j,\ln)}^{(j,\uno)},&k=j,\\
\log(t^{j,\uno}-t^{k,\uno})-S_{1;(j,\ln)}^{(k,\uno)},&k\ne j
\end{cases}
\\ \notag & 
=-\pi\I\sum_{l=1}^{j-1}\delta_l^k .
\end{align}
For $\frac2\deg(v_{0,\mu}-v_{0,0})$ the same difference is zero. Thus, using the formula
for $\cf_{w_j,\infty}$ given in Equation~\eqref{eq: cf w-j-infty}, for all $i=0,\dots,\mm$, $\mu=0,\dots,\nn_i$ we have
\begin{equation}
\cf_{\frac2\deg v_{i,\mu},\infty}
-\cf^{fl}_{\frac2\deg v_{i,\mu},\infty}
=\cf_{\frac2\deg v_{0,0},\infty}
-\cf^{fl}_{\frac2\deg v_{0,0},\infty}
-\sum_{k=1}^{i-1}\cf_{w_k,\infty}.
\end{equation}
Finally, $\sum_{i=0}^{\mm}\sum_{\mu=0}^{\nn_i}v_{i,\mu}=0$.
Summing up the last identity and using linearity of $\cf$ implies
\begin{align}
\cf_{\frac2\deg v_{0,0},\infty}
-\cf^{fl}_{\frac2\deg v_{0,0},\infty}
&=\tfrac 1\deg \sum_{k=1}^{\mm}\sum_{i=k+1}^{\mm}
(\nn_i+1)\cf_{w_k,\infty}
=\cf_{u,\infty},
\end{align}
which proves the claim.
\end{proof}

\subsection{Equations and general construction of superpotential}

Consider $u^1,\dots,u^{\dim}$ be the critical values of $\lambda(p,\mathbf{a})$ and $L_i$, $i=1,\dots,\dim$, some chosen cuts from $u^i$ to $\infty$ in the $\lambda$-plane. These cuts are double-covered by cycles in the relative homology of $(\C P^1,\lambda^{-1}(\infty))$ in the $p$-plane that we denote by $\pL_i$. Then we have
\begin{align}
	\mathcal{J}_i\coloneqq \frac{1}{\sqrt{z}}\int_{\pL_i} e^{\lambda/z} dp
\end{align}
satisfy 
\begin{align}
	z\dell_\alpha\dell_\beta 	\mathcal{J}_i & = C_{\alpha\beta}^\gamma \dell_\gamma 	\mathcal{J}_i\; 
	& (z\dell_z+ E+ \tfrac 12 - \tfrac{1}{\nn_0+1}) 	\mathcal{J}_i\ &=0; & i&=1,\dots,\dim;
\end{align}
hence the vectors
\begin{align}
	(J_i)^\alpha \coloneqq \frac{1}{\sqrt{z}}\int_{\pL_i} {\eta^{\alpha\beta} } \partial_\beta \lambda e^{\lambda/z} dp = - \frac{1}{\sqrt{z}}\int_{L_i} {\eta^{\alpha\beta} } \partial_\beta p(\lambda,\mathbf{a}) e^{\lambda/z} d\lambda
\end{align}
satisfy 
\begin{align}
	z\dell_\alpha J_i& = \dell_\alpha \bullet J_i; 
	& (z\dell_z+ E+ \cV ) J_i &=0; & i&=1,\dots,\dim;
\end{align}
or, equivalently, the vectors
\begin{align}
	(I^{(0)}_p(\lambda,\mathbf{a}) )^\alpha \coloneqq -\frac 12 \eta^{\alpha\beta}\dell_\beta p
\end{align}
satisfy
\begin{align} \label{eq:FuchsianSystem}
		-(E\bullet-\lambda)\dell_\alpha I^{(0)}_p & = \dell_\alpha\bullet \Big(\frac 12 +\cV \Big) I^{(0)}_p;
	& (E\bullet-\lambda)\dell_\lambda I^{(0)}_p & = \Big(\frac 12 +\cV \Big) I^{(0)}_p;
\end{align}
for every branch of the multi-valued function $p(\lambda,\mathbf{a})$. 

Recall the universal Dubrovin's construction of a superpotential from the analysis of the Fuchsian system in~\cite[Section 5]{Dubrovin1999Painleve}, see also its expositions in~\cite{DNOPS1,DNOPS2}. Recall also the theory of Chekhov-Eynard-Orantin topological recursion~\cite{EynardOrantin}
and a general result on identification of Dubrovin's superpotentials and spectral curves in topological recursion in~\cite{DNOPS1,DNOPS2}, see also a very recent exposition in~\cite{xiong2026spectralcurvessemisimpleconformal}. 

\begin{proposition} 
We have that: 
\begin{enumerate}
\item For the Dubrovin-Frobenius manifold $\calH_{0;\nn_0,\nn_1,\dots,\nn_\mm}$, there exists a system of choices in the universal Dubrovin's construction of a superpotential that returns the multi-valued function $p=p(\lambda,\mathbf{a})$ given by~\eqref{eq:General-Superpotential}. 
\item For each semi-simple point of $\calH_{0;\nn_0,\nn_1,\dots,\nn_\mm}$, the $n$-point functions of the associated ancestor potential are computed by topological recursion applied to $\C\mathrm{P}^1$ with the global affine coordinate $y=p$ and $x=\lambda(p,\mathbf{a})$. 
\end{enumerate}
\end{proposition}

For the second statement of this proposition one traditionally has to specify the Bergman kernel, which is then given by $B=dp_1dp_2/(p_1-p_2)^2$, but in this case there is no other possible choice, so we omit it in the statement. The definition of the ancestor potential is recalled below in Section~\ref{sec: GiventalTheory}.

\begin{proof} The proof of the first statement of the proposition  just repeats \emph{mutatis mutandis}  the proofs of~\cite[Theorems 7.1 and 8.1]{DNOPS1}. The second statement is a direct corollary of~\cite[Theorem 5.1]{DNOPS1}.
\end{proof}

\section{Givental’s quantization formalism} \label{Givental}

\subsection{Ancestor and descendant potentials} \label{sec: GiventalTheory}

We recall here very briefly the main formulas of the Givental theory just to fix the notation, without going into details. For a reference see~\cite{Givental2001GromovWitten,Giv-An} and subsequent expositions in~\cite{MilanovTsengP1,BakalovMilanov}. For better alignment with the notation and presentation style of the present paper it might be convenient to use the exposition in~\cite[Section 3]{Carlet2021Higher}. 

Let $V=\langle \{ \partial_{t^{\hat\alpha}} \}_{\hat\alpha\in \Ind} \rangle$ with the inner product given by~\eqref{eq: InnerProduct}. This inner product implies a symplectic pairing on the formal loop space $V((z))$, which can be then identified with $T^*(V[[z]])$. This allows us to apply the Weyl quantization to at most quadratic functions on $V((z))$, turning them into differential operators of order at most two on the Fock space of functions on $V[[z]]$ represented as formal power series in the variables $q^{\hat\alpha}_{d}+e^{\hat\alpha}\delta^1_d = t^{\hat\alpha,d}$. Here $e^{\hat\alpha}$ are the components of the unit vector field $e=e^{\hat\alpha}\partial_{t^{\hat{\alpha}}}$, and the shift of the variable $q^1_d$ is called dilaton shift.

This allows us to associate with a vector $\cf = \sum_l \cf_l z^l \in V((z))$ a linear differential operator $\widehat\cf$ obtained by quantizing its linear Hamiltonian $h_\cf$. Its normally ordered exponential is denoted by
$\widehat{e^{\cf}} = e^{\widehat {\cf_-}} e^{\widehat {\cf_+}}$, where $\cf_+ = \sum_{l\geq 0} \cf_l z^l$ and $\cf_- = \sum_{l< 0} \cf_l z^l$.   Also, with a symplectic operator $M(z)$ we associate the operator $\hat M = e^{\hat{h}_{\log M}}$, where $h_{\log M}$ is the quadratic Hamiltonian associated to $\log M$. Here one has to assume that $\log M$ is either a formal power series in $z$ or in $z^{-1}$. 

Givental~\cite{Givental2001GromovWitten} associated with a Dubrovin-Frobenius manifold two matrices, $S$ and $R$. The matrix $S$ is a formal power series in $z^{-1}$ that fixes the calibration, we construct it explicitly in Section~\ref{sec: Calibration}.
The matrix $R(z)$ is a formal power series in $z$ and is constructed as a part of the asymptotic solution of~\eqref{eq: Deformed Flat Connection} near the essential singularity $z=0$ of the form $\Psi^{-1} R(z) e^{U/z}$, where $\Psi$ is the transition matrix from flat to normalized canonical frame and $U$ is the diagonal matrix of canonical coordinates, $U=\mathop{\mathrm{diag}}(u^1,\dots,u^{\dim})$. Note that $S$, $R$, $\Psi$, and $U$ all depend on the point of Dubrovin-Frobenius manifold.
 
Let $\tau_{KdV}(t, \epsilon^2)$ be the Kontsevich-Witten tau function of the KdV hierarchy, a formal power series in the variables $t= \{t_d\}_{d\geq0}$ with coefficients Laurent series in $\epsilon^2$. Givental's total ancestor potential~\cite{Givental2001GromovWitten} is given by
\begin{equation} \label{eq: Ancestor Potential}
\cA (q) = \hat{\Psi} \hat{R} \prod_{i=1}^{\dim} \tau_{KdV}(\{Q_d^i+\delta_{d,1}\}_{d\geq0}, \epsilon^2 ),
\end{equation}
where the operator $\hat{\Psi}$ performs the substitution $Q_d^i = \Psi^i_{\hat\alpha} q^{\hat\alpha}_d$, $i=1,\dots,\dim$, $d\geq 0$. 
Thus, the total ancestor potential $\cA$ is a formal power series in the variables $q^{\hat\alpha}_{d}+e^{\hat\alpha}\delta^1_d$ for $\hat\alpha\in \mathsf{Ind}$ and $d \geq0$, whose coefficients are Laurent series in $\epsilon$, and which depends analytically on the point of the underlying Frobenius manifold. 
Givental's total descendant potential~\cite{Givental2001GromovWitten} is given by
\begin{equation}
\cD (t) = C \hat{S}^{-1} \cA(q),
\end{equation}
where $C$ is an additional constant that also depends on the point of Dubrovin-Frobenius manifold, while one can prove that $\cD (t)$ does not have such dependence.

\subsection{General conjugation formulas}

In the next section we construct the vertex operators from the period vectors associated to the superpotential~\eqref{eq:superpotential}. For the derivation of the Hirota equations we will need the following two lemmas; they are used in the computation of the phase factors that arise when a vertex operator is conjugated by an element of the Givental group. They are both consequences of the  Baker-Campbell-Hausdorff formula. 

\begin{lemma} \label{Sconjlemma}
Let $\cf = \sum_l \cf_l z^l$ be an element of the loop space $V((z))$ and $S(z)=\sum_{k\geq 0} S_k z^{-k}$ an element of the twisted loop group, then we have that 
\begin{equation}
\hat{S} \widehat{e^{\cf}} \hat{S}^{-1} = e^{\frac12 W(\cf_+, \cf_+)} \widehat{e^{S\cf}}
\end{equation}
where
\begin{equation}
W(\cf_+, \cf_+) = \sum_{k,l \geq 0} ( W_{k,l} \cf_l, \cf_k ) 
\end{equation}
and $W_{k,l} \in \mathrm{End}(V)$ are defined by
\begin{equation}
\sum_{k,l \geq 0} W_{k,l} w^{-k} z^{-l} = \frac{S^*(w) S(z) -1}{w^{-1} + z^{-1}} .
\end{equation}
\end{lemma}

\begin{lemma} \label{Rconjlemma}
Let $\cf = \sum_l I^{(l)}  (-z)^l$ be an element of the loop space $V((z))$ and $R(z)=\sum_{k\geq 0} R_k z^{k}$ an element of the twisted loop group, then we have that
\begin{equation}
\hat{R}^{-1} \widehat{e^{\cf}} \hat{R} = e^{\frac12 V\cf_-^2} \widehat{e^{R^{-1}\cf}}
\end{equation}
where
\begin{equation}
\frac12 V\cf_-^2 = \frac12 \sum_{k,l \geq0} (V_{k,l} I^{(-l-1)} , I^{(-k-1)} )
\end{equation}
and $V_{k,l} \in \mathrm{End}(V)$ are defined by
\begin{equation}
\sum_{k,l \geq 0} V_{k,l} w^{k} z^{l} = \frac{1- R(w) R^*(z)}{w + z} .
\end{equation}
\end{lemma}

\subsection{The vertex operators} 

For $v\in V$, let the vertex operator $\Gamma^v$ be defined as the normally ordered exponential of the quantization of linear Hamiltonian $h_{\cf_v}$ associated with $\cf_v$, namely
\begin{equation}
	\label{eq:defquant}
	\Gamma^v \coloneqq e^{\widehat{\cf_v}}=e^{\widehat{(\cf_v)_-}}e^{\widehat{(\cf_v)_+}}.	
\end{equation}
Notice in particular that, since $(\cf_{w_j})_- = \cf_{w_j}$, we have $\Gamma^{w_j} = e^{\widehat{(\cf_{w_j})_-}}$.

\begin{lemma} 
\label{lem:monodromy-action-on-vertex-operators}	
	We have
	\begin{align}
		\gamma_{\deg+j-1} \Gamma^{\frac 2{\deg} v_{0,0}} & = \bigg(\prod_{k=1}^j \Gamma^{-2w_k}\bigg) \Gamma^{\frac 2{\deg} v_{j,0}}, & & \\ \notag 
		\gamma_{\deg+j-1} \Gamma^{\frac 2{\deg} v_{j,0}} & = \bigg(\prod_{k=1}^j \Gamma^{2w_k}\bigg) \Gamma^{\frac 2{\deg} v_{0,0}}, &  j&=1,\dots,\mm,
	\end{align}
	and the action of any other $\gamma_i$, $i=1,\dots,\deg-1$, on $\Gamma^{\frac 2{\deg} v_{j,a}}$ follows its action on $v_{j,a}$ according to Diagram~\ref{diagram-2}.
\end{lemma}

\subsection{\texorpdfstring{$\hat{R}$}{hat-R} conjugation of the vertex operators}   

The following formula gives the phase factors arising in the conjugation of the vertex operators by the Givental group $R$ action. 
\begin{proposition} \label{Rconj}
For $i = 1, \dots , \dim$ and $\lambda \sim u^i$ we have
\begin{equation}
\hat{R}^{-1} \widehat{e^{\Psi \cf_{c e_i}}} \hat{R} = e^{\frac{c^2}{2} \int_{u^i}^\lambda \left( \cW_{e_i, e_i} -\frac12 \frac{1}{\rho - u^i} \right) d\rho} e^{c \widehat{\cf_{KdV} (\lambda - u^i,z) e_i}}.
\end{equation}
\end{proposition}

\begin{proof}
The proof follows from Lemma~\ref{Rconjlemma} and the following asymptotic formula: 
\begin{equation} \label{Rasy}
\cf_{e_i} (t, \lambda, z) \sim \Psi^{-1}(t) R(t, z) \cf_{KdV} (\lambda - u^i, z) {e_i},
\end{equation}
which holds for $i = 1, \dots , \dim$ and $\lambda \sim u^i$. Here $\cf_{KdV}(\lambda,z) = \sum_{l \in \Z} I^{(l)}_{KdV} (\lambda) (-z)^l$ and $I_{KdV}^{(l)} (\lambda) = \partial_\lambda^l (2 \lambda)^{-1/2}$.
For details see e.~g.~\cite[Section 5.6]{Carlet2023Enumeration}.
\end{proof}

\subsection{\texorpdfstring{$\hat{S}$}{hat-S} conjugation of the vertex operators} 

We compute the phase factors arising in the conjugation of the vertex operators by the Givental group $S$ action.  The vertex operators $\Gamma^v_\infty$ are defined by 
\begin{equation} \label{vertexinf}
\Gamma^{v}_\infty \coloneqq  e^{\widehat{\mathfrak{f}_{v,\infty}}} = e^{\widehat{(\mathfrak{f}_{v,\infty})_-}}e^{\widehat{(\mathfrak{f}_{v,\infty})_+}}
\end{equation}
where $\cf_{v,\infty}$ is defined in~\eqref{eq: formula cf-infty}. We will also use 
\begin{equation} \label{vertexinf formal}
\Gamma^{v,fl}_\infty \coloneqq e^{\widehat{\cf^{fl}_{v,\infty}}} = e^{\widehat{(\cf^{fl}_{v,\infty})_-}}e^{\widehat{(\cf^{fl}_{v,\infty})_+}},
\end{equation}
where $\cf^{fl}_{v,\infty}$ is defined by Equation~\eqref{eq:fl-minus-f} in combination with Equation~\eqref{fvinf}. 

\begin{proposition} \label{Sconj}
Let $v\in V$ and $\lambda \sim \infty$, we have
\begin{equation}
\hat{S} \Gamma^v_\infty \hat{S}^{-1} = e^{\frac12 C_{v, v} +\frac12 \int_\lambda^\infty ( \cW_{v, v} - \cW_{v,v}^\infty ) d\rho }   \Gamma^v .
\end{equation}
The bilinear form $C_{u,v}$ on $V$ is defined by 
\begin{equation} \label{eq: Definition of C constants}
C_{p_j, p_{j'}} = \frac14 S_{1; (j, \ln)}^{(j', \uno)}
\end{equation}
for $j, j' = 1, \dots , \mm$ and zero otherwise. 
\end{proposition}

\begin{proof}
Because of the Lemma~\ref{Sconjlemma}, we just need to compute $W((\cf_{v, \infty})_+, (\cf_{v, \infty})_+)$. More generally,  we have by definition that
\begin{equation}
W((\cf_{u, \infty})_+, (\cf_{v, \infty})_+) = \sum_{k,l\geq0} (-1)^{k+l} (W_{k,l} I_{u, \infty}^{(l)},  I_{v, \infty}^{(k)}),
\end{equation}
and spelling out the definition of $W_{k,l}$ and using~\eqref{Iasy} for $l=0$ we find that
\begin{equation}
\partial_\lambda W((\cf_{u, \infty})_+, (\cf_{v, \infty})_+) = - \cW_{u, v} + \cW_{u,v}^\infty.
\end{equation}
The right-hand side has an asymptotic expansion for $\lambda \sim \infty$ in negative powers of the roots of $\lambda$ with no constant term. We can therefore integrate to obtain the desired expression. The integration constant is given by 
\begin{equation}
C_{u,v}=\lim_{\lambda \to \infty} W((\cf_{u, \infty})_+, (\cf_{v, \infty})_+) = \lim_{\lambda \to \infty} (W_{0,0} I_{u, \infty}^{(0)},  I_{v, \infty}^{(0)}) = (S_1 J_{u, \infty}^{(0)},  J_{v, \infty}^{(0)}) 
\end{equation} 
where $J_{u, \infty}^{(0)} = \lim_{\lambda \to \infty}  I_{u, \infty}^{(0)}$. From the definition of $I^{(0)}_{p_i, \infty}$ given in \S~\ref{asy-p-inf} we obtain 
\begin{equation}
C_{p_j, p_{j'}} = \frac14 S_{1; (j, \ln)}^{(j', \uno)}
\end{equation}
for $j, j' = 1, \dots , \mm$ and zero otherwise. 
\end{proof}

\section{Hirota bilinear equations} \label{sec:Hirota}

\subsection{Ancestor Hirota bilinear equations} \label{sec:def-hirota-ancestor}

Let us define the ancestor Hirota one-form $\omega$ as the following formal power series in the variables $q^{i,\alpha}_\ell+e^{i,\alpha}\delta^1_\ell$ and $\bar q^{i,\alpha}_\ell+e^{i,\alpha}\delta^1_\ell$ for $(i,\alpha)\in \mathsf{Ind}$ and $\ell \geq0$ with coefficients that are Laurent series in $\epsilon$
\begin{equation} \label{A-HQE}
\omega = 	\left( \prod_{j=1}^\mm \cN_j \otimes \cN_j\right)
	\left( \sum_{i=0}^{\mm} \sum_{a=0}^{\nn_i} c_{i,a}\Gamma^{\frac 2{\deg} v_{i,a}} \otimes \Gamma^{-\frac 2{\deg}v_{i,a}}\right)  \cA \otimes \cA \  d\lambda ,
\end{equation}
and whose coefficients are multivalued holomorphic functions in $\lambda$ at $\lambda \not =u^1,\dots,u^{\dim}$.

In the infinite orbit $\overline O$ of the monodromy group defined in Section \ref{subsec:monodromy-choice-orbit} we choose 
a finite subset $O\coloneqq \{\frac 2{\deg} v_{i,a}  | i=0,\dots,\mm, a=0,\dots,\nn_i \}$, and we associate the functions $c_{i,a}\coloneqq c_{i,a,\vec 0}$ defined in Section~\ref{subsec:covariant-coefficients} to the vectors in $O$. 

Recall that $(I^{(-1)}_{w_j})^{i,\alpha}=\pi\I\delta^{i,\alpha}_{j,\uno}$, hence $(I^{(-1)}_{w_j})_{i,\alpha}=\pi\I\delta_{i,\alpha}^{j,\ln}$, $j=1,\dots,\mm$, see~\eqref{Ilwj}. Define 
\begin{equation}
	\cN_j \coloneqq \exp\left( - \sum_{(i,\alpha,\ell)\not= (j,\ln,0)}  \frac{(I^{(-\ell-1)}_{w_j})_{i,\alpha} }{(I^{(-1)}_{w_j})_{j,\ln}}  q^{i,\alpha}_\ell \partial_{q^{j,\ln}_0}  \right).
\end{equation}

\begin{proposition} \label{lem:SingleValued}
For $q^{j,\ln}_0-\bar{q}^{j,\ln}_0=\epsilon (k_j+\frac 2{\deg}(\nn_j+1))$, $k_j\in \Z$, $j=1,\dots,\mm$ the one-form $\omega$ is single-valued in $\lambda$.  
\end{proposition}

\begin{proof}
	We need to prove that \eqref{A-HQE} is invariant under the action of  $\gamma_1, \dots,\gamma_{\dim}$.  Recall that the coefficients of $\cN_j$ are single-valued functions in $\lambda$, $j=1,\dots,\mm$ and that for $i=1,\dots,\deg-1$ the action of $\gamma_i$ just interchanges two summands in~\eqref{A-HQE}, leaving it invariant.
	
	For $\gamma_{\deg+j-1}$, $j=1,\dots,\mm$, we use Lemmata~\ref{lem:coefficients} and~\ref{lem:monodromy-action-on-vertex-operators}. We have:
	\begin{align} \label{eq:firststepgamma2AncestorHQE}
		\gamma_{\deg+j-1}\left( \prod_{k=1}^\mm \cN_k \otimes \cN_k\right)
		&\left( \sum_{i=0}^{\mm} \sum_{a=0}^{\nn_i} c_{i,a}\Gamma^{\frac 2{\deg} v_{i,a}} \otimes \Gamma^{-\frac 2{\deg}v_{i,a}}\right) \left( \cA \otimes \cA \right) d\lambda 
		\\  \notag 
		 =\left( \prod_{k=1}^\mm \cN_k \otimes \cN_k\right) &\Bigg(   \left(\prod_{l=1}^j e^{-\frac 2{\deg} 2\pi\I(\nn_l+1)} e^{2\hat \cf_{w_l}}\otimes e^{-2\hat \cf_{w_l}}\right) c_{0,0} \Gamma^{\frac 2{\deg} v_{0,0}} \otimes \Gamma^{-\frac 2{\deg} v_{0,0}} 
		\\ \notag  
		&+\left(\prod_{l=1}^j e^{\frac 2{\deg} 2\pi\I(\nn_l+1)} e^{-2\hat \cf_{w_l}}\otimes e^{2\hat \cf_{w_l}}\right) c_{j,0} \Gamma^{\frac 2{\deg} v_{j,0}} \otimes \Gamma^{-\frac 2{\deg} v_{j,0}} 
		\\ \notag 
        &+\mathop{\sum\sum}\limits_{\substack{i=0\ a=0 \\ (i,a)\not= (0,0), (j,0)}}^{\mm \quad \nn_i}
        c_{i,a}\Gamma^{\frac 2{\deg} v_{i,a}} \otimes \Gamma^{-\frac 2{\deg}v_{i,a}}\Bigg) \left( \cA \otimes \cA \right) d\lambda.
	\end{align}
	Note that $\cN_k e^{\pm 2\hat{\cf}_{w_l}} = e^{\pm 2\pi\I\epsilon^{-1} q^{k,\ln}_0} \cN_k$ if $k=l$ and $ e^{\pm 2\hat{\cf}_{w_l}}\cN_k$ otherwise. Therefore
	\begin{align}
		&  \left( \prod_{k=1}^\mm \cN_k \otimes \cN_k\right)  \left(\prod_{l=1}^j e^{\mp\frac 2{\deg} 2\pi\I(\nn_l+1)} e^{\pm 2\hat \cf_{w_l}}\otimes e^{\mp 2\hat \cf_{w_l}}\right) 
		\\ \notag & = 	\left(\prod_{l=1}^j e^{\mp\frac 2{\deg} 2\pi \I (\nn_l+1) \pm \frac{2\pi\I}\epsilon (q^{l,\ln}_0-\bar q^{l,\ln}_0)} \right) \left( \prod_{k=1}^\mm \cN_k \otimes \cN_k\right),
	\end{align}
	and the right hand side of~\eqref{eq:firststepgamma2AncestorHQE} is equal to~\eqref{A-HQE} under the condition $ \frac{q^{j,\ln}_0-\bar{q}^{j,\ln}_0}{\epsilon}- \frac{2 (\nn_j+1) }{\deg}  =k_j$, $k_j\in \mathbb{Z}$, $j=1,\dots,\mm$.
\end{proof}

When $\omega$ is expressed in the variables $x^{i,\alpha}_\ell = \frac12 \left( q^{i,\alpha}_\ell + \bar q^{i,\alpha}_\ell  \right)+e^{i,\alpha}\delta^1_\ell$ and $y^{i,\alpha}_\ell = \frac12 \left( q^{i,\alpha}_\ell - \bar q^{i,\alpha}_\ell  \right)$ for $(i,\alpha)\in \mathsf{Ind}$ and $\ell \geq0$, the coefficient of each monomial in the variables $y^{i,\alpha}_\ell$ is a rational function in $\lambda$. We say that the one-form $\omega$ is regular if the coefficient of each monomial in the variables $y^{i,\alpha}_\ell$ has no poles at $\lambda= u^1,\dots,u^{\dim}$, namely if it is a polynomial. 

\begin{theorem} \label{thm: ancestor Hirota}
The ancestor potential $\cA$ satisfies the ancestor Hirota bilinear equations, namely for $q^{j,\ln}_0-\bar q^{j,\ln}_0 = \epsilon(k_j+\frac{2(\nn_j+1)}{\deg})$, $k_j\in\Z$, $j=1,\dots,\mm$ the one-form $\omega$ is regular. 
\end{theorem}

\begin{proof} The proof repeats \emph{mutatis mutandis} the proofs of~\cite[Theorem 32]{Carlet2021Higher} and~\cite[Theorem 19]{Carlet2023Enumeration}. It is a local analysis of the differential form~\eqref{A-HQE} near the suspected possible poles at $\lambda=u^1,\dots,u^{\dim}$, based on Proposition~\ref{Rconj} and Equation~\eqref{eq: Ancestor Potential} for Givental's ancestor potential, and no new observations or subtleties are involved in the argument.
\end{proof}

\subsection{Descendant Hirota bilinear equations} 

Let us define the descendant Hirota one-form $\omega_\infty$ as the following formal power series in the variables $q^{i,\alpha}_\ell+e^{i,\alpha}\delta^1_\ell$ and $\bar q^{i,\alpha}_\ell+e^{i,\alpha}\delta^1_\ell$ for $(i,\alpha)\in \mathsf{Ind}$ and $\ell \geq0$ with coefficients that are Laurent series in $\epsilon$
\begin{align}
	\omega_\infty = \cN_\infty\otimes \cN_\infty \left(\sum_{i=0}^\mm  \sum_{\mu=0}^{\nn_i} c^\infty_{i,\mu} 
	\left(\prod_{k=1}^{i-1}  e^{2\pi\I  \frac{\nn_k+1}{\deg}} \Gamma_\infty^{-w_k} \otimes \Gamma_{\infty}^{w_k} \right)
	\Gamma_\infty^{\frac{2}{\deg} v_{i,\mu},fl}\otimes \Gamma_\infty^{-\frac{2}{\deg} v_{i,\mu},fl} \right) \calD\otimes \calD \ d\lambda
\end{align}
and whose coefficients are asymptotic series for $\lambda\sim\infty$. The sum is over the set $O$ of vectors $\frac{2}{\deg}v_{i,\mu}$, $i=0,\dots,\mm$, $\mu = 0,\dots, \nn_i$ defined by
\begin{align}
	\frac{2}{\deg} v_{i,\mu} = 2 p_{i,\mu} -\frac{2}{\deg} \sum_{j=0}^{\mm} \sum_{\nu=0}^{\nn_j} p_{j,\nu}. 
\end{align}
From the formulas~\eqref{eq:I-p-infty-first}--\eqref{eq:I-p-infty-last}
and the definition of the periods with superscript $fl$, see Equation~\eqref{eq:fl-minus-f}, we obtain,
by linearity, the following formulas for all $l\in\Z$.
For $\mu=0,\dots,\nn_0$, we have
\begin{align} \label{eq: fl periods for vertex operators, part 0}
\left(I^{(l)fl}_{\frac2\deg v_{0,\mu},\infty}\right)^{(0,\alpha)}
&=
\begin{cases}
\left(\frac{\alpha}{\nn_0+1}-l\right)_l
\lambda^{\frac{\alpha}{\nn_0+1}-l-1},&l\geq0,\\
\left(\frac{\alpha}{\nn_0+1}\right)_{-l}^{-1}
\lambda^{\frac{\alpha}{\nn_0+1}-l-1},&l<0,
\end{cases}
\qquad \alpha=1,\dots,\nn_0,
\\ \notag
\left(I^{(l)fl}_{\frac2\deg v_{0,\mu},\infty}\right)^{(i,\alpha)}
&=0,\qquad \alpha=1,\dots,\nn_i,
\\ \notag
\left(I^{(l)fl}_{\frac2\deg v_{0,\mu},\infty}\right)^{(i,\uno)}
&=
\begin{cases}
\frac{(-1)^l l!}{\nn_0+1}\lambda^{-l-1},&l\geq0,\\[2pt]
\frac{\lambda^{-l-1}}{(-l-1)!}
\left(
\frac{\Log\lambda+2\pi\I\mu-\ch(-l-1)}{\nn_0+1}
+\frac{\pi\I(\nn_i-\nn_0)}{\deg}
\right),&l<0,
\end{cases}
\\ \notag
\left(I^{(l)fl}_{\frac2\deg v_{0,\mu},\infty}\right)^{(i,\ln)}
&=
\begin{cases}
0,&l>0,\\
\frac{\nn_i+1}{\deg}\frac{\lambda^{-l}}{(-l)!},&l\leq0,
\end{cases}
\end{align}
where $i=1,\dots,\mm$ in the last three equations.
For $j=1,\dots,\mm$ and $\mu=0,\dots,\nn_j$, we have
\begin{align} \label{eq: fl periods for vertex operators, part j not 0}
\left(I^{(l)fl}_{\frac2\deg v_{j,\mu},\infty}\right)^{(0,\alpha)}
&=0,\qquad \alpha=1,\dots,\nn_0,
\\ \notag
\left(I^{(l)fl}_{\frac2\deg v_{j,\mu},\infty}\right)^{(i,\alpha)}
&=-\delta_j^i
\begin{cases}
\left(\frac{\alpha}{\nn_j+1}-l\right)_l
\lambda^{\frac{\alpha}{\nn_j+1}-l-1},&l\geq0,\\
\left(\frac{\alpha}{\nn_j+1}\right)_{-l}^{-1}
\lambda^{\frac{\alpha}{\nn_j+1}-l-1},&l<0,
\end{cases}
\quad \alpha=1,\dots,\nn_i,
\\ \notag
\left(I^{(l)fl}_{\frac2\deg v_{j,\mu},\infty}\right)^{(i,\uno)}
&=
\begin{cases}
-\delta_j^i\frac{(-1)^l l!}{\nn_j+1}\lambda^{-l-1},&l\geq0,\\[2pt]
\frac{\lambda^{-l-1}}{(-l-1)!}
\left(
-\frac{\delta_j^i\bigl(\Log\lambda+2\pi\I\mu-\ch(-l-1)\bigr)}
{\nn_j+1}
+\frac{\pi\I(\nn_i-\nn_0)}{\deg}
\right),&l<0,
\end{cases}
\\ \notag
\left(I^{(l)fl}_{\frac2\deg v_{j,\mu},\infty}\right)^{(i,\ln)}
&=
\begin{cases}
0, & l>0, \\
\left(\frac{\nn_i+1}{\deg}-\delta_j^i\right)
\frac{\lambda^{-l}}{(-l)!},&l\leq0,
\end{cases}
\end{align}
where $i=1,\dots,\mm$ in the last three equations.
The fractional powers in these formulas use
$\log\lambda=\Log\lambda+2\pi\I\mu$. In particular,
\begin{align} \label{eq: I-0-infty-0}
	(I^{(0)}_{\frac 2{\deg} v_{0,\mu},\infty})^{(0,\alpha)} & = \lambda^{\frac{\alpha-1-\nn_0}{\nn_0+1}} & \alpha = 1,\dots, \nn_0,
	\\ \notag 
	(I^{(0)}_{\frac 2{\deg} v_{0,\mu},\infty})^{i,\alpha} & = 0, &  i=1,\dots,\mm,\ \alpha = 1,\dots,\nn_i,
	\\ \notag 
	(I^{(0)}_{\frac 2{\deg} v_{0,\mu},\infty})^{i,\uno} & =  \frac {\lambda^{-1}}{\nn_0+1} , & i=1,\dots,\mm,
	\\ \notag 
	(I^{(0)}_{\frac 2{\deg} v_{0,\mu},\infty})^{i,\ln} & = \frac {\nn_i+1}\deg, & i=1,\dots,\mm,
\end{align}
and 
\begin{align} \label{eq: I-0-infty-j}
	(I^{(0)}_{\frac 2{\deg} v_{j,\mu},\infty})^{0,\alpha} & = 0 & \alpha = 1,\dots, \nn_0,
	\\ \notag 
	(I^{(0)}_{\frac 2{\deg} v_{j,\mu},\infty})^{i,\alpha} & = -\delta^i_j \lambda^{\frac{\alpha-1-\nn_j}{\nn_j+1}}, &  i=1,\dots,\mm,\ \alpha = 1,\dots,\nn_i,
	\\ \notag 
	(I^{(0)}_{\frac 2{\deg} v_{j,\mu},\infty})^{i,\uno} & =  - \delta^i_j \frac {\lambda^{-1}}{\nn_j+1}, & i=1,\dots,\mm,
	\\ \notag 
	(I^{(0)}_{\frac 2{\deg} v_{j,\mu},\infty})^{i,\ln} & = - \delta^i_j + \frac {\nn_i+1}\deg , & i=1,\dots,\mm,
\end{align}
for $j=1,\dots,\mm$. We omit here the superscript $fl$ since for $l\geq 0$ we have $I^{(l)}_{v,\infty} = I^{(l),f}_{v,\infty} = I^{(l),fl}_{v,\infty}$, $v\in V$.
Recall also that
$(I^{(-1)}_{w_j,\infty})^{(i,\alpha)}
=\pi\I\delta^{i,\alpha}_{j,\uno}$, $j=1,\dots,\mm$,
and that the full series $\cf_{w_j,\infty}$ is given in Equation~\eqref{eq: cf w-j-infty}.
The vertex operators are defined by~\eqref{vertexinf formal}
and~\eqref{vertexinf}.

The operator $\cN_\infty$ is defined by
\begin{align} 
\label{eq: formula for N-infinity}
\cN_\infty & =  \exp \left( -\sum_{i=1}^\mm\sum_{d\geq 1} \frac{\lambda^d}{d!} q^{i,\ln}_{d} \frac{\dell}{\dell q^{i,\ln}_{0}} \right)
\end{align}
and the coefficients $c^\infty_{i,\mu}$ by
\begin{align} \label{eq: c-infinity}
	c^\infty_{0,\mu} & = \frac{\lambda^{-1-\frac{1}{\nn_0+1}+\frac{2}{\deg}}}{\nn_0+1} \cdot e^{2\pi\I\mu\left(-1-\frac{1}{\nn_0+1}+\frac{2}{\deg}\right)},  & \mu =0, \dots , \nn_0, \\ \notag 
	c^\infty_{j,\mu} & = -\frac{\lambda^{-1-\frac{1}{\nn_j+1}+\frac{2}{\deg}}}{\nn_j+1} \cdot e^{2\pi\I\mu\left(-1-\frac{1}{\nn_j+1}+\frac{2}{\deg}\right)}, & j=1,\dots,\mm, \ \mu = 0, \dots , \nn_j ,
\end{align}
where the roots of $\lambda$ are defined using the main branch $\Log\lambda$ of the logarithm. 

\begin{proposition}
For $q^{j,\ln}_0-\bar q^{j,\ln}_0 = \epsilon\left(k_j+\frac{2(\nn_j+1)}{\deg}\right)$, $k_j\in\Z$, $j=1,\dots,\mm$ the one-form $\omega_\infty$ is single-valued in $\lambda$. 
\end{proposition}

\begin{proof}
Let $\gamma_\infty = \gamma_{\dim} \gamma_{\dim-1}\cdots \gamma_1$ be a circle path around $\infty$, namely a large circle oriented in the anti-clockwise direction. Its action by analytic continuation on the coefficients $c^\infty_{i,\mu}$ is given by
\begin{align} \label{cinfmon}
	\gamma_\infty c^\infty_{i,\mu} & = c^\infty_{i,\mu+1}, && i=0,\dots,\mm,\ \mu=0,\dots,\nn_i-1, \\ \notag 
	\gamma_\infty c^\infty_{i,\nn_i} & = c^\infty_{i,0} e^{2\pi\I\frac{2}{\deg} (\nn_i+1)}, && i=0,\dots,\mm. 
\end{align}
	
Note also that 
\begin{align}
	\gamma_\infty \Gamma_\infty^{\frac{2}{\deg} v_{i,\mu},fl} & = \Gamma_\infty^{\frac{2}{\deg} v_{i,\mu+1},fl}, && i=0,\dots,\mm,\ \mu=0,\dots,\nn_i-1, \\ \notag
	\gamma_\infty \Gamma_\infty^{\frac{2}{\deg} v_{0,\nn_0},fl}  & = \prod_{j=1}^{\mm} \Gamma_\infty^{2w_j} \Gamma_\infty^{\frac{2}{\deg} v_{0,0},fl},&& \\ \notag 
	\gamma_\infty
\Gamma_\infty^{\frac2\deg v_{j,\nn_j},fl} & = \Gamma_\infty^{-2w_j} \Gamma_\infty^{\frac{2}{\deg} v_{j,0},fl}, && j=1,\dots,\mm.
\end{align}
Observe that for $j=1,\dots,\mm$ we have that 
$\hat{\cf}_{2w_j, \infty} =\frac{2\pi \I}{\epsilon}  \sum_{l\geq 0} \frac{\lambda^l}{l!} q^{j,\ln}_l $
therefore, by the definition of $\cN_\infty$
\begin{equation} \label{eq: N-infinity-commutation-with-Gamma-w-fl}
\cN_\infty  \Gamma_\infty^{2w_j} = e^{\frac{2\pi \I}{\epsilon} q^{j,\ln}_0} \cN_\infty.
\end{equation}
It follows immediately that $\gamma_\infty \omega_\infty = \omega_\infty$  for $q^{j,\ln}_0-\bar q^{j,\ln}_0 = \epsilon(k_j+\frac{2(\nn_j+1)}{\deg})$, $k_j\in\Z$, $j=1,\dots,\mm$.
\end{proof}

When $\omega_\infty$ is expressed in the variables $x^{i,\alpha}_\ell = \frac12 \left( q^{i,\alpha}_\ell + \bar q^{i,\alpha}_\ell  \right)+e^{i,\alpha}\delta^1_\ell$ and $y^{i,\alpha}_\ell = \frac12 \left( q^{i,\alpha}_\ell - \bar q^{i,\alpha}_\ell  \right)$ for $(i,\alpha)\in \mathsf{Ind}$ and $\ell \geq0$, the coefficient of each monomial in the variables $y^{i,\alpha}_\ell$ is a Laurent series in $\lambda$. We say that the one-form $\omega_\infty$ is regular at $\lambda \sim \infty$ if the coefficients of the negative powers of $\lambda$ in each monomial in the variables $y^{i,\alpha}_\ell$ vanish. 

\begin{theorem} 
The descendant potential $\cD$ satisfies the descendant Hirota bilinear equations, namely for $q^{j,\ln}_0-\bar q^{j,\ln}_0 = \epsilon(k_j+\frac{2(\nn_j+1)}{\deg})$, $k_j\in\Z$, $j=1,\dots,\mm$ the one-form $\omega_\infty$ is regular at $\lambda \sim \infty$.
\end{theorem}

\begin{proof}  
Let us prove that 
\begin{align} \label{eq: proof theorem desc key identity}
&
\left(\hat{S} \otimes \hat{S}\right) \left( c^\infty_{i,\mu} 	
\left(\prod_{k=1}^{i-1}  e^{2\pi\I  \frac{\nn_k+1}{\deg}} \Gamma_\infty^{-w_k} \otimes \Gamma_{\infty}^{w_k} \right)
 \Gamma_\infty^{\frac{2}{\deg} v_{i,\mu},fl}\otimes \Gamma_\infty^{-\frac{2}{\deg} v_{i,\mu},fl} \right) \left(\hat{S}^{-1} \otimes \hat{S}^{-1} \right) 
 \\ \notag & 
 = F_0\left( \Gamma^{-u}\otimes \Gamma^{u} \right) \cdot c_{i,\mu} \left(
 \Gamma^{\frac{2}{\deg} v_{i,\mu}}\otimes \Gamma^{-\frac{2}{\deg} v_{i,\mu}} \right)
\end{align}
for some invertible constant $F_0$ defined below. Indeed,
by Lemma~\ref{lem: f infinity in terms of f infinity formal} we see that 
\begin{align}
    \prod_{k=1}^{i-1}  \Gamma_\infty^{-w_k} 
 \Gamma_\infty^{\frac{2}{\deg} v_{i,\mu},fl} =  \Gamma_\infty^{-u} \Gamma_\infty^{\frac{2}{\deg} v_{i,\mu}},
\end{align}
thus, by Proposition~\ref{Sconj}, we have
\begin{align}
&
\left(\hat{S} \otimes \hat{S}\right) \left( c^\infty_{i,\mu} 	
\left(\prod_{k=1}^{i-1}  e^{2\pi\I  \frac{\nn_k+1}{\deg}} \Gamma_\infty^{-w_k} \otimes \Gamma_{\infty}^{w_k} \right)
 \Gamma_\infty^{\frac{2}{\deg} v_{i,\mu},fl}\otimes \Gamma_\infty^{-\frac{2}{\deg} v_{i,\mu},fl} \right) \left(\hat{S}^{-1} \otimes \hat{S}^{-1} \right) 
 \\ \notag & 
 = \tilde F_{i,\mu}(t,\lambda)\, c_{i,\mu}^\infty 
\left(\prod_{k=1}^{i-1}  e^{2\pi\I  \frac{\nn_k+1}{\deg}} \right) \left( \Gamma^{-u}\otimes \Gamma^{u} \right) \cdot  \left(
 \Gamma^{\frac{2}{\deg} v_{i,\mu}}\otimes \Gamma^{-\frac{2}{\deg} v_{i,\mu}} \right)
\end{align}

By Proposition~\ref{Sconj} the logarithm of the coefficient on the right-hand side is given by
\begin{align} \label{eq: Proof Desc Coeff 0}
\log \tilde F_{0,\mu} + \log c_{0,\mu}^\infty= & -\log(\nn_0+1) + \big(-1-\tfrac{1}{\nn_0+1} + \tfrac{2}{\deg}\big) (\Log\lambda + 2\pi\I \mu)
+ C_{\frac{2}{\deg} v_{0,\mu}, \frac{2}{\deg} v_{0,\mu}} 
\\ \notag & +\int_\lambda^\infty ( \cW_{\frac{2}{\deg} v_{0,\mu}, \frac{2}{\deg} v_{0,\mu}} - \cW_{\frac{2}{\deg} v_{0,\mu},\frac{2}{\deg} v_{0,\mu}}^\infty ) d\rho 
\end{align}
for $i=0$ and for $j=1,\dots,\mm$ we have 
\begin{align} \label{eq: Proof Desc Coeff j}
	\log \tilde F_{j,\mu} + \log c_{j,\mu}^\infty= & -\log(-(\nn_j+1)) + \big(-1-\tfrac{1}{\nn_j+1} + \tfrac{2}{\deg}\big) (\Log\lambda + 2\pi\I \mu)
	\\ \notag & + C_{\frac{2}{\deg} v_{j,\mu}, \frac{2}{\deg} v_{j,\mu}} 
	 +\int_\lambda^\infty ( \cW_{\frac{2}{\deg} v_{j,\mu}, \frac{2}{\deg} v_{j,\mu}} - \cW_{\frac{2}{\deg} v_{j,\mu},\frac{2}{\deg} v_{j,\mu}}^\infty ) d\rho.
\end{align}
  
Several remarks are in order. First, let $\Phi(p)$ be the primitive function of $\big(\tilde I, \tilde I \big) d\lambda$ introduced in Equation \eqref{eq:proofLemmacoeff-cW}, that is,
\begin{align}
	\Phi(p) \coloneqq \log(\partial_p\lambda) + \frac2\deg \sum_{k=1}^\mm (\nn_k+1) \log({p-t^{k,\uno}}),
\end{align} 
where the branches of the logarithms $\log({p-t^{k,\uno}})$ are chosen in the $p$-plane according to the calibration in Section~\ref{sec: Calibration} and the choice of the branch of $\log(\partial_p\lambda)$ follows the path defining $c_{i,\mu}$. Note that the expansion of $\Phi(p_{i,\mu}(\lambda))$ for $\lambda\to \infty $ is given by
\begin{align}
	\Phi(p_{0,\mu}(\lambda)) & \sim \log(\nn_0+1) + \big(1+\tfrac{1}{\nn_0+1} - \tfrac{2}{\deg}\big) \big(\Log\lambda + 2\pi\I \mu\big) + O(\lambda^{-\frac 1{\nn_0+1}}), \\ \notag 
	\Phi(p_{j,\mu}(\lambda)) & \sim \log(-(\nn_j+1)) +\big(1+\tfrac{1}{\nn_j+1} - \tfrac{2}{\deg}\big) \big(\Log\lambda + 2\pi\I \mu\big) 
    		\\ \notag & \quad 
    +\big( \tfrac{2(\nn_j+1)}{\deg} -1 \big) \log \hat{c}_j + 
	\tfrac{2}{\deg} \sum\nolimits_{k\not=j} (\nn_k+1) \log(t^{j,\uno}-t^{k,\uno})
		\\ \notag & \quad 
	 + O(\lambda^{-\frac 1{\nn_j+1}}),&  j=1,\dots,\mm.
\end{align}
Moreover, Equations~\eqref{eq: I-0-infty-0} and~\eqref{eq: I-0-infty-j} imply that
\begin{align}
	\cW_{\frac{2}{\deg} v_{i,\mu},\frac{2}{\deg} v_{i,\mu}}^\infty (\rho) &  = \big(1+\tfrac{1}{\nn_i+1} - \tfrac{2}{\deg}\big) \frac{1}{\rho}, & i=0,\dots,\mm.
\end{align}
Thus 
\begin{align}
\int_\lambda^\infty ( \cW_{\frac{2}{\deg} v_{0,\mu}, \frac{2}{\deg} v_{0,\mu}} - \cW_{\frac{2}{\deg} v_{0,\mu},\frac{2}{\deg} v_{0,\mu}}^\infty ) d\rho 
& = -\Phi(p_{0,\mu}(\lambda)) + \log(\nn_0+1)
\\ \notag & \quad  + \big(1+\tfrac{1}{\nn_0+1} - \tfrac{2}{\deg}\big) \big(\Log\lambda + 2\pi\I \mu\big) 
\end{align}
and for $j=1,\dots,\mm$
\begin{align}
	\int_\lambda^\infty ( \cW_{\frac{2}{\deg} v_{j,\mu}, \frac{2}{\deg} v_{j,\mu}} - \cW_{\frac{2}{\deg} v_{j,\mu},\frac{2}{\deg} v_{j,\mu}}^\infty ) d\rho 
    & = -\Phi(p_{j,\mu}(\lambda)) + \log(-(\nn_j+1))
    \\ \notag & \quad +\big(1+\tfrac{1}{\nn_j+1} - \tfrac{2}{\deg}\big) \big(\Log\lambda + 2\pi\I \mu\big)
    \\ \notag & \quad 
    +\big( \tfrac{2(\nn_j+1)}{\deg} -1 \big) \log \hat{c}_j
    \\ \notag & \quad 
    + \tfrac{2}{\deg} \sum\nolimits_{k\not=j} (\nn_k+1) \log(t^{j,\uno}-t^{k,\uno}).
\end{align}
Since $\log c_{i,\mu} = \Phi(p_{0,0}(\lambda_0)) - \Phi(p_{i,\mu}(\lambda))$ for all $i=0,\dots,\mm$, $\mu = 0,\dots,\nn_i$, we can replace $- \Phi(p_{i,\mu}(\lambda))$ by $\log c_{i,\mu} - \Phi(p_{0,0}(\lambda_0))$ in both expressions. 

Second, notice that $C_{\frac{2}{\deg} v_{j,\mu}, \frac{2}{\deg} v_{j,\mu}}$, which has to be computed according to Equation~\eqref{eq: Definition of C constants}, does not depend on $\mu$. Moreover, we have
\begin{align}
    C_{\frac{2}{\deg} v_{j,\mu}, \frac{2}{\deg} v_{j,\mu}} - 
    C_{\frac{2}{\deg} v_{0,0}, \frac{2}{\deg} v_{0,0}} & = S^{j,\uno}_{1; j,\ln} - \tfrac{2}{\deg} \sum_{k=1}^{\mm} (\nn_k+1) S^{j,\uno}_{1; k,\ln} 
    \\ \notag &
    = 
    -\big( \tfrac{2(\nn_j+1)}{\deg} -1 \big) \log \hat{c}_j
    - \tfrac{2}{\deg} \sum_{k<j} (\nn_k+1) \log(t^{k,\uno} - t^{j,\uno}) 
    \\ \notag & \quad 
    - \tfrac{2}{\deg}\sum_{k>j}  (\nn_k+1) \log(t^{j,\uno} - t^{k,\uno}).
\end{align}

Thus~\eqref{eq: Proof Desc Coeff 0} can be represented as 
$\log \tilde F_{0,\mu} + \log c_{0,\mu}^\infty = \log c_{0,\mu} + \log F_0$, where 
\begin{align}
    \log F_0 \coloneqq C_{\frac{2}{\deg} v_{0,0}, \frac{2}{\deg} v_{0,0}} -  \Phi(p_{0,0}(\lambda_0)), 
\end{align}
and~\eqref{eq: Proof Desc Coeff j} can be represented as 
$\log \tilde F_{j,\mu} + \log c_{j,\mu}^\infty = \log c_{j,\mu} + \log F_j$, where
\begin{align}
    \log F_j \coloneqq \log F_0 - \tfrac{2 \pi \I}{\deg} \sum_{k<j} (\nn_k+1).
\end{align}
With the extra factor coming from $\prod_{k=1}^{i-1}  e^{2\pi\I  \frac{\nn_k+1}{\deg}}$, we conclude that for any $i=0,\dots,\mm$ the resulting scalar factor is equal to $F_0$. This proves Equation~\eqref{eq: proof theorem desc key identity}.

Now notice that repeating \emph{mutatis mutandis} the proof of~\cite[Lemma 39]{Carlet2021Higher}, we identify  
as asymptotic series for $\lambda\sim\infty$
\begin{align}
 \cN_\infty \hat{S}^{-1}=Q\,O\,\prod_{j=1}^\mm\cN_j,   
\end{align}
where $Q$ is
the exponential of a linear combination of the terms
$\epsilon^{-2}q^{i,\mu}_k q^{j,\nu}_\ell$ with coefficients
polynomial in $\lambda$, and $O$ is the exponential of a linear vector field
in the $q^{i,\mu}_\ell$ with $\lambda$-independent coefficients that doesn't
contain any derivative $\partial_{q^{j,\ln}_0}$. Recall also that $\cD (t) = C \hat{S}^{-1} \cA(q)$. 

Combining these observations and Equation~\eqref{eq: proof theorem desc key identity}, we see that as asymptotic series for $\lambda\sim\infty$ we have 
\begin{align}
    \omega_\infty = C^2 F_0 \left( Q\otimes Q\right)\left( O\otimes O\right) \Big( \prod_{j=1}^\mm \cN_j \otimes \cN_j\Big)\left( \Gamma^{-u}\otimes \Gamma^{u} \right) \Big( \prod_{j=1}^\mm \cN_j \otimes \cN_j\Big)^{-1} \omega
\end{align}
Notice that the factor
\begin{align}
    & C^2 F_0 \left( Q\otimes Q\right)\left( O\otimes O\right) \Big( \prod_{j=1}^\mm \cN_j \otimes \cN_j\Big)\left( \Gamma^{-u}\otimes \Gamma^{u} \right) \Big( \prod_{j=1}^\mm \cN_j \otimes \cN_j\Big)^{-1} 
    \\ \notag & 
    =  C^2 F_0
\exp\bigg(
-\pi\I\cdot  \tfrac{1}{\deg}
\sum_{1\le j<k\le\mm}(\nn_k+1)
\Big(\tfrac{q_0^{j,\ln}}\epsilon-\tfrac{\bar q_0^{j,\ln}}\epsilon\Big)
\bigg)
(Q\otimes Q)(O\otimes O)
\end{align}
is an invertible operator such that itself and its inverse preserve regularity in $\lambda$ and do not contain derivatives with respect to $q_0^{j,\ln}$ and $\bar q_0^{j,\ln}$. 
Thus $\omega_\infty$ is regular at infinity if and only if this property holds for the asymptotic expansion of $\omega$, which holds by Theorem~\ref{thm: ancestor Hirota}.
\end{proof}

\subsection{Explicit form of the descendant Hirota bilinear equations}

In this section we use the formulas for $\cf^{fl}_{\frac 2\deg v_{i,\mu},\infty}$ computed above, see Equations~\eqref{eq: fl periods for vertex operators, part 0} and~\eqref{eq: fl periods for vertex operators, part j not 0}, as well as the quantization rules, in order to rewrite the descendant Hirota bilinear equations more explicitly. 

\begin{corollary} \label{cor:explicitform} 
For any $k_1,\dots,k_\mm\in\Z$
and for any $n\geq 0$ the descendant potential $\cD$ satisfies the following equations:
	\begin{align} \label{Hirota}
		& 0 = \res_{\lambda = \infty} \lambda^{n-1} d\lambda \times 
		\\ \notag 
		&  \Bigg[ 
		- \sum_{j=1}^\mm (-1)^{k_1+\cdots+k_{j-1}} \sum_{\mu=0}^{\nn_j} 
		\frac{\lambda^{-\frac{k_j+1}{\nn_j+1}}}{\nn_j+1}
		\exp\Bigg( 
		-\frac 1\epsilon \sum_{\alpha=1}^{\nn_j} \sum_{\ell=0}^\infty
		\frac{\lambda^{-\frac{\alpha}{\nn_j+1}+\ell+1}}
		{(\nn_j+1)\left(\frac{\nn_j+1-\alpha}{\nn_j+1}\right)_{(\ell+1)}} 
		(q^{j,\alpha}_\ell - \bar q^{j,\alpha}_\ell )
		\\ \notag &	\qquad 
		+ \frac 1\epsilon \sum_{i=1}^\mm \sum_{\ell=0}^\infty 
		\Big( \frac{\nn_i+1}{\deg}-\delta^i_j \Big)\frac{\lambda^{\ell+1}}{(\ell+1)!} 
		(q^{i,\uno}_\ell - \bar q^{i,\uno}_\ell) 
		+ \frac 1\epsilon\sum_{\ell=1}^\infty \frac{ \ch(\ell)}{\nn_j+1} \frac{\lambda^{\ell}}{\ell!}
		(q^{j,\ln}_\ell-\bar q^{j,\ln}_\ell) \Bigg)\times
		\\ \notag & 
		\cD\Bigg( 	
		\left\{ q^{i,\alpha}_\ell  \right\}_{\substack{ i\not= j \\ \alpha=1,\dots,\nn_i \\\ell\geq 0  }},
		\left\{q^{j,\alpha}_\ell + \epsilon  \left(\frac{\nn_j+1-\alpha}{\nn_j+1}\right)_\ell
		\lambda^{\frac{\alpha}{\nn_j+1}-\ell-1}  \right\}_{\substack{ \alpha=1,\dots,\nn_j \\ \ell\geq 0 }},
		\\ \notag & \qquad 
		\left\{ q^{i,\uno}_\ell + \epsilon \frac{\delta^i_j}{\nn_j+1}\frac{\ell!}{\lambda^{\ell+1}}
		\right\}_{\substack{i=1,\dots,\mm \\ \ell\geq 0}},
		\bigg\{ q^{i,\ln}_0-\epsilon\Big(\frac{\nn_i+1}{\deg}-\delta^i_j\Big)-
		\sum_{\ell\geq 1} \frac{\lambda^{\ell}}{\ell!} q^{i,\ln}_\ell,\ 
		\{ q^{i,\ln}_\ell \}_{\ell\geq 1} \bigg\}_{i=1,\dots,\mm}\Bigg) \times 
		\\ \notag & 
		\cD\Bigg( 	
		\left\{ \bar q^{i,\alpha}_\ell  \right\}_{\substack{ i\not= j \\ \alpha=1,\dots,\nn_i \\ 
				\ell\geq 0  }},
		\left\{ \bar q^{j,\alpha}_\ell - \epsilon  \left(\frac{\nn_j+1-\alpha}{\nn_j+1}\right)_\ell
		\lambda^{\frac{\alpha}{\nn_j+1}-\ell-1}  
		\right\}_{\substack{ \alpha=1,\dots,\nn_j \\ \ell\geq 0 }},
		\\ \notag & \qquad
		\left\{ \bar q^{i,\uno}_\ell - \epsilon \frac{\delta^i_j}{\nn_j+1}\frac{\ell!}{\lambda^{\ell+1}}
		\right\}_{\substack{i=1,\dots,\mm \\ \ell\geq 0}},
		\bigg\{ \bar q^{i,\ln}_0+\epsilon\Big(\frac{\nn_i+1}{\deg}-\delta^i_j\Big)-\sum_{\ell\geq 1}
		\frac{\lambda^{\ell}}{\ell!}\bar q^{i,\ln}_\ell,\ 
		\{ \bar q^{i,\ln}_\ell \}_{\ell\geq 1} \bigg\}_{i=1,\dots,\mm}\Bigg)
		\\ \notag & 
		+\sum_{\mu=0}^{\nn_0} 	
		\frac{ \lambda^{\frac{k_1+\cdots+k_\mm+1}{\nn_0+1}}}{\nn_0+1}  
		\exp\Bigg( 
		\frac 1\epsilon \sum_{\alpha=1}^{\nn_0} \sum_{\ell=0}^\infty  \frac{\lambda^{-\frac{\alpha}{\nn_0+1}+\ell+1}}{(
			\nn_0+1)\left(\frac{\nn_0+1-\alpha}{\nn_0+1}\right)_{(\ell+1)}} 
		(q^{0,\alpha}_\ell - \bar q^{0,\alpha}_\ell )
		\\ \notag & \qquad  
		+ \frac 1\epsilon \sum_{j=1}^\mm \sum_{\ell=0}^\infty \frac{\nn_j+1}{\deg}
		\frac{\lambda^{\ell+1}}{(\ell+1)!} (q^{j,\uno}_\ell - \bar q^{j,\uno}_\ell) 
		- \frac 1\epsilon \sum_{j=1}^\mm \sum_{\ell=1}^\infty \frac{ \ch(\ell)}{\nn_0+1}
		\frac{\lambda^{\ell}}{\ell!}  (q^{j,\ln}_\ell-\bar q^{j,\ln}_\ell) \Bigg) \times
		\\ \notag & 
		\cD\Bigg(
		\left\{ q^{0,\alpha}_\ell - \epsilon  \left(\frac{\nn_0+1-\alpha}{\nn_0+1}\right)_\ell
		\lambda^{\frac{\alpha}{\nn_0+1}-\ell-1}  
		\right\}_{\substack{ \alpha=1,\dots,\nn_0 \\ \ell\geq 0 }},
		\left\{ q^{j,\alpha}_\ell \right\}_{\substack{ j=1,\dots,\mm \\ \alpha=1,\dots,\nn_j \\ 
				\ell\geq 0 }},
		\\ \notag & \qquad  
		\left\{ q^{j,\uno}_\ell - \epsilon \frac{1}{\nn_0+1}\frac{\ell!}{\lambda^{\ell+1}}
		\right\}_{\substack{j=1,\dots,\mm \\ \ell\geq 0}},
		\bigg\{ q^{j,\ln}_0-\epsilon\frac{\nn_j+1}{\deg}-
		\sum_{\ell\geq 1} \frac{\lambda^{\ell}}{\ell!}q^{j,\ln}_\ell,\ 
		\{q^{j,\ln}_\ell\}_{\ell\geq 1} \bigg\}_{j=1,\dots,\mm}\Bigg) \times 
		\\ \notag & 
		\cD\Bigg(
		\left\{ \bar q^{0,\alpha}_\ell + \epsilon  \left( \frac{\nn_0+1-\alpha}{\nn_0+1} \right)_\ell
		\lambda^{\frac{\alpha}{\nn_0+1}-\ell-1}  
		\right\}_{\substack{ \alpha=1,\dots,\nn_0 \\ \ell\geq 0 }},
		\left\{ \bar q^{j,\alpha}_\ell  \right\}_{\substack{ j=1,\dots,\mm \\ \alpha=1,\dots,\nn_j \\ 
				\ell\geq 0 }},
		\\ \notag &  \qquad 
		\left\{ \bar q^{j,\uno}_\ell + \epsilon \frac{1}{\nn_0+1}\frac{\ell!}{\lambda^{\ell+1}}
		\right\}_{\substack{j=1,\dots,\mm \\ \ell\geq 0}},
		\bigg\{ \bar q^{j,\ln}_0 + \epsilon\frac{\nn_j+1}{\deg}-
		\sum_{\ell\geq 1} \frac{\lambda^{\ell}}{\ell!}\bar q^{j,\ln}_\ell,\ 
		\{\bar q^{j,\ln}_\ell\}_{\ell\geq 1} \bigg\}_{j=1,\dots,\mm} \Bigg) 
		\Bigg],
	\end{align}
	where we substitute $q^{j,\ln}_0-\bar q^{j,\ln}_0 = \epsilon (k_j+\frac {2(\nn_j+1)}\deg)$,  $j=1,\dots,\mm$.
\end{corollary}
\begin{remark} In these Hirota equations and in all their reformulations throughout the rest of the paper, $\res_{\lambda=\infty}f(\lambda)\,d\lambda$ denotes the coefficient of $\lambda^{-1}$ in $f(\lambda)$. \end{remark}
\begin{proof} 
The proof repeats \emph{mutatis mutandis} the proofs of~\cite[Proposition 40]{Carlet2021Higher} and~\cite[Corollary 23]{Carlet2023Enumeration}. The idea is to commute the operator $\cN_\infty \otimes \cN_\infty$ with the vertex operators appearing in $\omega_\infty$, as defined in the previous section. 
One essentially new feature here is that we need to monitor the signs that occur when it commutes with 
\begin{align}
     \prod_{i=1}^{j-1}  e^{2\pi\I  \frac{\nn_i+1}{\deg}} \Gamma_\infty^{-w_i} \otimes \Gamma_{\infty}^{w_i}.
\end{align}
Equation~\eqref{eq: N-infinity-commutation-with-Gamma-w-fl} implies that
\begin{align}
    (\cN_\infty\otimes \cN_\infty)
	\left(\prod_{i=1}^{j-1}  e^{2\pi\I  \frac{\nn_i+1}{\deg}} \Gamma_\infty^{-w_i} \otimes \Gamma_{\infty}^{w_i} \right) & = 
    \left( \prod_{i=1}^{j-1}  e^{2\pi\I  \frac{\nn_i+1}{\deg} -\frac{\pi \I}{\epsilon} q^{i,\ln}_0+\frac{\pi \I}{\epsilon} \bar q^{i,\ln}_0} \right)
    (\cN_\infty\otimes \cN_\infty)
    \\ \notag & = \left(\prod_{i=1}^{j-1}  e^{-\pi\I k_i} \right)
    (\cN_\infty\otimes \cN_\infty)
\end{align}
when $q^{j,\ln}_0-\bar q^{j,\ln}_0 = \epsilon (k_j+\frac {2(\nn_j+1)}\deg)$, and therefore gives the signs $(-1)^{k_1+\cdots+k_{j-1}}$ appearing in~\eqref{Hirota}.

Notice that in the above presentation of the Hirota equations we have omitted the common factor 
\begin{align}
\exp\Bigg(
\frac{\pi\I}{\epsilon\deg}
\sum_{j=1}^{\mm}(\nn_j-\nn_0)
\big(q_0^{j,\ln}-\bar q_0^{j,\ln}\big)
\Bigg)  
\end{align}
since, for $q^{j,\ln}_0-\bar q^{j,\ln}_0 = \epsilon (k_j+\frac {2(\nn_j+1)}\deg)$,  $j=1,\dots,\mm$, it is clearly constant and non-vanishing. 
\end{proof}

Equation~\eqref{Hirota} can be simplified if we substitute
\begin{align} \label{3.16}
	q^{0,\alpha}_\ell & = - {(\nn_0+1) \left(\tfrac{\nn_0+1-\alpha}{\nn_0+1}\right)_{(\ell+1)}}  s^{0,\alpha}_\ell & 
	\bar q^{0,\alpha}_\ell & = - {(\nn_0+1) \left(\tfrac{\nn_0+1-\alpha}{\nn_0+1}\right)_{(\ell+1)}}  \bar s^{0,\alpha}_\ell 
\end{align}
for $\alpha = 1,\dots,\nn_0$,
\begin{align} \label{3.16-bis}
	q^{j,\alpha}_\ell & = {(\nn_j+1) \left(\tfrac{\nn_j+1-\alpha}{\nn_j+1}\right)_{(\ell+1)}}  s^{j,\alpha}_\ell &
	\bar q^{j,\alpha}_\ell & = {(\nn_j+1) \left(\tfrac{\nn_j+1-\alpha}{\nn_j+1}\right)_{(\ell+1)}}  \bar s^{j,\alpha}_\ell \\ \notag  
	q^{j,\uno}_\ell & = (\ell+1)!({s^{j,0}_\ell - s^{0,0}_\ell}) &
	\bar q^{j,\uno}_\ell & = (\ell+1)! (\bar s^{j,0}_\ell - \bar s^{0,0}_\ell) \\ \notag 
	q^{j,\ln}_\ell & = s^{j,\ln}_\ell + \delta_{\ell,0}\tfrac{\epsilon(\nn_j+1)}{\deg} &
	\bar q^{j,\ln}_\ell & = \bar s^{j,\ln}_\ell - \delta_{\ell,0}\tfrac{\epsilon(\nn_j+1)}{\deg} 
\end{align}
for $j=1,\dots,\mm$, $\alpha=1,\dots,\nn_j$,
and multiply the expression under the residue by the following common factor:
\begin{align}
	& \exp\left( -\frac 1\epsilon \sum_{i=0}^\mm \sum_{\ell=0}^\infty \frac{\nn_i+1}{\deg}
	\lambda^{\ell+1} (s^{i,0}_\ell - \bar s^{i,0}_\ell)  \right).
\end{align}

We obtain the following equivalent form of the Hirota bilinear equations: 
\begin{align} \label{Hirota-1}
	& 0 = \res_{\lambda = \infty} \lambda^{n-1} d\lambda \times 
	\\ \notag 
	&  \Bigg[ 
	- \sum_{j=1}^\mm (-1)^{k_1+\cdots+k_{j-1}} \sum_{\mu=0}^{\nn_j} 
	\frac{\lambda^{-\frac{k_j+1}{\nn_j+1}}}{\nn_j+1}
	\exp\Bigg( 
	-\frac 1\epsilon \sum_{\alpha=0}^{\nn_j} \sum_{\ell=0}^\infty
	{\lambda^{-\frac{\alpha}{\nn_j+1}+\ell+1}}
	(s^{j,\alpha}_\ell - \bar s^{j,\alpha}_\ell )
	\\ \notag &	\qquad 
	+ \frac 1\epsilon\sum_{\ell=1}^\infty \frac{ \ch(\ell)}{\nn_j+1} \frac{\lambda^{\ell}}{\ell!}
	(s^{j,\ln}_\ell-\bar s^{j,\ln}_\ell) \Bigg)\times
	\\ \notag & 
	{\cD}\Bigg( 	
	\left\{ s^{i,\alpha}_\ell  \right\}_{\substack{ i\not= j \\ \alpha=0,\dots,\nn_i \\\ell\geq 0  }},
	\left\{s^{j,\alpha}_\ell + \epsilon 
	\frac{\lambda^{\frac{\alpha}{\nn_j+1}-\ell-1}}{(\nn_j+1)(\ell+1)-\alpha}  \right\}_{\substack{ \alpha=0,\dots,\nn_j \\ \ell\geq 0 }},
	\\ \notag & \qquad 
	\bigg\{ s^{i,\ln}_0+\epsilon \delta^i_j-
	\sum_{\ell\geq 1} \frac{\lambda^{\ell}}{\ell!} s^{i,\ln}_\ell,\ 
	\{ s^{i,\ln}_\ell \}_{\ell\geq 1} \bigg\}_{i=1,\dots,\mm}\Bigg) \times 
	\\ \notag & 
	{\cD}\Bigg( 	
	\left\{ \bar s^{i,\alpha}_\ell  \right\}_{\substack{ i\not= j \\ \alpha=0,\dots,\nn_i \\ 
			\ell\geq 0  }},
	\left\{ \bar s^{j,\alpha}_\ell 
	- \epsilon \frac{\lambda^{\frac{\alpha}{\nn_j+1}-\ell-1}}{(\nn_j+1)(\ell+1)-\alpha} 
	\right\}_{\substack{ \alpha=0,\dots,\nn_j \\ \ell\geq 0 }},
	\\ \notag & \qquad
	\bigg\{ \bar s^{i,\ln}_0-\epsilon \delta^i_j-\sum_{\ell\geq 1}
	\frac{\lambda^{\ell}}{\ell!}\bar s^{i,\ln}_\ell,\ 
	\{ \bar s^{i,\ln}_\ell \}_{\ell\geq 1} \bigg\}_{i=1,\dots,\mm}\Bigg)
	\\ \notag & 
	+\sum_{\mu=0}^{\nn_0} 	
	\frac{ \lambda^{\frac{k_1+\cdots+k_\mm+1}{\nn_0+1}}}{\nn_0+1}  
	\exp\Bigg( 
	-\frac 1\epsilon \sum_{\alpha=0}^{\nn_0} \sum_{\ell=0}^\infty
	\lambda^{-\frac{\alpha}{\nn_0+1}+\ell+1}
	(s^{0,\alpha}_\ell - \bar s^{0,\alpha}_\ell )
	\\ \notag & \qquad  
	- \frac 1\epsilon \sum_{j=1}^\mm \sum_{\ell=1}^\infty \frac{ \ch(\ell)}{\nn_0+1}
	\frac{\lambda^{\ell}}{\ell!}  (s^{j,\ln}_\ell-\bar s^{j,\ln}_\ell) \Bigg) \times
	\\ \notag & 
	{\cD}\Bigg(
	\left\{ s^{0,\alpha}_\ell + \epsilon  
	\frac{\lambda^{\frac{\alpha}{\nn_0+1}-\ell-1}}{(\nn_0+1)(\ell+1) - \alpha}
	\right\}_{\substack{ \alpha=0,\dots,\nn_0 \\ \ell\geq 0 }},
	\left\{ s^{j,\alpha}_\ell \right\}_{\substack{ j=1,\dots,\mm \\ \alpha=0,\dots,\nn_j \\ 
			\ell\geq 0 }},
	\\ \notag & \qquad  
	\bigg\{ s^{j,\ln}_0 - \sum_{\ell\geq 1} \frac{\lambda^{\ell}}{\ell!}s^{j,\ln}_\ell,\ 
	\{s^{j,\ln}_\ell\}_{\ell\geq 1} \bigg\}_{j=1,\dots,\mm}\Bigg) \times 
	\\ \notag & 
	{\cD}\Bigg(
	\left\{ \bar s^{0,\alpha}_\ell - \epsilon  
	\frac{\lambda^{\frac{\alpha}{\nn_0+1}-\ell-1}}{(\nn_0+1)(\ell+1) - \alpha}
	\right\}_{\substack{ \alpha=0,\dots,\nn_0 \\ \ell\geq 0 }},
	\left\{ \bar s^{j,\alpha}_\ell  \right\}_{\substack{ j=1,\dots,\mm \\ \alpha=0,\dots,\nn_j \\ 
			\ell\geq 0 }},
	\\ \notag &  \qquad 
	\bigg\{ \bar s^{j,\ln}_0 - \sum_{\ell\geq 1} \frac{\lambda^{\ell}}{\ell!}\bar s^{j,\ln}_\ell,\ 
	\{\bar s^{j,\ln}_\ell\}_{\ell\geq 1} \bigg\}_{j=1,\dots,\mm} \Bigg) 
	\Bigg],
\end{align}
where $s^{j,\ln}_0-\bar s^{j,\ln}_0 = \epsilon k_j$, $j=1,\dots,\mm$. 

Notice that here, abusing notation, we use the same symbol $\cD$ to denote the total descendant potential after the substitution given above, which is obviously a different function of these new variables. Similar abuses of notation will be used below without further warning and propagated to the next section. 

At this point, it is convenient to revert to the previous notation by setting the variables back to $q^{i,\alpha}_\ell\coloneqq s^{i,\alpha}_\ell$.
Similarly to what was done in~\cite{Carlet2021Higher,Carlet2023Enumeration}, we can then use a trick, which goes back to~\cite{Milanov-ETH}, which consists in 
changing $q^{j,\ln}_0$ to $q^{j,\ln}_0+x_j$ 
and $\bar q^{j,\ln}_0$ to $\bar q^{j,\ln}_0+x_j$,
and in multiplying the expression under the residue on the left by the operator
$\exp\left( \sum_{i=1}^\mm \sum_{\ell=1}^\infty\frac{\lambda^\ell}{\ell!} q_{\ell}^{i,\ln} \partial_{x_i} \right)$ and on the right by $\exp\left(- \sum_{i=1}^\mm \sum_{\ell=1}^\infty\frac{\lambda^\ell}{\ell!} \bar q_{\ell}^{i,\ln} \partial_{x_i} \right)$.
This turns the previous equation into the following equivalent
$\{ \partial_{x_j}\}_{j=1,\ldots,\mm}$-valued Hirota bilinear equation: 
\begin{align} \label{Hirota-1x}
	& 0 = \res_{\lambda = \infty} \lambda^{n-1} d\lambda \times
	\\ \notag & 
	\Bigg[ 
	- \sum_{j=1}^\mm  (-1)^{k_1+\cdots+k_{j-1}} \sum_{\mu=0}^{\nn_j} 
	\frac{\lambda^{-\frac{k_j+1}{\nn_j+1}}}{\nn_j+1}\
	\cD\Bigg( 	
	\left\{ q^{i,\alpha}_\ell  \right\}_{\substack{ i\not= j \\ \alpha=0,\dots,\nn_i \\\ell\geq 0  }},
	\left\{q^{j,\alpha}_\ell + \epsilon 
	\frac{\lambda^{\frac{\alpha}{\nn_j+1}-\ell-1}}{(\nn_j+1)(\ell+1)-\alpha}  \right\}_{\substack{ \alpha=0,\dots,\nn_j \\ \ell\geq 0 }},
	\\ \notag & \qquad 
	\bigg\{ q^{i,\ln}_0+x_i+
	\epsilon \delta^i_j,\ 
	\{ q^{i,\ln}_\ell \}_{\ell\geq 1} \bigg\}_{i=1,\dots,\mm}\Bigg) \times 
	\\ \notag &		
	\exp\Bigg( 
	-\frac 1\epsilon \sum_{\alpha=0}^{\nn_j} \sum_{\ell=0}^\infty
	{\lambda^{-\frac{\alpha}{\nn_j+1}+\ell+1}}
	(q^{j,\alpha}_\ell - \bar q^{j,\alpha}_\ell )
	+ \frac 1\epsilon\sum_{i=1}^\mm\sum_{\ell=1}^\infty 
	\left(\delta^i_{j}\frac{ \ch(\ell)}{\nn_j+1} +\epsilon\partial_{x_i}\right)\frac{\lambda^{\ell}}{\ell!}
	(q^{i,\ln}_\ell-\bar q^{i ,\ln}_\ell) \Bigg)\times
	\\ \notag & 
	\cD\Bigg( 	
	\left\{ \bar q^{i,\alpha}_\ell  \right\}_{\substack{ i\not= j \\ \alpha=0,\dots,\nn_i \\ 
			\ell\geq 0  }},
	\left\{ \bar q^{j,\alpha}_\ell 
	- \epsilon \frac{\lambda^{\frac{\alpha}{\nn_j+1}-\ell-1}}{(\nn_j+1)(\ell+1)-\alpha} 
	\right\}_{\substack{ \alpha=0,\dots,\nn_j \\ \ell\geq 0 }},
	\\ \notag & \qquad
	\bigg\{ \bar q^{i,\ln}_0+x_i-\epsilon \delta^i_j
	,\ 
	\{ \bar q^{i,\ln}_\ell \}_{\ell\geq 1} \bigg\}_{i=1,\dots,\mm}\Bigg)
	\\ \notag & 
	+\sum_{\mu=0}^{\nn_0} 	
	\frac{ \lambda^{\frac{k_1+\cdots+k_\mm+1}{\nn_0+1}}}{\nn_0+1}  
	\cD\Bigg(
	\left\{ q^{0,\alpha}_\ell + \epsilon  
	\frac{\lambda^{\frac{\alpha}{\nn_0+1}-\ell-1}}{(\nn_0+1)(\ell+1) - \alpha}
	\right\}_{\substack{ \alpha=0,\dots,\nn_0 \\ \ell\geq 0 }},
	\left\{ q^{j,\alpha}_\ell \right\}_{\substack{ j=1,\dots,\mm \\ \alpha=0,\dots,\nn_j \\ 
			\ell\geq 0 }},
	\\ \notag & \qquad  
	\bigg\{ q^{j,\ln}_0 +x_j
	,\ 
	\{q^{j,\ln}_\ell\}_{\ell\geq 1} \bigg\}_{j=1,\dots,\mm}\Bigg) \times 
	\\ \notag & 
	\exp\Bigg( 
	-\frac 1\epsilon \sum_{\alpha=0}^{\nn_0} \sum_{\ell=0}^\infty
	\lambda^{-\frac{\alpha}{\nn_0+1}+\ell+1}
	(q^{0,\alpha}_\ell - \bar q^{0,\alpha}_\ell )
	+\frac 1\epsilon \sum_{j=1}^\mm \sum_{\ell=1}^\infty\left( -\frac{ \ch(\ell)}{\nn_0+1}
	+\epsilon\partial_{x_j}\right)\frac{\lambda^{\ell}}{\ell!} 
	(q^{j,\ln}_\ell-\bar q^{j,\ln}_\ell) \Bigg) \times
	\\ \notag & 
	\cD\Bigg(
	\left\{ \bar q^{0,\alpha}_\ell - \epsilon  
	\frac{\lambda^{\frac{\alpha}{\nn_0+1}-\ell-1}}{(\nn_0+1)(\ell+1) - \alpha}
	\right\}_{\substack{ \alpha=0,\dots,\nn_0 \\ \ell\geq 0 }},
	\left\{ \bar q^{j,\alpha}_\ell  \right\}_{\substack{ j=1,\dots,\mm \\ \alpha=0,\dots,\nn_j \\ 
			\ell\geq 0 }},
	\\ \notag &  \qquad 
	\bigg\{ \bar q^{j,\ln}_0 +x_j 
	,\ 
	\{\bar q^{j,\ln}_\ell\}_{\ell\geq 1} \bigg\}_{j=1,\dots,\mm} \Bigg) 
	\Bigg],
\end{align}
where $q^{j,\ln}_0-\bar q^{j,\ln}_0 = \epsilon k_j$, $j=1,\dots,\mm$.

Recall that here the sum over the index $\mu$ gives an average over the different branches of the root $\lambda^{\frac1{\nn_j+1}}$ which is non-vanishing only for integer powers of $\lambda$, thus ensuring single-valuedness of the formal series. 
Since the operator $\res_{\lambda=\infty} \frac{d\lambda}{\lambda}$ extracts only the constant term in such expansion, we can effectively remove the averaging and 
rescale by
\begin{equation}
	\lambda \to \lambda^{\nn_i+1}
\end{equation}
the terms involving the root $\lambda^{\frac1{\nn_i+1}}$.

To further simplify the form of the Hirota bilinear equations it is convenient to introduce a new change of variables 
\begin{align}
	q^{i,\alpha}_\ell & = - s^i_{\nn_i+1-\alpha+(n_i+1)\ell}, & i=0,\dots,\mm,\ \alpha=0,\dots,\nn_i,\ \ell\geq 0; \\
	q^{j,\ln}_0 & = -s^j_{\ln}, & j = 1, \dots,\mm; \\
	q^{j,\ln}_\ell & = -s^j_{\ln,\ell}, & j = 1, \dots,\mm,\ \ell\geq 1,
\end{align}
and to change all $x_j\to -x_j$. 
The Hirota bilinear equation~\eqref{Hirota-1x} finally turns into
\begin{align} \label{Hirota-2}
	 0 & = \res_{\lambda = \infty} \frac{d\lambda}{\lambda} 
	\Bigg[ - \sum_{j=1}^\mm (-1)^{k_1+\cdots+k_{j-1}} \lambda^{n(\nn_j+1)-(k_j+1)}\times
	\\ \notag & \quad 
	\cD\Bigg( 	
	\left\{ s^{i}_\ell  \right\}_{\substack{ i\not= j \\ \ell\geq 1  }},
	\left\{s^{j}_\ell - \epsilon 
	\frac{\lambda^{-\ell}}{\ell}  \right\}_{ \ell\geq 1 },
	\bigg\{ s^{i}_{\ln}+x_i-\epsilon \delta^i_j
	,\ 
	\{ s^{i}_{\ln,\ell} \}_{\ell\geq 1} \bigg\}_{i=1,\dots,\mm}\Bigg) \times 
	\\ \notag & \quad 
	\exp\Bigg( 
	\frac 1\epsilon \sum_{\ell=1}^\infty \lambda^{\ell} (s^{j}_\ell - \bar s^{j}_\ell )
	+ \frac 1\epsilon\sum_{i=1}^\mm\sum_{\ell=1}^\infty
	\left(-\delta^i_{j} \frac{ \ch(\ell)}{\nn_j+1}+\epsilon\partial_{x_i}\right) \frac{\lambda^{\ell(\nn_j+1)}}{\ell!}
	(s^{i}_{\ln,\ell}-\bar s^{i}_{\ln,\ell}) \Bigg)\times
	\\ \notag & \quad 
	\cD\Bigg( 	
	\left\{ \bar s^{i}_\ell  \right\}_{\substack{ i\not= j \\ \ell\geq 1  }},
	\left\{ \bar s^{j}_\ell + \epsilon \frac{\lambda^{-\ell}}{\ell} \right\}_{\substack{  \ell\geq 1 }},
	\bigg\{ \bar s^{i}_{\ln}+x_i+\epsilon \delta^i_j
	,\ 
	\{ \bar s^{i}_{\ln,\ell} \}_{\ell\geq 1} \bigg\}_{i=1,\dots,\mm}\Bigg)
	\\ \notag & \quad 
	+ \lambda^{n(\nn_0+1)+k_1+\cdots+k_\mm+1} \times \phantom{\Bigg(}
    \\ \notag & \qquad 
	\cD\Bigg(
	\left\{ s^{0}_\ell - \epsilon  \frac{\lambda^{-\ell}}{\ell} \right\}_{\substack{  \ell\geq 1 }},
	\left\{ s^{j}_\ell \right\}_{\substack{ j=1,\dots,\mm \\ \ell\geq 1 }},
	\bigg\{ s^{j}_{\ln}+x_j 
	,\ 
	\{s^{j}_{\ln,\ell} \}_{\ell\geq 1} \bigg\}_{j=1,\dots,\mm}\Bigg) \times 
	\\ \notag & \qquad  
	\exp\Bigg( 
	\frac 1\epsilon  \sum_{\ell=1}^\infty \lambda^{\ell} (s^{0}_\ell - \bar s^{0}_\ell )
	+ \frac 1\epsilon \sum_{j=1}^\mm \sum_{\ell=1}^\infty
	\left(\frac{ \ch(\ell)}{\nn_0+1}+\epsilon\partial_{x_j}\right)
	\frac{\lambda^{\ell(\nn_0+1)}}{\ell!}  (s^{j}_{\ln,\ell}-\bar s^{j}_{\ln,\ell}) \Bigg) \times
	\\ \notag & \qquad 
	\cD\Bigg(
	\left\{ \bar s^{0}_\ell + \epsilon  \frac{\lambda^{-\ell}}{\ell} \right\}_{\substack{  \ell\geq 1 }},
	\left\{ \bar s^{j}_\ell  \right\}_{\substack{ j=1,\dots,\mm \\ \ell\geq 1 }},
	\bigg\{ \bar s^{j}_{\ln} +x_j
	,\ 
	\{\bar s^{j}_{\ln,\ell} \}_{\ell\geq 1} \bigg\}_{j=1,\dots,\mm} \Bigg) 
	\Bigg],
\end{align}
where $\bar s^{j}_{\ln}- s^{j}_{\ln} = \epsilon k_j$, $j=1,\dots,\mm$.

\subsection{A reduction of the \texorpdfstring{$(\mm+1)$}{m+1}-component KP hierarchy}

To obtain the relation with the $(\nn_0+1, \nn_1+1,\ldots, \nn_\mm+1)$-reduced,  $\mm+1$-component KP hierarchy, we introduce the root lattice $R_0$ of $sl_{\mm+1}$, which is a sublattice of $\mathbb Z^{\mm+1}$.
Denote by $\underline \delta_j$,  $j=0 \ldots,\mm$ the generators of $\mathbb Z^{\mm+1}$. 
An element $\underline \kappa=\kappa_0\underline \delta_0+\kappa_1\underline \delta_1+\cdots+\kappa_\mm\underline \delta_\mm$ belongs to the sublattice $R_0$ if $\kappa_0 +\kappa_1 +\cdots  +\kappa_\mm=0$.
We also denote by $R_1$ and $R_{-1}$ the subsets of $\mathbb Z^{\mm+1}$ where the latter sum is equal to $1$ and $-1$, respectively.
We choose an $\underline \alpha\in R_1, \underline \beta\in R_{-1}$ such that $\beta_j-\alpha_j = k_j$, $j=1,\dots,\mm$, $\alpha_0 = 1-\sum_{j=1}^\mm \alpha_j$, $\beta_0 = -1-\sum_{j=1}^\mm \beta_j$. 
We replace in  \eqref{Hirota-2}  $s^{j}_{\ln}$ by $ s^{j}_{\ln}+\epsilon  \alpha_j$ and  $\bar  s^{j}_{\ln}$ by
$  s^{j}_{\ln}+\epsilon \beta_j$, $j=1,\dots,\mm$.
We thus obtain:
\begin{align} \label{Hirota-3x}
	0 & = \res_{\lambda = \infty} {d\lambda}
	\Bigg[    	
	\lambda^{n(\nn_0+1)+ (\alpha_0-\beta_0-2)} \times
	\\ \notag & \quad 
	\cD\Bigg(
	\left\{ s^{0}_\ell - \epsilon  \frac{\lambda^{-\ell}}{\ell} \right\}_{\substack{  \ell\geq 1 }},
	\left\{ s^{j}_\ell \right\}_{\substack{ j=1,\dots,\mm \\ \ell\geq 1 }},
	\bigg\{ s^{j}_{\ln}+x_j +\epsilon  \alpha_j
	,\ 
	\{s^{j}_{\ln,\ell} \}_{\ell\geq 1} \bigg\}_{j=1,\dots,\mm}\Bigg) \times 
	\\ \notag & \quad 
	\exp\Bigg( 
	\frac 1\epsilon  \sum_{\ell=1}^\infty \lambda^{\ell} (s^{0}_\ell - \bar s^{0}_\ell )
	+ \frac 1\epsilon \sum_{j=1}^\mm \sum_{\ell=1}^\infty
	\left(\frac{ \ch(\ell)}{\nn_0+1}+\epsilon\partial_{x_j}\right)
	\frac{\lambda^{\ell(\nn_0+1)}}{\ell!}  (s^{j}_{\ln,\ell}-\bar s^{j}_{\ln,\ell}) \Bigg) \times
	\\ \notag & \quad 
	\cD\Bigg(
	\left\{ \bar s^{0}_\ell + \epsilon  \frac{\lambda^{-\ell}}{\ell} \right\}_{\substack{  \ell\geq 1 }},
	\left\{ \bar s^{j}_\ell  \right\}_{\substack{ j=1,\dots,\mm \\ \ell\geq 1 }},
	\bigg\{  s^{j}_{\ln} +x_j+\epsilon  \beta_j
	,\ 
	\{\bar s^{j}_{\ln,\ell} \}_{\ell\geq 1} \bigg\}_{j=1,\dots,\mm} \Bigg) 
	\\ \notag & \quad 
	- \sum_{j=1}^\mm (-1)^{\beta_1-\alpha_1+\cdots+\beta_{j-1}-\alpha_{j-1}} \lambda^{n(\nn_j+1)+ (\alpha_j-\beta_j-2) } \times
	\\ \notag &  \qquad 
	\cD\Bigg( 	
	\left\{ s^{i}_\ell  \right\}_{\substack{ i\not= j \\ \ell\geq 1  }},
	\left\{s^{j}_\ell - \epsilon 
	\frac{\lambda^{-\ell}}{\ell}  \right\}_{ \ell\geq 1 },
	\bigg\{ s^{i}_{\ln}+x_i-\epsilon\delta^i_j +  \epsilon  \alpha_i
	,\ 
	\{ s^{i}_{\ln,\ell} \}_{\ell\geq 1} \bigg\}_{i=1,\dots,\mm}\Bigg) \times 
	\\ \notag & \qquad 
    \exp\Bigg( \frac 1\epsilon\sum_{\ell=1}^\infty
\lambda^\ell(s^j_\ell-\bar s^j_\ell)
-\frac1\epsilon\sum_{i=1}^\mm\sum_{\ell=1}^\infty
\left(
\frac{\delta_{ij}\ch(\ell)}{\nn_j+1}
-\epsilon\partial_{x_i}
\right)
\frac{\lambda^{\ell(\nn_j+1)}}{\ell!}
(s^i_{\ln,\ell}-\bar s^i_{\ln,\ell}) \Bigg) \times 
    \\ \notag & \qquad 
	\cD\Bigg( 	
	\left\{ \bar s^{i}_\ell  \right\}_{\substack{ i\not= j \\ \ell\geq 1  }},
	\left\{ \bar s^{j}_\ell + \epsilon \frac{\lambda^{-\ell}}{\ell} \right\}_{\substack{  \ell\geq 1 }},
	\bigg\{  s^{i}_{\ln}+x_i+\epsilon \delta^i_j+\epsilon  \beta_i
	,\ 
	\{ \bar s^{i}_{\ln,\ell} \}_{\ell\geq 1} \bigg\}_{i=1,\dots,\mm}\Bigg)
	\Bigg].
\end{align}
Setting all higher logarithmic times in \eqref{Hirota-3x} equal, that is,  $  s^{j}_{\ln,\ell}=\bar s^{j}_{\ln,\ell}$,  we obtain  (cf.~\cite[Equation~(66)]{KvdL2003}):
\begin{theorem} \label{thm:multi-KP}
	The descendant potential $\cD$  satisfies the $(\nn_0+1, \nn_1+1,\ldots, \nn_\mm+1)$-reduced,  $(\mm+1)$-component KP hierarchy~\cite{KvdL2003} and also Krichever-Zabrodin's universal hierarchy \cite{KricheverZabrodin}:
	\begin{align} \label{Hirota-4x}
		 0 & = \res_{\lambda = \infty} {d\lambda}
		\Bigg[    	
		\lambda^{n(\nn_0+1)+\alpha_0-\beta_0-2} \exp\Bigg( 
		\frac 1\epsilon  \sum_{\ell=1}^\infty \lambda^{\ell} (s^{0}_\ell - \bar s^{0}_\ell )
		\Bigg) 
        \times
        \\ \notag & \quad 
		\cD\Bigg(
		\left\{ s^{0}_\ell - \epsilon  \frac{\lambda^{-\ell}}{\ell} \right\}_{\substack{  \ell\geq 1 }},
		\left\{ s^{j}_\ell \right\}_{\substack{ j=1,\dots,\mm \\ \ell\geq 1 }},
		\bigg\{ s^{j}_{\ln}+x_j +\epsilon\alpha_j
		,\ 
		\{s^{j}_{\ln,\ell} \}_{\ell\geq 1} \bigg\}_{j=1,\dots,\mm}\Bigg) \times 
		\\ \notag & \quad 
		\cD\Bigg(
		\left\{ \bar s^{0}_\ell + \epsilon  \frac{\lambda^{-\ell}}{\ell} \right\}_{\substack{  \ell\geq 1 }},
		\left\{ \bar s^{j}_\ell  \right\}_{\substack{ j=1,\dots,\mm \\ \ell\geq 1 }},
		\bigg\{  s^{j}_{\ln} +x_j+\epsilon\beta_j
		,\ 
		\{\bar s^{j}_{\ln,\ell} \}_{\ell\geq 1} \bigg\}_{j=1,\dots,\mm} \Bigg) 
		\\ \notag & 
        \quad 
		- \sum_{i=1}^\mm  (-1)^{\beta_1-\alpha_1+\cdots+\beta_{i-1}-\alpha_{i-1}} \lambda^{n(\nn_i+1)+\alpha_i-\beta_i-2} \exp\Bigg( 
		\frac 1\epsilon \sum_{\ell=1}^\infty \lambda^{\ell} (s^{i}_\ell - \bar s^{i}_\ell )
		\Bigg) \times 
        \\ \notag & \qquad 
		\cD\Bigg( 	
		\left\{ s^{j}_\ell  \right\}_{\substack{ i\not= j \\ \ell\geq 1  }},
		\left\{s^{i}_\ell - \epsilon 
		\frac{\lambda^{-\ell}}{\ell}  \right\}_{ \ell\geq 1 },
		\bigg\{ s^{j}_{\ln}+x_j+\epsilon(\alpha_j- \delta^j_i),\ 
		\{ s^{j}_{\ln,\ell} \}_{\ell\geq 1} \bigg\}_{j=1,\dots,\mm}\Bigg) \times 
		\\ \notag & \qquad 
		\cD\Bigg( 	
		\left\{ \bar s^{j}_\ell  \right\}_{\substack{ i\not= j \\ \ell\geq 1  }},
		\left\{ \bar s^{i}_\ell + \epsilon \frac{\lambda^{-\ell}}{\ell} \right\}_{\substack{  \ell\geq 1 }},
		\bigg\{  s^{j}_{\ln}+x_j+\epsilon ( \beta_j+\delta^j_i),\ 
		\{ s^{j}_{\ln,\ell} \}_{\ell\geq 1} \bigg\}_{j=1,\dots,\mm}\Bigg)
		\Bigg],
	\end{align}
	for all $\underline \alpha\in R_1, \underline\beta\in R_{-1}$,  $n\ge 0$.
\end{theorem}

\begin{remark}
In order to get the signs exactly as the standard ones in~\cite{KvdL2003}, we have to introduce
\begin{align} \label{eq:UenoTakasakiTrick}
    & \tau_{\underline{\kappa}} \coloneqq (-1)^{\frac 12 \sum_{j=1}^\mm \kappa_j(\kappa_j-1)} \cD\Bigg(
    \left\{ s^{i}_\ell \right\}_{\substack{ i=0,\dots,\mm \\ \ell\geq 1 }},
    \bigg\{ s^{j}_{\ln}+x_j +\epsilon\kappa_j
    ,\ 
    \{s^{j}_{\ln,\ell} \}_{\ell\geq 1} \bigg\}_{j=1,\dots,\mm}\Bigg),
\end{align}
for the order of the components of the lattice given as $(\underline{\delta}_0,\underline{\delta}_\mm,\underline{\delta}_{\mm-1},\dots,\underline{\delta}_{1})$.

Indeed, the cocycle in~\cite{KvdL2003} defined for this order of the components of the lattice gives the sign $(-1)^0=1$ for the first summand in~\eqref{Hirota-4x}, and the sign
\begin{align}
(-1)^{\alpha_0-\beta_0 + \alpha_\mm-\beta_\mm+\cdots+\alpha_{i+1}-\beta_{i+1}} = (-1)^{\alpha_1-\beta_1+\cdots+\alpha_i-\beta_i}
\end{align}
for the term corresponding to $i=1,\dots,\mm$ in the second sum, cf.~\cite[Equation~(66)]{KvdL2003}. Then we apply the trick that goes back to Ueno-Takasaki~\cite{UenoTakasaki}, namely, we introduce the prefactor 
$(-1)^{\frac 12 \sum_{j=1}^\mm \kappa_j(\kappa_j-1)}$ as in~\eqref{eq:UenoTakasakiTrick}. With this extra prefactor the first summand in~\eqref{Hirota-4x} gets multiplied by the extra sign
\begin{align} \label{eq:commonfactor}
    (-1)^{\frac 12 \sum_{j=1}^\mm \alpha_j(\alpha_j-1) + \frac12 \sum_{j=1}^\mm \beta_j(\beta_j-1)},
\end{align}
while the term corresponding to $i=1,\dots,\mm$ in the second sum gets multiplied by
\begin{align}
        & (-1)^{\frac 12 \sum_{j=1}^\mm \alpha_j(\alpha_j-1) + \frac12 \sum_{j=1}^\mm \beta_j(\beta_j-1) - \frac 12 \alpha_i(\alpha_i-1) -\frac12 \beta_i(\beta_i-1) + \frac 12 (\alpha_i-1)(\alpha_i-2) + \frac12 (\beta_i+1)\beta_i}
        \\ \notag
        & = (-1)^{\frac 12 \sum_{j=1}^\mm \alpha_j(\alpha_j-1) + \frac12 \sum_{j=1}^\mm \beta_j(\beta_j-1) - \alpha_i+1+\beta_i}.
\end{align}
We normalize the whole expression by the factor~\eqref{eq:commonfactor}, so that the sign coefficient of the first summand in~\eqref{Hirota-4x} is equal to $1$. Then the term corresponding to $i=1,\dots,\mm$ in the second sum in~\eqref{Hirota-4x} gets multiplied by
\begin{align}
    (-1)^{\alpha_1-\beta_1+\cdots+\alpha_i-\beta_i} \cdot (-1)^{- \alpha_i+1+\beta_i} = -(-1)^{\alpha_1-\beta_1+\cdots+\alpha_{i-1}-\beta_{i-1}},
\end{align}
which are exactly the signs used in~\eqref{Hirota-4x}.
\end{remark}

\section{The multigraded Toda and generalized constrained KP hierarchies} \label{sec:Lax}

In this section we first reformulate the Hirota bilinear equation in terms of pseudodifferential operators (see e.g.~\cite{KvdL2003} for their definition), then in Section~\ref{multiToda} we rewrite the Hirota bilinear equation using shift operators and we derive part of the Lax equations for the associated flows, which are reminiscent of the Ueno-Takasaki's Toda Lattice 
hierarchy~\cite{UenoTakasaki}.
In our case the lattice is $\mm$-dimensional, therefore we need shift operators in $\mm$ variables. 

Such Lax formulation, however, does not provide a complete set of equations, so we focus on a second approach in Section~\ref{pseudohierarchy}, where we consider a combination of pseudodifferential and shift operators. 
In particular, we introduce a pseudodifferential Lax operator $\cL$. To show that $\cL$ has a certain desired form, namely is of generalized constrained KP type, it is convenient to introduce the operators $\cS$ and the substitution
$\Lambda_i^j\to \Lambda_i^j\cS_i^{-j}$, which are studied in detail in Sections~\ref{SecS} and~\ref{Sec6.5}.
We are thus able to derive the form of the Lax operator $\cL$, which reproduces the form of the superpotential~
\eqref{eq:General-Superpotential},  and to give the Lax formulation of the generalized constrained KP hierarchy in Section~\ref{Sec6.6}. Moreover, the operator $\cL$ is also shown to belong to Krichever's rational reduction in Section \ref{Sec6.7}. 

In Section~\ref{Sec6.8} we reformulate the hierarchy as a generalization of Dickey's modified or discrete KP hierarchy~\cite{Dickey}. The generalization is related to the fact that we have a $\mm$-dimensional lattice instead of a $1$-dimensional one as in Dickey's case. 

Finally, in Section~\ref{Sec6.9} we derive the logarithmic flows. 
In the case of the bigraded Toda hierarchy, which was considered in \cite{Carlet2023Enumeration},  we only have one shift operator and one logarithm of the Lax operator, while here we have $\mm$ different shift operators, and this leads to $\mm$ different logarithms.

\subsection{The Hirota bilinear equation in terms of pseudodifferential operators} \label{pseudoHirota}

In order to express the Hirota bilinear equations in terms of pseudodifferential operators, we introduce a new variable $X$, which is related to the unit in the Dubrovin-Frobenius manifold. The pseudodifferential operators are then constructed in terms of 
\begin{align}
    \partial \coloneqq \partial_X.
\end{align}
We thus replace in~\eqref{Hirota-3x} the variable  $s^0_1$  (resp.    $\bar s^0_1$) by
$s^0_1+X$  (resp.    $\bar s^0_1+\bar X$). We also replace $\alpha\in R_{1}$ and $\beta\in R_{-1}$ by $\underline\alpha+\underline\delta_0$ and
$\underline\beta-\underline\delta_0$, respectively. Notice that the new 
shifted $\underline\alpha$ and $\underline\beta$ belong to $R_0$. 

Regarding the tau functions as multiplication operators, we multiply the identity on the left by the inverse of the unshifted tau function in unbarred variables and on the right by the inverse of the unshifted tau function in barred variables. Then \eqref{Hirota-3x} turns into
 \begin{align} \label{Hirota-5x}
	& \res_{\lambda = \infty} {d\lambda}
	   \Bigg[    	
	 \lambda^{n(\nn_0+1)+\alpha_0-\beta_0} \times
     \\ \notag & \quad 
	 \frac{
	\cD\Bigg(X,
	\left\{ s^{0}_\ell - \epsilon  \frac{\lambda^{-\ell}}{\ell} \right\}_{\substack{  \ell\geq 1 }},
	\left\{ s^{j}_\ell \right\}_{\substack{ j=1,\dots,\mm \\ \ell\geq 1 }},
	\bigg\{ s^{j}_{\ln}+x_j +\epsilon\alpha_j
	,\ 
	\{s^{j}_{\ln,\ell} \}_{\ell\geq 1} \bigg\}_{j=1,\dots,\mm}\Bigg)}
	{\cD\Bigg(X,
	\left\{ s^{j}_\ell \right\}_{\substack{ j=0,\dots,\mm \\ \ell\geq 1 }},
	\bigg\{ s^{j}_{\ln}+x_j +\epsilon\alpha_j
	,\ 
	\{s^{j}_{\ln,\ell} \}_{\ell\geq 1} \bigg\}_{j=1,\dots,\mm}\Bigg)}
	 \times 
	\\ \notag & \quad 
	\exp\Bigg( 
	\frac 1\epsilon  \sum_{\ell=1}^\infty \lambda^{\ell} (s^{0}_\ell - \bar s^{0}_\ell )
	+ \frac 1\epsilon \sum_{j=1}^\mm \sum_{\ell=1}^\infty
	 \left(\frac{ \ch(\ell)}{\nn_0+1}+\epsilon\partial_{x_j}\right)
	\frac{\lambda^{\ell(\nn_0+1)}}{\ell!}  (s^{j}_{\ln,\ell}-\bar s^{j}_{\ln,\ell}) \Bigg) \times
    \\ \notag & \quad 
	\exp\Bigg(\frac{1}{\epsilon}\lambda(X-\bar X)\Bigg)
	 \times
	\\ \notag & \quad 
	\frac{
	\cD\Bigg(\bar X,
	\left\{ \bar s^{0}_\ell + \epsilon  \frac{\lambda^{-\ell}}{\ell} \right\}_{\substack{  \ell\geq 1 }},
	\left\{ \bar s^{j}_\ell  \right\}_{\substack{ j=1,\dots,\mm \\ \ell\geq 1 }},
	\bigg\{  s^{j}_{\ln} +x_j+\epsilon\beta_j
	,\ 
		\{\bar s^{j}_{\ln,\ell} \}_{\ell\geq 1} \bigg\}_{j=1,\dots,\mm} \Bigg) }
		{
		\cD\Bigg(\bar X,
	\left\{ \bar s^{j}_\ell  \right\}_{\substack{ j=0,\dots,\mm \\ \ell\geq 1 }},
	\bigg\{  s^{j}_{\ln} +x_j+\epsilon \beta_j
	,\ 
		\{\bar s^{j}_{\ln,\ell} \}_{\ell\geq 1} \bigg\}_{j=1,\dots,\mm} \Bigg) 
		}\Bigg]
	   \\ \notag & 
	   = \res_{\lambda = \infty} {d\lambda}
	   \Bigg[  \sum_{i=1}^\mm (-1)^{\beta_1-\alpha_1+\cdots+\beta_{i-1}-\alpha_{i-1}} \lambda^{n(\nn_i+1)+\alpha_i-\beta_i-2} \times
       \\ \notag & \qquad 
	\frac{\cD\Bigg( 	X, 
	\left\{ s^{j}_\ell  \right\}_{\substack{ i\not= j \\ \ell\geq 1  }},
	\left\{s^{i}_\ell - \epsilon 
	\frac{\lambda^{-\ell}}{\ell}  \right\}_{ \ell\geq 1 },
	\bigg\{ s^{j}_{\ln}+x_j+\epsilon(\alpha_j- \delta^j_i)
	,\ 
	\{ s^{j}_{\ln,\ell} \}_{\ell\geq 1} \bigg\}_{j=1,\dots,\mm}\Bigg)}
	{\cD\Bigg(X,
	\left\{ s^{j}_\ell \right\}_{\substack{ j=0,\dots,\mm \\ \ell\geq 1 }},
	\bigg\{ s^{j}_{\ln}+x_j +\epsilon\alpha_j
	,\ 
	\{s^{j}_{\ln,\ell} \}_{\ell\geq 1} \bigg\}_{j=1,\dots,\mm}\Bigg)}
	 \times 
	\\ \notag & \qquad 
	\exp\Bigg( 
	\frac 1\epsilon \sum_{\ell=1}^\infty \lambda^{\ell} (s^{i}_\ell - \bar s^{i}_\ell )
	- \frac 1\epsilon\sum_{j=1}^\mm \sum_{\ell=1}^\infty
	\left( \frac{ \delta_{ij}\ch(\ell)}{\nn_i+1}-\epsilon\partial_{x_j}\right) \frac{\lambda^{\ell(\nn_i+1)}}{\ell!}
	(s^{j}_{\ln,\ell}-\bar s^{j}_{\ln,\ell}) \Bigg)\times
	\\ \notag & \qquad 
	\frac{
	\cD\Bigg( 	\bar X,
	\left\{ \bar s^{j}_\ell  \right\}_{\substack{ i\not= j \\ \ell\geq 1  }},
	\left\{ \bar s^{i}_\ell + \epsilon \frac{\lambda^{-\ell}}{\ell} \right\}_{\substack{  \ell\geq 1 }},
	\bigg\{  s^{j}_{\ln}+x_j+\epsilon ( \beta_j+\delta^j_i)
		,\ 
	\{ \bar s^{j}_{\ln,\ell} \}_{\ell\geq 1} \bigg\}_{j=1,\dots,\mm}\Bigg)}
	{
		\cD\Bigg(\bar X,
	\left\{ \bar s^{j}_\ell  \right\}_{\substack{ j=0,\dots,\mm \\ \ell\geq 1 }},
	\bigg\{  s^{j}_{\ln} +x_j+\epsilon \beta_j 
	,\ 
		\{\bar s^{j}_{\ln,\ell} \}_{\ell\geq 1} \bigg\}_{j=1,\dots,\mm} \Bigg) 
		}
	\Bigg],
\end{align}
for all $\underline \alpha, \underline\beta\in R_0$,  $n\ge 0$. Setting
\begin{align}
& \cP^{\pm 0}(\underline\alpha; X, x, s,\lambda)\coloneqq
\\ \notag &
 \frac{
	\cD\Bigg(X, 
	\left\{ s^{0}_\ell \mp \epsilon  \frac{\lambda^{-\ell}}{\ell} \right\}_{\substack{  \ell\geq 1 }},
	\left\{ s^{j}_\ell \right\}_{\substack{ j=1,\dots,\mm \\ \ell\geq 1 }},
	\bigg\{ s^{j}_{\ln}+x_j +\epsilon\alpha_j
	,\ 
	\{s^{j}_{\ln,\ell} \}_{\ell\geq 1} \bigg\}_{j=1,\dots,\mm}\Bigg)}
	{\cD\Bigg(X,
	\left\{ s^{j}_\ell \right\}_{\substack{ j=0,\dots,\mm \\ \ell\geq 1 }},
	\bigg\{ s^{j}_{\ln}+x_j +\epsilon\alpha_j
	,\ 
	\{s^{j}_{\ln,\ell} \}_{\ell\geq 1} \bigg\}_{j=1,\dots,\mm}\Bigg)},\\
	& \cP^{\pm i }(\underline\alpha; X, x, s,\lambda) \coloneqq
    \\ \notag & 
	\frac{\cD\Bigg( 	X, 
	\left\{ s^{j}_\ell  \right\}_{\substack{ i\not= j \\ \ell\geq 1  }},
	\left\{s^{i}_\ell \mp \epsilon 
	\frac{\lambda^{-\ell}}{\ell}  \right\}_{ \ell\geq 1 },
	\bigg\{ s^{j}_{\ln}+x_j+\epsilon(\alpha_j\mp \delta^j_i)
	,\ 
	\{ s^{j}_{\ln,\ell} \}_{\ell\geq 1} \bigg\}_{j=1,\dots,\mm}\Bigg)}
	{\cD\Bigg(X,
	\left\{ s^{j}_\ell \right\}_{\substack{ j=0,\dots,\mm \\ \ell\geq 1 }},
	\bigg\{ s^{j}_{\ln}+x_j +\epsilon\alpha_j
	,\ 
	\{s^{j}_{\ln,\ell} \}_{\ell\geq 1} \bigg\}_{j=1,\dots,\mm}\Bigg)},
\end{align}
with
\begin{equation} \label{Pii-def}
\cP^{\pm i}(\underline\alpha; X, x, s,\lambda)=\sum_{j=0}^\infty 
\cP^{\pm i}_j(\underline\alpha; X, x, s)\lambda^{-j},
\end{equation}
turns~\eqref{Hirota-5x} into
 \begin{align} \label{Hirota-6x}
	& \res_{\lambda = \infty} {d\lambda}
	   \Bigg[    	
	 \lambda^{n(\nn_0+1)+\alpha_0-\beta_0}
	 \cP^{+ 0}(\underline\alpha; X, x, s,\lambda)
	 \times 
	\\ \notag & \quad 
	\exp\Bigg( 
	\frac 1\epsilon  \sum_{\ell=1}^\infty \lambda^{\ell} (s^{0}_\ell - \bar s^{0}_\ell )
	+ \frac 1\epsilon \sum_{j=1}^\mm \sum_{\ell=1}^\infty
	 \left(\frac{ \ch(\ell)}{\nn_0+1}+\epsilon\partial_{x_j}\right)
	\frac{\lambda^{\ell(\nn_0+1)}}{\ell!}  (s^{j}_{\ln,\ell}-\bar s^{j}_{\ln,\ell}) \Bigg)
	 \times
	\\ \notag & \quad 
	\exp\Bigg(\frac{1}{\epsilon}\lambda(X-\bar X)\Bigg) \cP^{- 0}(\underline\beta; \bar X, x, \bar s,\lambda)
	\bigg]_{\{ s^{j}_{\ln}=\bar s^{j}_{\ln}\}_{j=1,\ldots,\mm}}
	\\ \notag &
    = \res_{\lambda = \infty} {d\lambda}
	   \Bigg[  
	   \sum_{i=1}^\mm (-1)^{\beta_1-\alpha_1+\cdots+\beta_{i-1}-\alpha_{i-1}} \lambda^{n(\nn_i+1)+\alpha_i-\beta_i-2}
	   \cP^{+ i }(\underline\alpha; X, x, s,\lambda)
	 \times 
	\\ \notag & \qquad  
	\exp\Bigg( 
	\frac 1\epsilon \sum_{\ell=1}^\infty \lambda^{\ell} (s^{i}_\ell - \bar s^{i}_\ell )
	- \frac 1\epsilon\sum_{j=1}^\mm \sum_{\ell=1}^\infty
	\left( \frac{ \delta_{ij}\ch(\ell)}{\nn_i+1}-\epsilon\partial_{x_j}\right) \frac{\lambda^{\ell(\nn_i+1)}}{\ell!}
	(s^{j}_{\ln,\ell}-\bar s^{j}_{\ln,\ell}) \Bigg)\times
	\\ \notag & \qquad 
	\cP^{- i }(\underline\beta; \bar X, x, \bar s,\lambda)
	\Bigg]_{\{ s^{j}_{\ln}=\bar s^{j}_{\ln}\}_{j=1,\ldots,\mm}},
\end{align}
for all $\underline \alpha, \underline\beta\in R_0$,  $n\ge 0$.

For pseudodifferential operators, we employ the usual notation where the subscripts $+$ and $-$
denote the projections onto the nonnegative and negative powers
of $\epsilon\partial$, respectively:
\begin{equation}
\bigg(\sum_j A_j(\epsilon\partial)^j\bigg)_+
=\sum_{j\geq0}A_j(\epsilon\partial)^j,
\qquad
\bigg(\sum_j A_j(\epsilon\partial)^j\bigg)_-
=\sum_{j<0}A_j(\epsilon\partial)^j.
\end{equation}
The following standard lemma has a straightforward proof. 
\begin{lemma}[Fundamental Lemma] 
\label{lemma fund}
For pseudodifferential operators one has that 
\begin{align}
\res_{\lambda = \infty} 
 A(X,\lambda) e^{ \frac{X\lambda}\epsilon}
 B(X',-\lambda)e^{- \frac{X'\lambda}\epsilon}
 d\lambda =\sum_iC_i(X)D_i(X')
 \end{align}
 holds if and only if 
 \begin{align}
 \left(A(X,\epsilon\partial)B(X,\epsilon\partial)^*\right)_-&=\sum_iC_i(X)(\epsilon\partial)^{-1}D_i(X)\\ \notag 
 &=\sum_i
\left(( \epsilon\partial)-\epsilon\frac {\partial \log C_i(X)}{\partial X}\right)^{-1} 
C_i(X) D_i(X) .
\end{align}
Here $\, ^*$ is the standard adjoint acting on pseudodifferential operators. 
\end{lemma}

Using the fundamental lemma we deduce the following reformulation of the Hirota bilinear equation:
\begin{proposition}
The Hirota bilinear equation \eqref{Hirota-6x} is equivalent to 
\begin{align} \label{Hirota-7x}
	&\Bigg[\bigg(	
	 \cP^{+ 0}(\underline\alpha; X, x, s,\epsilon\partial)(\epsilon\partial)^{n(\nn_0+1)+\alpha_0-\beta_0}
	 \\ \notag & \quad 
     \exp\Bigg( 
	\frac 1\epsilon  \sum_{\ell=1}^\infty (\epsilon\partial)^{\ell} (s^{0}_\ell - \bar s^{0}_\ell )+
\frac 1\epsilon \sum_{j=1}^\mm \sum_{\ell=1}^\infty
	 \left(\frac{ \ch(\ell)}{\nn_0+1}+\epsilon\partial_{x_j}\right)
	\frac{(\epsilon\partial)^{\ell(\nn_0+1)}}{\ell!}  (s^{j}_{\ln,\ell}-\bar s^{j}_{\ln,\ell}) \Bigg)
    	 \\ \notag & \quad 
	\cP^{- 0}(\underline\beta;  X, x, \bar s,-\epsilon\partial)^*\bigg)_-\
	\Bigg]_{\{ s^{j}_{\ln}=\bar s^{j}_{\ln}\}_{j=1,\ldots,\mm}}
	\\
	\notag &
		= \res_{\lambda = \infty} {d\lambda}
	   \Bigg[  
	   \sum_{i=1}^\mm (-1)^{\beta_1-\alpha_1+\cdots+\beta_{i-1}-\alpha_{i-1}} \lambda^{n(\nn_i+1)+\alpha_i-\beta_i-2}
	   \cP^{+ i }(\underline\alpha; X, x, s,\lambda)(\epsilon\partial)^{-1}
	 \times 
	\\ \notag & \qquad 
	\exp\Bigg( 
	\frac 1\epsilon \sum_{\ell=1}^\infty \lambda^{\ell} (s^{i}_\ell - \bar s^{i}_\ell )
	- \frac 1\epsilon\sum_{j=1}^\mm \sum_{\ell=1}^\infty
	\left( \frac{ \delta_{ij}\ch(\ell)}{\nn_i+1}-\epsilon\partial_{x_j}\right) \frac{\lambda^{\ell(\nn_i+1)}}{\ell!}
	(s^{j}_{\ln,\ell}-\bar s^{j}_{\ln,\ell}) \Bigg) \times
    \\ \notag & \qquad 
	\cP^{- i }(\underline\beta; X, x, \bar s,\lambda)
	\Bigg]_{\{ s^{j}_{\ln}=\bar s^{j}_{\ln}\}_{j=1,\ldots,\mm}},
\end{align}
for all $\underline \alpha, \underline\beta\in R_0$,  $n\ge 0$.
\end{proposition}

\subsection{The multigraded Toda hierarchy} \label{multiToda}

In this subsection we reformulate the Hirota bilinear equation in terms of difference operators and obtain Lax equations of the Toda type. 
Let us first introduce shift operators of the form
\begin{equation}
\Lambda(\underline\alpha)=e^{\sum_{i=1}^\mm \alpha_i\epsilon\partial_{x_i}},\qquad   \Lambda_i=
e^{ \epsilon\partial_{x_i}} .
\end{equation}
For shift operators, the subscripts ${}_{\le_i k}$ and
${}_{>_i k}$ denote the projections retaining the powers
$\Lambda_i^j$ with $j\leq k$ and $j>k$, respectively, while the subscript ${}_{[k]_i}$ denotes the projection onto the term containing $\Lambda_i^k$, namely:
\begin{equation}
\left(\sum_j A_j\Lambda_i^j\right)_{\le_i k}
=\sum_{j\leq k}A_j\Lambda_i^j,
\qquad
\left(\sum_j A_j\Lambda_i^j\right)_{>_i k}
=\sum_{j>k}A_j\Lambda_i^j,
\qquad
\left(\sum_j A_j\Lambda_i^j\right)_{[k]_i}
=A_k\Lambda_i^k.
\end{equation}
We extend the anti-involution ${}^*$    to these shift operators as follows 
\begin{equation}
x_i^*=x_i,\quad \partial_{x_i}^*=-\partial_{x_i}, \ \mbox{thus }\Lambda_i^*=\Lambda_i^{-1} ,\ \mbox{and } \Lambda(\underline\alpha)^*=\Lambda(-\underline\alpha).
\end{equation}
Since $\alpha_0=-\sum_{i=1}^{\mm} \alpha_i$ for $\underline\alpha\in R_0$, from now we will identify $R_0$  with
\begin{equation}
R_0 = \mathbb Z^\mm=\{\sum_{i=1}^\mm \alpha_i\underline\delta_i |\alpha_i\in \mathbb Z\}.
\end{equation}
Notice that we will still denote by $\alpha_0$ the sum $ -\sum_{i=1}^{\mm} \alpha_i$.

We first rewrite the Hirota bilinear equation~\eqref{Hirota-6x} as:
 \begin{align} \label{Hirota-6xxx}
	& \res_{\lambda = \infty} {d\lambda}
	   \Bigg[    	
	 \lambda^{n(\nn_0+1) -\beta_0}
	 \cP^{+ 0}(  X, x, s,\lambda)
	 \times 
	\\ \notag & \quad  
	\exp\Bigg( 
	\frac 1\epsilon  \sum_{\ell=1}^\infty \lambda^{\ell} (s^{0}_\ell - \bar s^{0}_\ell )
	+ \frac 1\epsilon \sum_{j=1}^\mm \sum_{\ell=1}^\infty
	 \left(\frac{ \ch(\ell)}{\nn_0+1}+\epsilon\partial_{x_j}\right)
	\frac{\lambda^{\ell(\nn_0+1)}}{\ell!}  (s^{j}_{\ln,\ell}-\bar s^{j}_{\ln,\ell}) \Bigg) \times 
    \\ \notag & \quad 
    \exp\Bigg(\frac{1}{\epsilon}\lambda(X-\bar X)\Bigg)
	\Lambda(\underline \beta )
	\cP^{- 0}(  \bar X, x, \bar s,\lambda)
	\bigg]_{\{ s^{j}_{\ln}=\bar s^{j}_{\ln}\}_{j=1,\ldots,\mm}}
	\\ \notag &	
        = \res_{\lambda = \infty} \frac{d\lambda}\lambda
	   \Bigg[  
	   \sum_{i=1}^\mm (-1)^{\beta_1+\cdots+\beta_{i-1}} \lambda^{n(\nn_i+1) -\beta_i-1}
	   \cP^{+ i }( X, x, s,\lambda)
	 \times 
	\\ \notag & \qquad 
	\exp\Bigg( 
	\frac 1\epsilon \sum_{\ell=1}^\infty \lambda^{\ell} (s^{i}_\ell - \bar s^{i}_\ell )
	- \frac 1\epsilon\sum_{j=1}^\mm \sum_{\ell=1}^\infty
	\left( \frac{ \delta_{ij}\ch(\ell)}{\nn_j+1}-\epsilon\partial_{x_j}\right) \frac{\lambda^{\ell(\nn_i+1)}}{\ell!}
	(s^{j}_{\ln,\ell}-\bar s^{j}_{\ln,\ell}) \Bigg)\times
	\\ \notag & \qquad 
	\Lambda(\underline \beta )
	\cP^{- i }(
\bar X, x, \bar s,\lambda)
	\Bigg]_{\{ s^{j}_{\ln}=\bar s^{j}_{\ln}\}_{j=1,\ldots,\mm}}.
\end{align}
Here we have chosen $\underline \alpha=\underline 0$ in and removed the dependence on $\underline\alpha$ in the notation, since
\begin{align}
\cP^{\pm j}(\underline\alpha)=
\Lambda(\underline \alpha)(\cP^{\pm j}(\underline 0))\
=\Lambda(\underline \alpha)\cP^{\pm j}(\underline 0)\Lambda(-\underline \alpha).    
\end{align}

The following form of the Fundamental Lemma for shift operators is well-known and has a straightforward proof. 
\begin{lemma}[Fundamental Lemma for shift operators]
\label{lemma fund shift}
For shift operators one has the following identity
\begin{align}
 \res_{\lambda = \infty} 
 A(x,\lambda)\sum_{j\in\mathbb Z} \Lambda^j\lambda^{-j}B(x,\lambda)
 \frac{d\lambda}\lambda=
 A(x,\Lambda)B(x,\Lambda^{-1} )^*.
\end{align}
\end{lemma}
Summing~\eqref{Hirota-6xxx} over $\underline\beta\in R_0$ and applying the two Fundamental Lemmas, we obtain the following 
\begin{proposition} Let $R[\hat{i}]\coloneqq \big\{ \sum_{j=1}^\mm \beta_j\underline \delta_j\in R_0 \,|\, \beta_i=0\big\},$ $i=1,\dots,\mm$. The Hirota bilinear equation~\eqref{Hirota-6xxx} implies
 \begin{align} \label{Hirota-7XXX}
	& \sum_{\underline\beta\in R[\hat{k}]} 
	  \Bigg[    	
	 \cP^{+ 0}(  X, x, s,\Lambda_k^{-1})
	\\ \notag & \quad 
    \exp\Bigg( 
	\frac 1\epsilon  \sum_{\ell=1}^\infty  (s^{0}_\ell - \bar s^{0}_\ell )\Lambda_k^{-\ell}
	+ \frac 1\epsilon \sum_{j=1}^\mm \sum_{\ell=1}^\infty
	 \left(\frac{ \ch(\ell)}{\nn_0+1}+\epsilon\partial_{x_j}\right)
	\frac{\Lambda_k^{-\ell(\nn_0+1)}}{\ell!}  (s^{j}_{\ln,\ell}-\bar s^{j}_{\ln,\ell}) \Bigg)
    \\ \notag & \quad 
    \exp\Bigg(\frac{1}{\epsilon}(X-\bar X)\Lambda_k^{-1}\Bigg)
	 \Lambda_k^{-n(\nn_0+1) +\beta_0-1}
	\Lambda(\underline \beta )
	\cP^{- 0}(  \bar X, x, \bar s,\Lambda_k)^*
	\Bigg]_{\{ s^{j}_{\ln}=\bar s^{j}_{\ln}\}_{j=1,\ldots,\mm}}
	\\ \notag & 
	=  
	   \sum_{i=1}^\mm \sum_{\underline\alpha\in R[\hat{i}]} (-1)^{\alpha_1+\cdots+\alpha_{i-1}} 
	    \Bigg[  
	   \cP^{+ i }(  X, x, s,\Lambda_i)
	    \Lambda_i^{{n(\nn_i+1)  -1} }
      \\ \notag & \qquad 
	 \exp\Bigg( 
	\frac 1\epsilon \sum_{\ell=1}^\infty  (s^{i}_\ell - \bar s^{i}_\ell )
	\Lambda_i^\ell
	- \frac 1\epsilon\sum_{j=1}^\mm \sum_{\ell=1}^\infty (s^{j}_{\ln,\ell}-\bar s^{j}_{\ln,\ell})
	\left( \frac{ \delta_{ij}\ch(\ell)}{\nn_i+1}-\epsilon\partial_{x_j}\right) 
    \frac{\Lambda_i^{\ell(\nn_i+1)}}{\ell!}
	 \Bigg) 
    \\ \notag & \qquad 
	\Lambda(\underline \alpha )
	\cP^{- i }(  \bar X, x, \bar s,\Lambda_i^{-1} )^*
	\Bigg]_{\{ s^{j}_{\ln}=\bar s^{j}_{\ln}\}_{j=1,\ldots,\mm}},
\end{align}	
for $k=1,\dots,\mm$, and
\begin{align} \label{Hirota-7xx}
	&\sum_{\underline\beta\in R_0}\Bigg[\Bigg(	
	 \cP^{+ 0}( X, x, s,\epsilon\partial)(\epsilon\partial)^{n(\nn_0+1) -\beta_0}
\\ \notag & \quad 
	 \exp\Bigg( 
	\frac 1\epsilon  \sum_{\ell=1}^\infty (s^{0}_\ell - \bar s^{0}_\ell ) (\epsilon\partial)^{\ell}
	+ \frac 1\epsilon \sum_{j=1}^\mm \sum_{\ell=1}^\infty  (s^{j}_{\ln,\ell}-\bar s^{j}_{\ln,\ell})
	 \left(\frac{ \ch(\ell)}{\nn_0+1}+\epsilon\partial_{x_j}\right)
	\frac{(\epsilon\partial)^{\ell(\nn_0+1)}}{\ell!}  \Bigg)
    \\ \notag & \quad 
	\Lambda(\underline \beta )
	\cP^{- 0}(   X, x, \bar s,-\epsilon\partial)^*\Bigg)_-
    \
	\Bigg]_{\{ s^{j}_{\ln}=\bar s^{j}_{\ln}\}_{j=1,\ldots,\mm}}
	\\
	\notag &
		=  
	   \sum_{i=1}^\mm \sum_{\underline\alpha\in R[\hat{i}]} (-1)^{\alpha_1+\cdots+\alpha_{i-1}} 
	    \Bigg[  
	   \cP^{+ i }(  X, x, s,\Lambda_i)
	    \Lambda_i^{{n(\nn_i+1)  -1} }
      	\\ \notag & \qquad 
	 \exp\Bigg( 
	\frac 1\epsilon \sum_{\ell=1}^\infty  (s^{i}_\ell - \bar s^{i}_\ell )
	\Lambda_i^\ell
	- \frac 1\epsilon\sum_{j=1}^\mm\sum_{\ell=1}^\infty (s^{j}_{\ln,\ell}-\bar s^{j}_{\ln,\ell})
	\left( \frac{ \delta_{ij}\ch(\ell)}{\nn_i+1}-\epsilon\partial_{x_j}\right) \frac{\Lambda_i^{ {\ell(\nn_i+1)}   }
	}{\ell!}
	 \Bigg) 
    \\ \notag & \qquad 
	 (\epsilon\partial)^{-1}
	\Lambda(\underline \alpha )
	\cP^{- i }(  X, x, \bar s,\Lambda_i^{-1} )^*
	\Bigg]_{\{ s^{j}_{\ln}=\bar s^{j}_{\ln}\}_{j=1,\ldots,\mm}}.
\end{align}
\end{proposition}

First take $n=0$ in \eqref{Hirota-7XXX}
(with the index $k$ replaced by $i$), set the barred and
unbarred variables equal, and then retain only the terms
containing no $\Lambda_j$ for $j\ne i$. We obtain
\begin{equation}
\label{P+i inverse}
 \cP^{+ 0 }(  X, x, s,\Lambda_i^{-1})\Lambda_i^{-1} \cP^{-0}(  X, x, s,\Lambda_i)^*=
 \cP^{+ i }(  X, x, s,\Lambda_i)
	   \Lambda_i^{-1}\cP^{- i }(  X, x,  s,\Lambda_i^{-1})^*.
\end{equation}
Notice that for simplicity from now on we suppress the explicit dependence of $x$ and $s$ in the formulas. Thus, 
\begin{align}
\label{P0+-}
\cP^{+0}(  X, \Lambda_i^{-1})^{-1}& =\Lambda_i^{-1}\cP^{-0 }(X, \Lambda_i)^*
\Lambda_i ,
\\ \notag \cP^{+i }(  X, \Lambda_i)^{-1} &= \Lambda_i^{-1}\cP^{-i }(X, \Lambda_i^{-1})^*\Lambda_i .
\end{align}
Setting $n=1$ and applying the same projection gives
\begin{align}
& \cP^{+0}(  X, \Lambda_i^{-1})\Lambda_i^{-\nn_0-1}\cP^{+0}(  X, \Lambda_i^{-1})^{-1}\Lambda_i^{-1} \\ \notag & =
\cP^{+i }(  X, \Lambda_i)\Lambda_i^{\nn_i+1}\cP^{+i }(  X, \Lambda_i)^{-1}\Lambda_i^{-1} \\ \notag & \qquad 
+
\sum_{j\ne i}\sum_{\ell\in\mathbb Z}(-1)^{\ell\sum_{k=1}^{j-1}\delta_i^k} \left(
\cP^{+j}(  X, \Lambda_j)\Lambda_j^{\nn_j+1}
\Lambda_i^\ell
\cP^{+j }(  X, \Lambda_j)^{-1}\Lambda_j^{-1}
\right)_{[0]_j}.
\end{align}

Define, for $i=1,\ldots,\mm$
\begin{align}
L_i(  X, \Lambda_i)&=
\cP^{+ i }( X, \Lambda_i)\Lambda_i^{\nn_i+1}\cP^{+ i }(  X, \Lambda_i)^{-1},\\
L_0(  X, \Lambda_i)
&= \cP^{+0}(  X, \Lambda_i^{-1})\Lambda_i^{-\nn_0-1}\cP^{+0}(  X, \Lambda_i^{-1})^{-1}.
\end{align}
Differentiating~\eqref{Hirota-7XXX} by $s_k^i$, for $i=1,\ldots,\mm$, and setting the barred and
unbarred variables equal we obtain
\begin{align}
\epsilon \frac{\partial  \cP^{+ i }(  X, \Lambda_i)}{\partial s_k^i}&=-\left(L_i(  X, \Lambda_i)^{\frac{k}{\nn_i+1}}\right)_{\le_i0} \cP^{+ i }(  X, \Lambda_i),
\\
\epsilon\frac{\partial  \cP^{+ 0 }(  X, \Lambda_i^{-1})}{\partial s_k^i}&=\left(L_i(  X, \Lambda_i)^{\frac{k}{\nn_i+1}}\right)_{>_i0} \cP^{+ 0 }(  X, \Lambda_i^{-1}),\\
\epsilon\frac{\partial  \cP^{+ i }(  X, \Lambda_i)}{\partial s_k^0}&=\left(L_0(  X, \Lambda_i)^{\frac{k}{\nn_0+1}}\right)_{\le _i 0} \cP^{+ i }(  X, \Lambda_i),
\\
\epsilon\frac{\partial  \cP^{+ 0 }(  X, \Lambda_i^{-1})}{\partial s_k^0}&=-\left(L_0(  X, \Lambda_i)^{\frac{k}{\nn_0+1}}\right)_{>_i 0} \cP^{+ 0}(  X, \Lambda_i^{-1}).
\end{align}
For each $i=1,\dots,\mm$, this gives the following Toda-like Lax formulation of the $s_k^0$- and $s_k^i$-flows, $k\geq 1$, for the Lax pair $L_0(X,x,s,\Lambda_i)$ and $L_i(X,x,s,\Lambda_i)$. 
\begin{proposition} \label{Prop6.5}
For $i=1,\ldots,\mm$ and $k\geq 1$ we have the following Lax equations:
\begin{align}
\epsilon \frac{\partial L_i(  X, \Lambda_i)}{\partial s_k^i}&=\left[\left(L_i(  X, \Lambda_i)^{\frac{k}{\nn_i+1}}\right)_{>_i0},L_i(  X, \Lambda_i)\right],
\\
\epsilon \frac{\partial  L_i(  X, \Lambda_i)}{\partial s_k^0}&=\left[\left(L_0(  X, \Lambda_i)^{\frac{k}{\nn_0+1}}\right)_{\le_i 0} ,L_i(  X, \Lambda_i )\right]
,
\\
\epsilon \frac{\partial L_0(  X, \Lambda_i)}{\partial s_k^i}&=\left[\left(L_i(  X, \Lambda_i)^{\frac{k}{\nn_i+1}}\right)_{>_i0},L_0(  X, \Lambda_i)\right],
\\
\epsilon \frac{\partial  L_0(  X, \Lambda_i)}{\partial s_k^0}&=\left[\left(L_0(  X, \Lambda_i)^{\frac{k}{\nn_0+1}}\right)_{\le_i 0} ,L_0(  X, \Lambda_i )\right]
.
\end{align}
\end{proposition}

\subsection{The hierarchy in terms of shift and pseudodifferential operators} \label{pseudohierarchy}

Setting the barred and unbarred variables equal in
\eqref{Hirota-7xx} and using \eqref{P0+-}, we obtain
\begin{align} \label{Hirota-8a}
	&\sum_{\underline\beta\in R_0}\Big(	
	 \cP^{+ 0}( X, \epsilon\partial)(\epsilon\partial)^{n(\nn_0+1) -\beta_0}
	\Lambda(\underline \beta )
	\cP^{- 0}(   X, -\epsilon\partial)^*\Big)_-
	\\
	\notag &
		=  
	   \sum_{i=1}^\mm \sum_{\underline\alpha\in R[\hat{i}]} (-1)^{\alpha_1+\cdots+\alpha_{i-1}}
	   \cP^{+ i }(  X, \Lambda_i)
	    \Lambda_i^{{n(\nn_i+1)}}
	 (\epsilon\partial)^{-1}
	\Lambda(\underline \alpha )
	\cP^{+ i }(  X,\Lambda_i)^{-1}\Lambda_i^{-1}
	 .
\end{align}

Setting $n=0$ in \eqref{Hirota-8a} the coefficient of $\Lambda(\underline{\beta})$ for
 $\underline\beta=\underline 0$, we find that
\begin{equation}
 \left(\cP^{+ 0}( X, \epsilon\partial)
 \cP^{- 0}(   X, -\epsilon\partial)^*\right)_-=0,
\end{equation}
thus
\begin{equation}
 \cP^{- 0}(  X, -\epsilon\partial)^*=\cP^{+ 0}(  X, \epsilon \partial)^{-1}.
\end{equation}
Taking the coefficient of $\Lambda(\underline{0})$ for $n\geq1$, we obtain
\begin{align} \label{Hirota-8b}
	& \Big(	
	 \cP^{+ 0}( X, \epsilon\partial)(\epsilon\partial)^{n(\nn_0+1)  }
	\cP^{+0}(   X, \epsilon\partial)^{-1}\Big)_-
	\\
	\notag &
		=  
	   \sum_{i=1}^\mm  \Big(
	\cP^{+ i }(  X, \Lambda_i)
	\Lambda_i^{{n(\nn_i+1)}}
	 (\epsilon\partial)^{-1}
	\cP^{+ i }(  X, \Lambda_i)^{-1}\Lambda_i^{-1} \Big)_{[0]_i}
	 .
\end{align}

Differentiating \eqref{Hirota-7xx} with respect to the unbarred time $s_j^i$, setting the barred and unbarred variables equal, setting $n=0$, and then taking the coefficient of $\Lambda(\underline0)$, we obtain:
\begin{proposition} \label{prop: sato} 
For $j\geq1$, $i=1,\dots,\mm$, and $n\geq1$, we have
\begin{align}
\epsilon
\frac{\partial \cP^{+ 0}( X, \epsilon\partial)}{\partial s_j^0}&=
-\left(
\cP^{+ 0}(  X, \epsilon\partial)(\epsilon\partial )^j \cP^{+ 0}( X, \epsilon\partial)^{-1} \right)_-\cP^{+ 0}( X, \epsilon\partial),
 \\
\epsilon
\frac{\partial \cP^{+ 0}( X, \epsilon\partial)}{\partial s_j^i}
&= \Big(
\cP^{+ i}(  X,\Lambda_i)\Lambda_i^j(\epsilon\partial )^{-1}\cP^{+ i}(  X ,\Lambda_i)^{-1}\Lambda_i^{-1}\Big)_{[0]_i} \cP^{+ 0}( X, \epsilon\partial) ,
\\
\label{eq: sum P}
\sum_{i=0}^\mm
\frac{\partial \cP^{+ 0}(  X, \epsilon\partial)}{\partial s_{n(\nn_i+1)}^i}&=0.
\end{align}
\end{proposition}
The last equation here follows from the first two and \eqref{Hirota-8b}. Note that it also follows directly from the
substitution for $q^{j,\uno}_{n-1}$ in \eqref{3.16-bis},
together with the subsequent relabelling of the times.

Define 
\begin{equation}
\cL ( X, \epsilon\partial)=\cP^{+ 0}( X, \epsilon\partial)(\epsilon\partial)^{\nn_0+1}\cP^{+ 0}(  X, \epsilon\partial)^{-1}.
\end{equation}
Then \eqref{Hirota-8b} gives, for $n\geq0$,
\begin{equation}
\label{Ln-min}
\left(
\cL ( X, \epsilon\partial)^n\right)_-=\sum_{i=1}^\mm \left(
\cP^{+ i}(  X,\Lambda_i)\Lambda_i^{n(\nn_i+1)}(\epsilon\partial )^{-1}\cP^{+ i}(  X ,\Lambda_i)^{-1}\Lambda_i^{-1}\right)_{[0]_i}.
\end{equation}
In order to obtain the Lax equations for these operators, in the next subsections we introduce the operators $\cS$ and study their properties.

\subsection{The operators \texorpdfstring{$\cS$}{S}} \label{SecS} 

For $\underline\beta\in R_0$, let us define the operators
\begin{equation} 
\cS(\underline\beta)\coloneqq \cP^{+0}(\epsilon\partial) ^{-\beta_0} \Lambda( 
 \underline \beta)(\cP^{+0})^{-1}
\end{equation}
which clearly commute.
Let us introduce the notation
\begin{equation}
\cS_i:=\cS(\underline\delta_i )=\cP^{+0}(\epsilon\partial)   \Lambda_i(\cP^{+0})^{-1},
\end{equation}
so that we can write
\begin{equation} 
\cS(\underline\beta)=\prod_{i=1}^\mm\cS_i^{\beta_i}.
\end{equation}
Taking $n=0$ in~\eqref{Hirota-8a} and retaining only the terms $\Lambda_i^{-j}$, $j\ge1$, we obtain
\begin{align}
\cC^i(X,\Lambda_i,\epsilon\partial)
\coloneqq \sum_{j=1}^\infty\cS_i^{-j} =\cP^{+i}(X,\Lambda_i)(\epsilon\partial)^{-1} \cP^{+i}(X,\Lambda_i)^{-1}\Lambda_i^{-1}.
 \end{align}
 Recall that, see~\eqref{Pii-def}
 \begin{equation}
 \cP^{+i}(X,\Lambda_i)=\sum_{j=0}^\infty \cP^{+i}_j(X) \Lambda_i^{-j},
 \end{equation}
 then, taking the leading order in the previous equation, we obtain
 \begin{equation}
 \label{eq: 3.65}
 \cS_i =\Lambda_i\cP^{+i}_0 (\epsilon\partial)  (\cP^{+i}_0)^{-1}.
 \end{equation}
Note first that $\cS_i\cP^{+i}_0=\Lambda_i\cP^{+i}_0(\epsilon\partial)$ and $\cS_i(\cP^{+i}_0)=0$. Moreover, 
$
\cS_i\sum_{j=1}^\infty \cS_i^{-j}=\sum_{j=0}^\infty \cS_i^{-j}.
$
Thus,
\begin{align}
\cS_i \cP^{+i}(X,\Lambda_i) 
=\Lambda_i  \cP^{+i}(X,\Lambda_i) (\epsilon\partial) +\cP^{+i}(X,\Lambda_i) .
\end{align}
Comparing the coefficient of $\Lambda_i^{1-j}$, we find  $\cS_i(\cP^{+i}_{j})=\cP^{+i}_{j-1}$, $j\geq 1$. Using the fact that $\cP^{+i}_0$  is in the kernel of $\cS_i$, this implies that 
\begin{lemma} For $j\ge 1$, 
the functions $\cP^{+i}_k$, $0\le k\le j-1$, belong to the kernel of $\cS_i^j$.
\end{lemma}

More generally, from \eqref{Hirota-7xx} we obtain
\begin{equation}
\cS(\underline\beta)_-=\sum_{i=1}^\mm (-1)^{\beta_1+\cdots+\beta_{i-1}} \sum_{k=0}^{ -\beta_i-1}\cP^{+i}_k(\epsilon\partial)^{-1}
\Lambda(\underline\beta)\cP^{-i}_{-k-\beta_i-1}.
\end{equation}
This implies that 
\begin{align} 
\label{eq: S-beta+}
\cS(\underline\beta)&=\sum_{i=1}^\mm (-1)^{\beta_1+\cdots+\beta_{i-1}}\sum_{k=0}^{ -\beta_i-1}\cP^{+i}_k(\epsilon\partial)^{-1}
\Lambda(\underline\beta)\cP^{-i}_{-k-\beta_i-1},
&\mbox{for  }\beta_0>0,\\ 
 \cS(\underline\beta)&=
 \Lambda(\underline\beta)+
 \sum_{i=1}^\mm (-1)^{\beta_1+\cdots+\beta_{i-1}}\sum_{k=0}^{ -\beta_i-1}\cP^{+i}_k(\epsilon\partial)^{-1}
\Lambda(\underline\beta)\cP^{-i}_{-k-\beta_i-1},&\mbox{for  }\beta_0=0.
\end{align}
In particular, for $j\ge1$, we have that
 \begin{align}\label{eq: Sij}
 \cS_i^{-j}&= \cP^{+0}(\epsilon\partial)^{-j}  \Lambda_i^{-j}
  (\cP^{+0})^{-1}
 =
 \sum_{k=0}^{j-1}\cP^{+i}_k(\epsilon\partial)^{-1}   \Lambda_i^{-j}
 \cP^{-i}_{j-k-1} 
 .
 \end{align}

  \begin{lemma}
   \label{l3.12} 
  Let 
  $\cP^{+k}_0(\underline\beta;X)= \Lambda(\underline \beta)(\cP^{+k}_0(X))$
  and 
  \begin{equation}
v_k(\underline\beta; X)=
-\epsilon \frac{ \partial \log \cP^{+k}_0(\underline\beta;X)}{\partial X}, \quad \underline\beta\in R_0,\quad  k=1,2,\ldots,\mm.
\end{equation}
Then, for
$i=1,\ldots,\mm$ and $j\ge1$,
  \begin{align}
  \label{Si in vi}
 \Lambda_i^{-j} \cS_i^j&=
 (\epsilon\partial+v_i((1-j)\underline\delta_ i))(\epsilon\partial+v_i((2-j)\underline\delta_ i))\cdots
 (\epsilon\partial+v_i(\underline{0}) )
 \\
\label{Si0}
 &=\cP^{+i}_0((1-j)\underline\delta_ i)
  (\epsilon\partial) 
   \frac{\cP^{+i}_0((2-j)\underline\delta_ i)}
  {\cP^{+i}_0((1-j)  \underline\delta_i)}
  (\epsilon\partial) 
  \cdots
  (\epsilon\partial) 
   \frac{\cP^{+i}_0 }
  {\cP^{+i}_0 ( -\underline\delta_i)}
  (\epsilon\partial) 
 \frac{1}{ \cP^{+i}_0}
 \\
\label{Si}
&=\frac{W\{\cP^{+i}_k\,| \, k=0,\ldots,j-1;\epsilon\partial\}}
 {W\{\cP^{+i}_k\,| \, k=0,\ldots,j-1\}},
\end{align}
where
\begin{equation}
W\{\phi_1,\phi_2,\ldots, \phi_\ell;\epsilon\partial\}=
\left|
\begin{matrix}
\phi_1&\phi_2&\cdots&\phi_\ell&1
\\
\epsilon\frac{\partial \phi_1}{\partial X}&\epsilon\frac{\partial \phi_2}{\partial X}&\cdots&\epsilon\frac{\partial \phi_\ell}{\partial X}&\epsilon\partial
\\
\vdots&\vdots&\ddots&\vdots&\vdots
\\
\epsilon^\ell\frac{\partial ^\ell\phi_1}{\partial X^\ell}&\epsilon^\ell\frac{\partial^\ell\phi_2}{\partial X^\ell}&\cdots&\epsilon^\ell\frac{\partial^\ell \phi_\ell}{\partial X^\ell}&(\epsilon\partial)^\ell
\end{matrix}
\right|,
\end{equation}
and 
\begin{equation}
W\{\phi_1,\phi_2,\ldots, \phi_\ell \}=
\left|
\begin{matrix}
\phi_1&\phi_2&\cdots&\phi_\ell
\\
\epsilon\frac{\partial \phi_1}{\partial X}&\epsilon\frac{\partial \phi_2}{\partial X}&\cdots&\epsilon\frac{\partial \phi_\ell}{\partial X}
\\
\vdots&\vdots&\ddots&\vdots
\\
\epsilon^{\ell-1}\frac{\partial ^{\ell-1}\phi_1}{\partial X^{\ell-1}}&\epsilon^{\ell-1}\frac{\partial^{\ell-1}\phi_2}{\partial X^{\ell-1}}&\cdots&\epsilon^{\ell-1}\frac{\partial^{\ell-1} \phi_\ell}{\partial X^{\ell-1}} 
\end{matrix}
\right|.
\end{equation}
  \end{lemma}
  \begin{proof}
  Equation \eqref{Si0} is obvious.  So let us prove \eqref{Si}. Note that
  \begin{equation} 
  \cS_i^{-j} =((\epsilon\partial)^{-j}+\mbox{lower order terms})\Lambda(-j \underline\delta_i),
  \end{equation}
  and on the other hand it is equal to \eqref{eq: Sij}. Thus
  we find that
   \begin{equation}
   \sum_{k=0}^{j-1}\epsilon^{\ell}\frac{\partial^\ell\cP^{+i}_k}{\partial X^\ell} \Lambda_i^{-j}
 \cP^{-i}_{j-k-1}= \delta_{\ell,j-1} \Lambda_i^{-j} ,\quad\mbox{for } \ell=0, \dots {j-1}.
   \end{equation}
   Here we have used that 
  \begin{align}
   f(\epsilon\partial)^{-1}=\sum_{\ell=0}^\infty (\epsilon\partial)^{-\ell-1}
   \epsilon^{\ell}\frac{\partial^\ell  f}{\partial X^\ell}.
   \end{align}
Thus, let 
\begin{align}
W=
\frac{W\{\cP^{+i}_k\,| \, k=0,\ldots,j-1;\epsilon\partial\}}
 {W\{\cP^{+i}_k\,| \, k=0,\ldots,j-1\}},
\end{align}
then 
\begin{align}
& W \sum_{k=0}^{j-1}\cP^{+i}_k(\epsilon\partial)^{-1}  \Lambda_i^{-j}
 \cP^{-i}_{j-k-1}\\
 \notag
 & = \left(
 W \sum_{k=0}^{j-1}\cP^{+i}_k(\epsilon\partial)^{-1}  \Lambda_i^{-j}
 \cP^{-i}_{j-k-1}
 \right)_+ 
 +
  \left(
 W \sum_{k=0}^{j-1}\cP^{+i}_k(\epsilon\partial)^{-1}  \Lambda_i^{-j}
 \cP^{-i}_{j-k-1}
 \right)_-\\
 \notag
 & = \left(
 W \sum_{k=0}^{j-1}\sum_{\ell=0}^{j-1}(\epsilon\partial)^{-\ell-1}
 \epsilon^{\ell}\frac{\partial^\ell\cP^{+i}_k}{\partial X^\ell}
   \Lambda_i^{-j}
 \cP^{-i}_{j-k-1}
 \right)_+  
 +
 \left(
 \sum_{k=0}^{j-1}W(\cP^{+i}_k)(\epsilon\partial)^{-1}  \Lambda_i^{-j}
 \cP^{-i}_{j-k-1}
 \right)_-\\
 \notag
 & = \left(W(\epsilon\partial)^{-j}\Lambda_i^{-j}\right)_+ +0\\
 \notag
 &=\Lambda_i^{-j}
  .
\end{align}
 Thus $W\cS_i^{-j}=\Lambda_i^{-j}$, and multiplication on the right by $\cS_i^j$ gives \eqref{Si}.
  \end{proof}
We have the following two consequences.
 \begin{corollary} We have:
 \begin{equation}
 \cP^{+i}_\ell(-j \underline\delta_i)
 =\frac{W\{\cP^{+i}_k\, | \, k=0,\ldots,j-1, j+\ell \}}
 {W\{\cP^{+i}_k\,| \, k=0,\ldots,j-1\}},\quad \ell=0,1,\ldots,\ j=1,2,\ldots .
 \end{equation}
 In particular,
 \begin{equation}
 \cP^{+i}_0(-j \underline\delta_i)
 =\frac{W\{\cP^{+i}_k\, | \, k=0,\ldots,j \}}
 {W\{\cP^{+i}_k\,| \, k=0,\ldots,j-1\}},\quad j=1,2,\ldots .
 \end{equation}
 \end{corollary}

The fact that  all $\cS(\underline\beta)$ commute, and in particular all $\cS_i$, for $i=1,\ldots,\mm$, commute,
gives  
\begin{corollary}
Let $\underline\beta\in R_0$ be such that $\beta_0>0$ and $\beta_i\leq 0$ for $i=1,\dots,\mm$. Then $\cS(\underline\beta)$ is given by \eqref{eq: S-beta+}, and  
\begin{enumerate}
\item
All functions $\cP^{+i}_k $, for $i=1,\ldots,\mm$ and $k=0,\ldots, 
 -\beta_i-1$, are in the kernel of $ \cS(-\underline\beta)$.
\item  If all the functions $\cP^{+i}_k $, for $i=1,\ldots,\mm$ and $k=0,\ldots, 
 -\beta_i-1$, are linearly independent as functions of $X$, then   
\begin{align}
\label{WW}
\cS(-\underline\beta)=\Lambda(-\underline\beta)\frac{W\{\cP^{+i}_k|i=1,\ldots \mm, \ k=0,\ldots,-\beta_i-1;\epsilon\partial
\}} {W\{\cP^{+i}_k|i=1,\ldots \mm, \ k=0,\ldots,-\beta_i-1\}}.
\end{align} \end{enumerate}
\end{corollary}
We also have
\begin{lemma}
We find for all $\underline\alpha\in R_0$ and $i=1,\dots,\mm$ that
\begin{align}
\label{eq: 3.55}
\cP^{+ 0}(\underline\alpha    +\underline \delta_i  ;  X,\epsilon\partial)(\epsilon\partial)^{-1}
&=
\cP^{- i}(\underline\alpha; X)_0^{-1}(\epsilon\partial)^{-1}
 \cP^{- i}(\underline\alpha     ;  X)_0\cP^{+ 0}(\underline\alpha; X, \epsilon\partial)\\
\notag
&=((\epsilon\partial) +v_i(\underline\alpha+\underline\delta_i))^{-1} \cP^{+ 0}(\underline\alpha; X, \epsilon\partial)
 ,\\
 \label{eq: 3.56}
\cP^{+ 0}(\underline\alpha    -\underline \delta_i  ;  X,\epsilon\partial)(\epsilon\partial) 
&=
\cP^{+ i}(\underline\alpha; X)_0 (\epsilon\partial)
 \cP^{+ i}(\underline\alpha     ;  X)_0^{-1}
  \cP^{+ 0}(\underline\alpha; X, \epsilon\partial)\\
  \notag
&=(
(\epsilon\partial) +v_i(\underline\alpha)) 
 \cP^{+ 0}(\underline\alpha; X, \epsilon\partial).
\end{align}
\end{lemma}
\begin{proof}
Take $n=0$ in \eqref{Hirota-7xx}, set the barred and unbarred variables equal, and retain the term with $\underline\beta=-\underline\delta_i$. Multiplying on the left by $\Lambda_i$ and using \eqref{P0+-}, we obtain 
\begin{align}
\cP^{+ 0}( \underline \delta_i; X, \epsilon\partial)(\epsilon\partial)^{-1}
 \cP^{+ 0}(   X,\epsilon\partial)^{-1}& =
 \left(\cP^{+ 0}( \underline \delta_i; X,\epsilon\partial)(\epsilon\partial)^{-1}
 \cP^{+ 0}(  X, \epsilon\partial)^{-1}\right)_- \\
 \notag
& = \cP^{+ i} (  \underline \delta_i; X)_0(\epsilon\partial)^{-1}
 \cP^{- i}(  X)_0
  \\
 \notag
 & = \cP^{- i}(  X)_0^{-1}(\epsilon\partial)^{-1}
 \cP^{- i}(  X)_0 .
\end{align}
We obtain \eqref{eq: 3.55} by multiplying on the right by $\cP^{+0}(X,\epsilon\partial)$ and shifting over $\underline\alpha$.
To obtain \eqref{eq: 3.56}, replace $\underline\alpha$ by
$\underline\alpha-\underline\delta_i$ in \eqref{eq: 3.55}, multiply on the left by $(\epsilon\partial)+v_i(\underline\alpha)$ and on the right by $\epsilon\partial$, and use \eqref{P0+-}.
\end{proof}
Moreover, we have the following
\begin{proposition}
Assume $\cP^{+i}_0$ and $\cP^{-i}_0$ are non-zero for $i=1,2,\ldots,\mm$.  Then
$\cP^{+i}_k$ (resp.,  $\cP^{-i}_k$), $k\ge0$,   are (adjoint) eigenfunctions, i.e. 
they satisfy for $\ell\ge1$
\begin{align}
\label{eq: first2}
\epsilon
\frac{\partial\cP^{+ i}_k}
{\partial s_\ell^0}=&
 \left(\cL^{\frac{\ell}{\nn_0+1}}\right)_+\left(\cP^{+ i}_k \right) ,\\
 \label{eq: second2}
  \epsilon
\frac{\partial\cP^{- i}_k}
{\partial s_\ell^0}=&-
 \left(\cL^{\frac{\ell}{\nn_0+1}}\right)^*_+\left(\cP^{- i}_k\right).
 \end{align}
 \end{proposition}
 \begin{proof}
Differentiate \eqref{Hirota-7xx} with respect to $s_\ell^0$, multiply by $\epsilon$, then set the barred and unbarred variables equal. 
Taking $n=0$ and summing the terms with $\underline\beta=-j\underline\delta_i$, $j\ge1$, gives
\begin{align}
&\epsilon \frac{\partial \cP^{+i}(\Lambda_i)}{\partial s_\ell^0}(\epsilon\partial)^{-1}
\cP^{+i}(\Lambda_i)^{-1}\Lambda_i^{-1}
\\ \notag
 & =
 \sum_{j=1}^\infty
\left(
\epsilon\frac{\partial\cP^{+0} }{\partial s_\ell^0}\Lambda_i^{-j}(\epsilon\partial)^{-j}(\cP^{+0} )^{-1}+
\cP^{+0} \Lambda_i^{-j}(\epsilon\partial)^{\ell-j}(\cP^{+0} )^{-1}
\right)_-
\\ \notag 
& =
 \sum_{j=1}^\infty
\left(-\left(\cL^{\frac{\ell}{\nn_0+1}}\right)_-
\cP^{+0} \Lambda_i^{-j}(\epsilon\partial)^{-j}(\cP^{+0})^{-1}+
\cP^{+0}\Lambda_i^{-j}(\epsilon\partial)^{\ell-j}(\cP^{+0})^{-1}\right)_-
\\ \notag 
& =
 \sum_{j=1}^\infty
\left(\left(\cL^{\frac{\ell}{\nn_0+1}}\right)_+\cP^{+0} \Lambda_i^{-j}(\epsilon\partial)^{-j}(\cP^{+0})^{-1}\right)_-
\\ \notag 
& =
\left(\left(\cL^{\frac{\ell}{\nn_0+1}}\right)_+
\cP^{+i}(\Lambda_i) (\epsilon\partial)^{-1}
\cP^{+i}(\Lambda_i)^{-1}\Lambda_i^{-1}
\right)_-\\ \notag 
& = \left(\cL^{\frac{\ell}{\nn_0+1}}\right)_+\left(
\cP^{+i}(\Lambda_i)\right) (\epsilon\partial)^{-1}
\cP^{+i}(\Lambda_i)^{-1}\Lambda_i^{-1}
 .
\end{align}
Thus
\begin{equation}
\epsilon\frac{\partial \cP^{+i}(\Lambda_i)}{\partial s_\ell^0}=\left(\cL^{\frac{\ell}{\nn_0+1}}\right)_+\left(
\cP^{+i}(\Lambda_i)\right),
\end{equation}
 which is equivalent to 
 \eqref{eq: first2}.
Equation~\eqref{eq: second2}
 is obtained by using \eqref{P+i inverse}.
\end{proof}
\begin{remark}
We have shown that $\cP^{\pm i}_0$ are (adjoint) eigenfunctions for the Lax operator. This means 
 that \eqref{eq: 3.55} and \eqref{eq: 3.56} are so-called elementary B\"acklund-Darboux transformations, see e.g. \cite{HvdL2001}.   
\end{remark}

\subsection{The substitution \texorpdfstring{$\Lambda_i^{j}\mapsto \Lambda_i^j\cS_i^{-j}$}{Lambda-Lambda-S}} \label{Sec6.5}

Let the operator    
$L_i^{\frac{k}{\nn_i+1}}=\sum_{j\le k}\ell_{ij}\Lambda_i^j$,  for $k>0$,  and consider (cf. \eqref{Hirota-8b})
\begin{equation}
\left( \cP^{+i}(\Lambda_i)
\Lambda_i^k(\epsilon\partial)^{-1}(\cP^{+i}(\Lambda_i))^{-1}\Lambda_i^{-1}\right)_{[0]_i}=\left(L_i^{\frac{k}{\nn_i+1}}\sum_{j=1}^\infty \cS_i^{-j}\right)_{[0]_i}= 
\sum_{j=1}^k \ell_{ij}\Lambda_i^j\cS_i^{-j}.
\end{equation}
In a similar way one can prove that if $L_i^{\frac{k}{\nn_i+1}}=\sum_{j\le k}\Lambda_i^j m_{ij}$,  then 
\begin{equation}
\left( \cP^{+i}(\Lambda_i)
\Lambda_i^k(\epsilon\partial)^{-1}(\cP^{+i}(\Lambda_i))^{-1}\Lambda_i^{-1}\right)_{[0]_i}=
\sum_{j=1}^k \cS_i^{-j}\Lambda_i^j   m_{ij}(\underline\delta_i).
\end{equation}
Now note that
\begin{align}
\left(\sum_j A_j\Lambda_i^j \cC^i(  X,\Lambda_i, \epsilon\partial)\right)_{[0]_i}=\sum_{j>0} A_j \Lambda_i^j\cS_i^{-j}. 
\end{align}
Hence, it makes sense to do the following substitution.
\begin{definition}
Let $A(X, x,\Lambda_i)=\sum_j a_{ij}(X,x)\Lambda_i^j$ be a shift operator in $\Lambda_i$,  define the (map to the) corresponding pseudodifferential operator  by
\begin{align} 
\sigma_i\big(A(X, x,\Lambda_i)\big)
\coloneqq \sum_j a_{ij}(X,x)\Lambda_i^j\cS_i^{-j}.
\end{align}
\end{definition}
Using this definition we see e.g. that
\begin{equation}
\cL_-=\sum_{i=1}^\mm \sigma_i\left(\left(L_i \right)_{>_i 0}\right).
\end{equation}
Thus 
\begin{equation}
\cL_-=\sum_{i=1}^\mm \sum_{j=1}^{\nn_i+1}\ell_{ij}\Lambda^j_i
\cS_i^{-j}=\sum_{i=1}^\mm \sum_{j=1}^{\nn_i+1}\cS_i^{-j}\Lambda_i^j   m_{ij}(\underline\delta_i)
,
\end{equation}
where 
\begin{align}
\Lambda^j_i \cS_i^{-j} & =
(\epsilon\partial+v_i(j\underline\delta_i))^{-1}(\epsilon\partial+v_i((j-1)\underline\delta_i))^{-1}
\cdots
(\epsilon\partial+v_i(\underline\delta_i))^{-1},
\\ \notag
\cS_i^{-j} \Lambda_i^j & =
(\epsilon\partial+v_i )^{-1}
(\epsilon\partial+v_i(-\underline\delta_i))^{-1}
\cdots
(\epsilon\partial+v_i((1-j)\underline\delta_i))^{-1}
,
\end{align}
and $\ell_{ij}, \ m_{ij}$ are the coefficients of $L_i=\sum_{j\le \nn_i+1}\ell_{ij}\Lambda_i^j =\sum_{j\le \nn_i+1}\Lambda_i^j m_{ij}$.
More generally, we can rewrite \eqref{Hirota-7xx}:
\begin{align} \label{Hirota-7yy} 
&
\sum_{\underline\beta\in R_0}\Bigg[\Bigg(	
	 \cP^{+ 0}( X, x, s,\epsilon\partial)(\epsilon\partial)^{n(\nn_0+1) -\beta_0} \times
\\ \notag & \quad 
\exp\Bigg( 
	\frac 1\epsilon  \sum_{\ell=1}^\infty (s^{0}_\ell - \bar s^{0}_\ell ) (\epsilon\partial)^{\ell}+
 \frac 1\epsilon \sum_{j=1}^\mm \sum_{\ell=1}^\infty  (s^{j}_{\ln,\ell}-\bar s^{j}_{\ln,\ell})
	 \left(\frac{ \ch(\ell)}{\nn_0+1}+\epsilon\partial_{x_j}\right)
	\frac{(\epsilon\partial)^{\ell(\nn_0+1)}}{\ell!}  \Bigg) \times
\\ \notag & \quad
	\Lambda(\underline \beta )
	\cP^{+0}(   X, x, \bar s,\epsilon\partial)^{-1}\Bigg)_-
\
	\Bigg]_{\{ s^{j}_{\ln}=\bar s^{j}_{\ln}\}_{j=1,\ldots,\mm}}
\\ \notag &
= \sum_{i=1}^\mm \sum_{\underline\alpha\in R[\hat{i}]}(-1)^{\alpha_1+\cdots+\alpha_{i-1}}
	    \Bigg[  
	   \cP^{+ i }(  X, x, s,\Lambda_i)
	    \Lambda_i^{{n(\nn_i+1) } } \times
\\ \notag & \qquad 
\exp\Bigg( 
\frac 1\epsilon 
\sum_{\ell=1}^\infty  
(s^{i}_\ell - \bar s^{i}_\ell )
\Lambda_i^\ell
-\frac 1\epsilon
\sum_{j=1}^\mm\sum_{\ell=1}^\infty 
(s^{j}_{\ln,\ell}-\bar s^{j}_{\ln,\ell})
\left(\frac{\delta_{ij}\ch(\ell)}{\nn_i+1}-\epsilon\partial_{x_j}\right) 
\frac{\Lambda_i^{\ell(\nn_i+1)}}{\ell!}
\Bigg) \times
\\ \notag & \qquad 
\Lambda(\underline \alpha )\cP^{+ i }(    X, x, \bar s,\Lambda_i )^{-1}
	 \cC^i( X,x,\bar s,\Lambda_i, \epsilon\partial)
	\Bigg]_{\{ s^{j}_{\ln}=\bar s^{j}_{\ln}\}_{j=1,\ldots,\mm}},
\end{align}
where 
$\cC^i(  X,\Lambda_i, \epsilon\partial)=\sum_{j=1}^\infty \cS_i^{-j}$.

\subsection{The generalized constrained KP hierarchy} \label{Sec6.6}

We can now give the form of the Lax operator and state the Lax equations for the times $s^i_j$. It follows from Proposition~\ref{prop: sato}, and the considerations of the previous subsection, that:
\begin{proposition}
\label{prop 3.7}
The Lax operator $\cL ( X, \epsilon\partial) $ is of the form
\begin{equation}
\label{eq: constrKP}
\begin {aligned}
\cL ( X, \epsilon\partial)_-&=\sum_{i=1}^\mm\sum_{k=0}^{\nn_i  }
 \cP^{+ i}_k(  X)(\epsilon\partial )^{-1}\cP^{- i}_{\nn_i -k}( X ),\\
&=\sum_{i=1}^\mm\sigma_i\left(\left(L_i \right)_{>_i 0}\right),
 \end{aligned}
\end{equation}
and satisfies, for $j\geq1$, $i=1,\dots,\mm$, and $n\geq1$, 
\begin{align}
\label{eq: Lax KP}
\epsilon
\frac{\partial \cL ( X, \epsilon\partial)}{\partial s_j^0}&=
\left[
\left(
\cL (  X, \epsilon\partial)^{\frac{j}{\nn_0+1}}\right)_+, \cL ( X, \epsilon\partial) \right],
 \\
\epsilon
\frac{\partial \cL (  X, \epsilon\partial)}{\partial s_j^i}
&=\sum_{k=0}^{j-1}\left[
\cP^{+ i}_k(  X)(\epsilon\partial )^{-1}\cP^{- i}_{j-k-1}(  X ), \cL (X, \epsilon\partial)\right] 
\\
\notag
&=\left[ \sigma_i\left(\left(L_i^{\frac{j}{\nn_i+1}} \right)_{>_i 0}\right)
 , \cL (X, \epsilon\partial)\right],
\\
\label{eq: sum L}
\sum_{i=0}^\mm
\frac{\partial \cL (  X, \epsilon\partial)}{\partial s_{n(\nn_i+1)}^i}&=0.
\end{align}
\end{proposition}
We call this the generalized constrained KP hierarchy. It reduces to the vector constrained KP hierarchy when $\nn_1=\cdots=\nn_\mm=0$~\cite{Cheng,Krichever}.

Note that $\left(\cL ( X, \epsilon\partial)^n\right)_-$ is also equal to
\begin{align}
\left(\cL(X,\epsilon\partial)^n\right)_-
=\sum_{k=0}^{n-1}\sum_{i=1}^\mm\sum_{j=0}^{\nn_i}
\cL^k\bigl(\cP^{+i}_j(X)\bigr)
(\epsilon\partial)^{-1}
(\cL^*)^{n-1-k}\bigl(\cP^{-i}_{\nn_i-j}(X)\bigr),
\qquad n\ge1.
\end{align}

\subsection{The Lax operator as ratio of two differential operators} \label{Sec6.7}

We want to rewrite the Lax operator $\cL$ as a ratio of two differential operators, namely as
 \begin{equation}
 \cL=\cT\cS^{-1}, \quad \mbox{with }\quad \cS=\cS\Big(\sum_{i=1}^\mm (\nn_i+1)
 (\underline \delta_i )\Big).
 \end{equation}
 Then 
 \begin{equation}
 \cT= \cP^{+0}(\epsilon\partial)^{\sum_{i=0}^\mm (\nn_i+1)} \Lambda\Big(\sum_{i=1}^\mm (\nn_i+1)
 (\underline \delta_i )\Big)(\cP^{+0})^{-1} 
 .
 \end{equation}
Clearly,  both $\cT$ and $\cS $ are difference-differential operators, which also satisfy the Lax equations of
Proposition~\ref{prop 3.7}.  Notice that $\cS$  here is given by
 \eqref{WW},  with $\beta_i=-\nn_i-1$.

Write $\cT=\Lambda
  (\sum_{i=1}^\mm
(\nn_i +1)\underline \delta_i ){\rm T}$ and $\cS=\Lambda
  (\sum_{i=1}^\mm
(\nn_i +1)\underline \delta_i ){\rm S}
$.
Then
\begin{equation}
\cL={\rm S}^{-1}{\rm T} 
=\tilde {\rm T}\tilde{\rm S}^{-1},
\end{equation}
where 
\begin{align}
\label{eq: 3.80}
\tilde{\rm T}=& \Lambda(\sum_{i=1}^\mm
(\nn_i +1)\underline \delta_i ){\rm T} \Lambda(-\sum_{i=1}^\mm
(\nn_i +1)\underline \delta_i ),\\
\notag
\tilde{\rm S}=& \Lambda(\sum_{i=1}^\mm
(\nn_i +1)\underline \delta_i )
  {\rm S}\Lambda(-\sum_{i=1}^\mm
(\nn_i +1)\underline \delta_i )
.
\end{align}
More explicitly,
\begin{align}
{\rm S}^{-1}&=\cP^{+0}(\epsilon\partial)^{-\sum_{i=1}^\mm (\nn_i+1)}( \cP^{+0}(\sum_{i=1}^\mm -(\nn_i+1)\underline\delta_i))^{-1}\\ \notag
&=\sum_{i=1}^\mm (-1)^{\sum_{j=1}^{i-1}(\nn_j+1)} \sum_{k=0}^{\nn_i}\cP^{+i}_k(\epsilon\partial)^{-1}
 \cP^{-i}_{\nn_i-k}\Big(\sum_{j=1}^\mm -(\nn_j+1) \underline\delta_j\Big),\\ \notag 
\tilde{\rm S}^{-1}&=\cP^{+0}(\sum_{i=1}^\mm (\nn_i+1)\underline\delta_i )
(\epsilon\partial)^{-\sum_{i=1}^\mm (\nn_i+1)}( \cP^{+0} )^{-1}\\ \notag 
&=\sum_{i=1}^\mm (-1)^{\sum_{j=1}^{i-1}(\nn_j+1)} \sum_{k=0}^{\nn_i}\cP^{+i}_k
\Big(\sum_{j=1}^\mm (\nn_j+1)\underline\delta_j \Big)
(\epsilon\partial)^{-1}
 \cP^{-i}_{\nn_i-k},\\ \notag 
 {\rm T}&=  \cP^{+0}\Big(\sum_{i=1}^\mm -(\nn_i+1)\underline\delta_i\Big)
 (\epsilon\partial)^{\sum_{i=0}^\mm (\nn_i+1)}( \cP^{+0} )^{-1},\\ \notag 
\tilde{\rm T}&=\cP^{+0}
(\epsilon\partial)^{\sum_{i=0}^\mm(\nn_i+1)}
\Big(\cP^{+0}\Big(\sum_{i=1}^\mm(\nn_i+1)\underline\delta_i\Big)\Big)^{-1}
.
\end{align}
We can express the negative part of the operator $\cL$ as
\begin{align}
\cL_-&=
\sum_{i=1}^\mm (-1)^{\sum_{j=1}^{i-1}(\nn_j+1)} \sum_{k=0}^{\nn_i}\cP^{+i}_k(\epsilon\partial)^{-1}
{\rm T}^*\bigg( \cP^{-i}_{\nn_i-k}\Big(\sum_{j=1}^\mm -(\nn_j+1) \underline\delta_j\Big)\bigg)\\ \notag 
&=\sum_{i=1}^\mm (-1)^{\sum_{j=1}^{i-1}(\nn_j+1)} \sum_{k=0}^{\nn_i}\tilde{\rm T}\bigg(\cP^{+i}_k
\Big(\sum_{j=1}^\mm (\nn_j+1)\underline\delta_j \Big)\bigg)
(\epsilon\partial)^{-1}
 \cP^{-i}_{\nn_i-k}.
\end{align}

\subsection{A modified KP-like formulation} \label{Sec6.8}

In this subsection we generalize the modified KP hierarchy defined by Dickey~\cite{Dickey}.  
Define
\begin{equation}\label{6.93}{\rm S}_{\underline \beta}= \Lambda(\underline \beta)\cS(-\underline \beta) \ 
\mbox{and }
{\rm S}_{\underline \beta}(\underline\alpha)=\Lambda(\underline\alpha){\rm S}_{\underline \beta}
\Lambda(-\underline\alpha)=
\Lambda(\underline\alpha+\underline \beta)\cS(-\underline \beta)
\Lambda (-\underline\alpha).
\end{equation}
Then, for $j>0$ we have that
 \begin{align}
\label{rmSi}
{\rm S}_{-j \underline\delta_i}& = \frac{W\{\cP^{+i}_k| \ k=0,\ldots,j-1;\epsilon\partial\}}
 {W\{\cP^{+i}_k| \ k=0,\ldots,j-1\}},\\ \notag
 {\rm S}_{j\underline\delta_i}
&=\sum_{k=0}^{j-1}\cP^{+i}_k(j\underline\delta_i)
(\epsilon\partial)^{-1}\cP^{-i}_{j-k-1},
\end{align}
and, in particular,
\begin{equation}
\label{rmSi2}
{\rm S}_{ -\underline\delta_i}=\epsilon\partial+v_i:= \cP^{+i}_0(\epsilon\partial)(\cP^{+i}_0)^{-1}=
 (\epsilon\partial)-\epsilon \frac{ \partial \log \cP^{+i}_0}{\partial X}.
\end{equation}
Note that in general
${\rm S}_{ \underline\alpha+\underline\beta}\ne{\rm S}_{ \underline\alpha }{\rm S}_{  \underline\beta}$, but we have that
\begin{equation}
\label{comp}
{\rm S}_{ \underline\alpha+\underline\beta}={\rm S}_{ \underline\alpha}(\underline\beta){\rm S}_{ \underline\beta },
\end{equation}
and thus  ${\rm S}_{ \underline\beta}^{-1}={\rm S}_{ -\underline\beta}( { \underline\beta})$.

Hence, it follows that
\begin{equation}
\label{3.105}
\cP^{+0}(\underline \beta)(\epsilon\partial)^{\beta_0}={\rm S}_{\underline \beta-\underline \alpha}(\underline \alpha)
\cP^{+0}(\underline \alpha)(\epsilon\partial)^{\alpha_0}
,
\quad
\cL(\underline \beta)=
{\rm S}_{\underline \beta-\underline \alpha}(\underline \alpha)
\cL(\underline\alpha)
{\rm S}_{\underline \beta-\underline \alpha}(\underline \alpha)^{-1}
,
\end{equation}
and in particular 
\begin{equation}
\cP^{+0}(\underline \beta)(\epsilon\partial)^{\beta_0}={\rm S}_{\underline \beta}
\cP^{+0}
,
\quad
\cL(\underline \beta)=
{\rm S}_{\underline \beta}\cL{\rm S}_{\underline \beta}^{-1}
={\rm S}_{\underline \beta}\cL{\rm S}_{-\underline \beta}(\underline \beta)
.
\end{equation}

\begin{theorem}
Let $\cL ( X, \epsilon\partial) $ be the Lax operator defined in~\eqref{eq: constrKP}, namely
\begin{align} \label{desiredLax}
\cL ( X, \epsilon\partial) =\cL ( X, \epsilon\partial)_++
\sum_{i=1}^\mm\sigma_i\left(\left(L_i \right)_{>_i0}\right),
\end{align}
and let the functions $v_k$ be defined by
\begin{equation}
v_k(\underline\beta; X)=
-\epsilon \frac{ \partial \log \cP^{+k}_0(\underline\beta;X)}{\partial X}, \quad \underline\beta\in R_0,\quad  k=1,2,\ldots,\mm.
\end{equation}
Then we have that $\cL$ satisfies
\begin{align}
\label{eq: Lax KP1}
\epsilon
\frac{\partial \cL ( X, \epsilon\partial)}{\partial s_j^0}&=
\left[
\left(
\cL (  X, \epsilon\partial)^{\frac{j}{\nn_0+1}}\right)_+, \cL( X, \epsilon\partial) \right],
 \\
\epsilon
\frac{\partial \cL (  X, \epsilon\partial)}{\partial s_j^i}
&= \left[
\sigma_i\left(\left(L_i^{\frac{j}{\nn_i+1}}\right)_{>_i0}\right)
 , \cL (X, \epsilon\partial)\right] ,
\\
\label{eq: sum L1}
\sum_{i=0}^\mm
\frac{\partial\cL(X,\epsilon\partial)}{\partial s_{n(\nn_i+1)}^i}&=0.
\end{align}

Furthermore, let $L_i(\underline\beta)=\Lambda(\underline\beta)(L_i)$ and   $v_k(\underline\beta)=\Lambda(\underline\beta) (v_k)$, then we have that
\begin{align}
\label{eq:  vi1}
\epsilon
\frac{\partial v_k(\underline \beta)}{\partial s_j^0}&=
\left(
\cL (  \underline\beta -\underline\delta_k;X, \epsilon\partial)^{\frac{j}{\nn_0+1}}\right)_+
(\epsilon\partial+v_k(\underline\beta))
\\ \notag & \quad 
-(\epsilon\partial+v_k(\underline\beta))
\left(\cL (  \underline\beta;X, \epsilon\partial)^{\frac{j}{\nn_0+1}}\right)_+
 \\ 
\label{eq:  vi2}
\epsilon
\frac{\partial v_k(\underline \beta)}{\partial s_j^i}
&=\Lambda( \underline\beta -\underline\delta_k)
\sigma_i\left(\Big(L_i( \underline 0)^{\frac{j}{\nn_i+1}} \Big)_{>_i0}\right)\Lambda( \underline\beta -\underline\delta_k)^{-1}
 (\epsilon\partial+v_k(\underline\beta))
\\ \notag & \quad  
 - (\epsilon\partial+v_k(\underline\beta)) \Lambda( \underline\beta )\sigma_i\left(\Big(L_i( \underline 0  )^{\frac{j}{\nn_i+1}} \Big)_{>_i0}\right)\Lambda( \underline\beta )^{-1}
,
\end{align}
and
\begin{align}
\label{eq: sum vi1}
\sum_{i=0}^\mm
\frac{\partial v_k(\underline \beta)}{\partial s_{n(\nn_i+1)}^i}&=0.
\end{align}
Moreover,
\begin{equation}
\label{3.106}
\cL ( \underline\beta -\underline\delta_k; X, \epsilon\partial)=
(\epsilon\partial+v_k(\underline\beta))
\cL ( \underline\beta ; X, \epsilon\partial)(\epsilon\partial+v_k(\underline\beta))^{-1}.
\end{equation}

\end{theorem}
\begin{proof} The first part is    Proposition \ref{prop 3.7}.      Equations 
\eqref{eq:  vi1} and \eqref{eq:  vi2} follow from the fact that $\cS_i$ satisfies the Lax equations.  To prove 
\eqref{eq: sum vi1} we use \eqref{eq:  vi1} and \eqref{eq:  vi2}, 
which give,  using \eqref{3.106},  that this sum is equal to
\begin{align}
\cL (  \underline\beta -\underline\delta_k;X, \epsilon\partial)^{n}
(\epsilon\partial+v_k(\underline\beta))-(\epsilon\partial+v_k(\underline\beta))
 \cL (  \underline\beta;X, \epsilon\partial)^{n}=0
\end{align}
To finish the proof we need Lemma \ref{l4.23} below.
\end{proof}
One can use $\cL=\cL(\underline 0)$ as the starting point to calculate $\cL (\underline \beta)$ using the transformations $\epsilon\partial+ v_i(\underline\alpha)$.  However, there are infinitely many paths from $\underline 0$ to $\underline \beta$ in our lattice $R_0$,  and our  $\cL(\underline \beta)$ should not depend on the path.  Therefore,  we have to check some compatibility conditions.  It suffices to check the following ones.
\begin{lemma}
\label{l4.23}
We have the following compatibility conditions for $i\ne j$:
\begin{align}
\label{6.106}
(\epsilon\partial+v_i(\underline\beta -\underline\delta_j))(\epsilon\partial+v_j(\underline\beta))=
(\epsilon\partial+v_j(\underline\beta -\underline\delta_i))(\epsilon\partial+v_i(\underline\beta)),
\end{align}
\end{lemma}
\begin{proof}
This follows from \eqref{6.93},  the left-hand side   is equal to 
\begin{align}
{\rm S}_{ -\underline\delta_i}(\underline\beta-\underline\delta_j)
{\rm S}_{ -\underline\delta_j}(\underline\beta )
&=\Lambda(\underline\beta-\underline\delta_i-\underline\delta_j)\cS(\underline\delta_i )
\cS(\underline\delta_j )\Lambda(-\underline\beta)\\ \notag 
&=
 \Lambda(\underline\beta -\underline\delta_i-\underline\delta_j)\cS(\underline\delta_j )
\cS(\underline\delta_i )\Lambda(-\underline\beta)\\ \notag
&={\rm S}_{ -\underline\delta_j}(\underline\beta -\underline\delta_i)
{\rm S}_{ -\underline\delta_i}(\underline\beta ),
\end{align}
which is equal to the right-hand side of \eqref{6.106}.
\end{proof}
One can single out $\cP_0^{+i}(\underline\beta)$ among the eigenfunctions in the integral part of $\cL$,  by the fact that
$(\epsilon\partial+v_i(\underline\beta))\cP_0^{+i}(\underline\beta)=0$.

\subsection{Logarithmic flows for the generalized constrained KP} \label{Sec6.9}

By differentiating~\eqref{Hirota-7yy} w.r.t. $s_{\ln,\ell}^j$ we obtain
 \begin{align} \label{Hirota-7z}
	&\sum_{\underline\beta\in R_0} 
	\Bigg(
	\epsilon\frac{\partial \cP^{+ 0}( X, \epsilon\partial) }{\partial s_{\ln,\ell}^j}
	(\epsilon\partial)^{n(\nn_0+1)-\beta_0}\Lambda(\underline \beta )
	\cP^{+ 0}( X,\epsilon\partial)^{-1}
	\\
	\notag
	&\quad + 	
	 \cP^{+ 0}( X,\epsilon\partial) 
	 \left(\frac{ \ch(\ell)}{\nn_0+1}+\epsilon\partial_{x_j}\right)
	\frac{(\epsilon\partial)^{(n+\ell)(\nn_0+1)-\beta_0}}{\ell!}   
	\Lambda(\underline \beta )
	\cP^{+ 0}(   X,\epsilon\partial)^{-1}
	\Bigg)_-
	 %
	%
	\\
	\notag 
	  & = \sum_{i=1}^\mm\sum_{\underline\alpha\in R[\hat{i}]} (-1)^{\alpha_1+\cdots+\alpha_{i-1}}
	    \Bigg[  
	     \epsilon \frac{\partial  \cP^{+ i }(  X,\Lambda_i) }{\partial s_{\ln,\ell}^j}
	       \Lambda_i^{{n(\nn_i+1)  } }\Lambda(\underline \alpha) 
	       \cP^{+ i }(  X,\Lambda_i)^{-1}
	\\ \notag & \qquad 
       - \cP^{+ i }(  X,\Lambda_i)
	\left( \frac{ \delta_{ij}\ch(\ell)}{\nn_j+1}-\epsilon\partial_{x_j}\right) \frac{\Lambda_i^{ {(\ell+n)(\nn_i+1)}     }
	}{\ell!}
	\Lambda(\underline \alpha )
	       \cP^{+ i }(  X, \Lambda_i)^{-1}
           \Bigg]
	\cC^i( X,\Lambda_i, \epsilon\partial)
\end{align}		
which implies that	
\begin{align} \label{Hirota-7zz}
	& 
	\epsilon\frac{\partial \cP^{+ 0}( X,\epsilon\partial) }{\partial s_{\ln,\ell}^j}
	\cP^{+ 0}(   X,\epsilon\partial)^{-1}=
	\\
	\notag
	&- 	\Bigg(
	\frac{
	\cL( X,\epsilon\partial)^{\ell }}{\ell!}  
	 \cP^{+ 0}( X,\epsilon\partial) 
	 \left(\frac{ \ch(\ell)}{\nn_0+1}+\epsilon\partial_{x_j}\right)
	\cP^{+ 0}(   X,\epsilon\partial)^{-1}
	\Bigg)_-
	\\
	\notag 
	  &+\sum_{i=1}^\mm 
	      \sigma_i\left( \left( 
	     \frac{
	     L_i(  X,\Lambda_i)^\ell
	}{\ell!}
	   \left(
    \cP^{+i}(X, \Lambda_i)\epsilon\partial_{x_j}\cP^{+i}(X, \Lambda_i)^{-1}
	-
	  \frac{ \delta_{ij}\ch(\ell)}{\nn_j+1}\right)\right)_{>_i0}\right)
	 .
\end{align}		
By defining 
\begin{align}
 \log_j^+ \cL( X,\epsilon\partial)&\coloneqq -\cP^{+ 0}( X, \epsilon\partial)\epsilon\partial_{x_j} \cP^{+ 0}( X, \epsilon\partial)^{-1},
 \\ \notag 
\log^-_j L_i(X, \Lambda_i) & \coloneqq
 \cP^{+i}(X, \Lambda_i)\epsilon\partial_{x_j}\cP^{+i}(X,\Lambda_i)^{-1}
 \end{align}
we obtain the following Lax formulation for the logarithmic flows:
 \begin{proposition}
For $j=1,\ldots,\mm$ and $\ell\ge1$, we have 
\begin{align} \label{Hirota-7zzz}
	\epsilon\frac{\partial \cL ( X, \epsilon\partial) }{\partial s_{\ln,\ell}^j}
	 =
	&\Bigg[
	-\Bigg(	
	\frac{
	\cL( X, \epsilon\partial)^{\ell }}{\ell!}  
	\left(
	  \log_j^+ \cL( X,\epsilon\partial)-
	 \frac{ \ch(\ell)}{\nn_0+1} \right)
	\Bigg)_+
	\\
	\notag 
	  &+ \sum_{i=1}^\mm 
	      \sigma_i\left( \left( 
	     \frac{
	     L_i(  X, \Lambda_i)^\ell
	}{\ell!}
	   \left(\log^-_j L_i(X, \Lambda_i) 
	-
	  \frac{ \delta_{ij}\ch(\ell)}{\nn_j+1}\right)\right)_{>_i0}\right),\cL( X,\epsilon\partial)\Bigg].
\end{align}
A similar equation holds for $v_k$, namely for
$j,k=1,\ldots,\mm$, $\ell\ge1$, and $\underline\beta\in R_0$ we have
\begin{align}
\label{log2}
\epsilon& 
\frac{\partial v_k(\underline \beta)}{\partial s_{\ln,\ell}^j}
=  
\\ \notag & 
\Bigg\{-
\Bigg(	
	\frac{
	\cL(\underline\beta -\underline\delta_k; X, \epsilon\partial)^{\ell }}{\ell!}  
	\left(
	  \log_j^+ \cL(\underline\beta -\underline\delta_k;  X, \epsilon\partial)-
	 \frac{ \ch(\ell)}{\nn_0+1} \right)
	\Bigg)_+
	\\
	\notag &\qquad 
      +\sum_{i=1}^\mm 
\Lambda(\underline\beta-\underline\delta_k)\,\sigma_i\left( \left( 
	     \frac{
	     L_i( \underline 0;  X, \Lambda_i)^\ell
	}{\ell!}
	   \left(\log^-_j L_i(\underline 0; X,  \Lambda_i) 
	-
	  \frac{ \delta_{ij}\ch(\ell)}{\nn_j+1}\right)\right)_{>_i0}\right)\times
      \\ \notag & \qquad \qquad \qquad 
      \Lambda(\underline\beta-\underline\delta_k)^{-1}
\Bigg\}
\big(\epsilon\partial+v_k(\underline\beta)\big) 
 \\ \notag &
	-\big(\epsilon\partial+v_k(\underline\beta)\big)
	  \Bigg\{-\Bigg(
	  \frac{
	\cL(\underline\beta ; X, \epsilon\partial)^{\ell }}{\ell!}  
	\left(
	  \log_j^+ \cL(\underline\beta ; X, \epsilon\partial)-
	 \frac{ \ch(\ell)}{\nn_0+1} \right)
	\Bigg)_+
	\\
	\notag 
	  & \qquad + \sum_{i=1}^\mm\Lambda(\underline\beta)\,
	\sigma_i\left( \left( 
	     \frac{
	     L_i( \underline 0;  X,\Lambda_i)^\ell
	}{\ell!}
	   \left(\log^-_j L_i(\underline 0; X,  \Lambda_i) 
	-
	  \frac{ \delta_{ij}\ch(\ell)}{\nn_j+1}\right)\right)_{>_i0}\right)\Lambda(\underline\beta)^{-1}
	\Bigg\}
.
\end{align}
\end{proposition}

\printbibliography
\end{document}